\documentclass{aa}  
\usepackage{scrextend}
\usepackage{natbib,twoopt}
\usepackage[colorlinks=true,citecolor=blue,linkcolor=blue,urlcolor=blue,breaklinks=true]{hyperref} 
\bibpunct{(}{)}{;}{a}{}{,}             
\makeatletter
  \newcommandtwoopt{\citeads}[3][][]{\href{http://adsabs.harvard.edu/abs/#3}%
    {\def\hyper@linkstart##1##2{}
     \let\hyper@linkend\@empty\citealp[#1][#2]{#3}}}
  \newcommandtwoopt{\citepads}[3][][]{\href{http://adsabs.harvard.edu/abs/#3}%
    {\def\hyper@linkstart##1##2{}%
     \let\hyper@linkend\@empty\citep[#1][#2]{#3}}}
  \newcommandtwoopt{\citetads}[3][][]{\href{http://adsabs.harvard.edu/abs/#3}%
    {\def\hyper@linkstart##1##2{}%
     \let\hyper@linkend\@empty\citet[#1][#2]{#3}}}
  \newcommandtwoopt{\citeyearads}[3][][]%
    {\href{http://adsabs.harvard.edu/abs/#3}
    {\def\hyper@linkstart##1##2{}%
     \let\hyper@linkend\@empty\citeyear[#1][#2]{#3}}}
\makeatother

\usepackage{multirow}
\usepackage{amsmath}
\usepackage{bm}
\usepackage{txfonts}
\newcommand{\met}{$12 + \log$(O/H)}

\newcommand{\ebv}{$E(B-V)$}

\newcommand{\vshock}{v_\text{s}}

\newcommand{\aperturezie}{2"}
\newcommand{\nebularsize}{30\,pc}

\newcommand{\fluxcgs}{erg~s$^{-1}$~cm$^{-2}$}
\newcommand{\ergs}{erg~s$^{-1}$}

\newcommand{\chandra}{\textit{Chandra}}

\newcommand{\hst}{\textit{HST}}

\newcommand{\thegalaxy}{NGC 5408}
\newcommand{\theulx}{NGC 5408~X--1}
\newcommand{\iz}{I\,Zw\,18}

\newcommand{\heii}{He\,{\sc ii}$\lambda$4686}
\newcommand{\nev}{[Ne\,{\sc v}] $\lambda$3426}
\newcommand{\oi}{[O\,{\sc i}]$\lambda$6300}
\newcommand{\nii}{[N\,{\sc ii}]$\lambda$6583}
\newcommand{\sii}{[S\,{\sc ii}]$\lambda$6716,6731}
\newcommand{\oiii}{[O\,{\sc iii}]$\lambda$5007}
\newcommand{\ha}{H$\alpha$}
\newcommand{\hb}{H$\beta$}

\begin{document} 
   \title{Optical IFU spectroscopy of the galaxy NGC~5408: Another case study for the nebular \heii\ problem}
\titlerunning{A case study for the nebular \heii\ problem}

   \author{A. G\'urpide 
          \inst{1,2}, R. Soria\inst{3,4}, D. Schaerer\inst{5,6}, O. Godet\inst{7} \and N. Castro-Segura\inst{8}
          }
          \authorrunning{A. G\'urpide et al.} 
   \institute{Anton Pannekoek Institute for Astronomy, University of Amsterdam, Science Park 904, 1098 XH Amsterdam, The Netherlands
      \and
      School of Physics and Astronomy, University of Southampton, University Road, Southampton SO17 1BJ, UK 
      \and INAF--Osservatorio Astrofisico di Torino, Strada Osservatorio 20, I-10025 Pino Torinese, Italy
      \and Sydney Institute for Astronomy, School of Physics A28, The University of Sydney, Sydney, NSW 2006, Australia
\and Department of Astronomy, University of Geneva, Chemin Pegasi 51, 1290 Versoix, Switzerland
\and CNRS, IRAP, 14 Avenue E. Belin, 31400 Toulouse, France  
\and IRAP/Université of Toulouse/CNRS/CNES, 9 avenue du colonel Roche, 31028 Toulouse, France
\and Department of Physics, University of Warwick, Gibbet Hill Road, Coventry
CV4 7AL, UK}

   \date{}

 
  \abstract
  {The presence of high-excitation nebular lines such as \heii\ or \nev\ in the spectra of metal-poor, star-forming galaxies (SFGs) indicates high-energy sources still play an important role in their ionization budget. Shocks, Wolf-Rayet (WR) stars or populations of accreting X-ray sources -- Ultraluminous X-ray sources (ULXs) and/or X-ray binaries -- have all been proposed as this missing high-energy source, but no consensus has yet been reached. The nearby ($D \sim 4.8$ Mpc), metal-poor ($\sim20$\%$Z_\odot$), blue compact dwarf galaxy NGC~5408 hosts one of the most well-studied ULXs while undergoing vigorous star formation, providing an ideal testbed to examine the so-called nebular \heii\ problem.} 
  {We present MUSE IFU observations of \thegalaxy\ in order to investigate the main sources of ionization responsible for its \heii\ emission. }
   {Through spatially-resolved diagnostics, we disentangle and quantify the various contributions to the nebular \heii\ due to a variety of high-energy sources.}
   {The bulk of the nebular \heii\ ($\sim$40\%) is spatially coincident with WR stars. The ULX itself powers an HeIII region extending $\sim$30 pc, but contributing only $\sim$2\% to the total nebular \heii. We also identify two supernova remnants, but their contribution to the total \heii\ is $\lesssim3$\%; their shock velocities are lower than the limits necessary to produce substantial \heii. We also discover an intriguing faint X-ray source (X--2), which, partially aided by WR stars, contributes a remarkable $\sim$25--27\% to the total \heii\ emission, even more than the bona fide ULX. We also find that in \thegalaxy, the X-rays are not correlated with the \heii\ nebular emission.}
   {Our study joins other spatially-resolved studies of nearby, metal-poor SFGs, suggesting a mixture of sources, mainly ULXs and WR stars, contribute to the nebular \heii\ emission. The discovery of X--2, a seemingly dim ULX, suggests that other, undetectable X-ray sources may be important for the ionization budget in these galaxies.}

   \maketitle
%

\section{Introduction} \label{sec:intro}
NGC~5408 ($z=0.001676$) is an irregular, blue compact dwarf (BCD) galaxy undergoing a violent burst of star-formation \citep{de_vaucouleurs_third_1991}. It was classified as a Wolf-Rayet (WR) galaxy by \citet{masegosa_massive_1991} based on the detection of the `broad bump' emission feature at around 4650\AA, which is a blend of broad lines produced in the winds of these stars. Subsequent studies noted the galaxy was "overluminous" in the X-rays compared to 10 other WR galaxies observed by the ROSAT telescope \citep{stevens_rosat_1998}. Today, we know the reason for this overluminosity is \thegalaxy\ hosts one of the most well-studied and energetic Ultraluminous X-ray source (ULX) in the nearby Universe, \theulx\ \citep{kaaret_radio_2003, soria_ultraluminous_2006, lang_radio_2007, middleton_challenging_2011, pinto_resolved_2016}. 

The relative proximity of \theulx\ together with its bright luminosity in the X-ray band ($L_{X, 0.3 - 10\,\mathrm{keV}} \sim10^{40}$ \ergs) have made it a perfect laboratory to understand super-Eddington accretion and its impact on the environment. \theulx\ is a remarkably persistent source in the X-rays, with a typical luminosity of 10$^{40}$ \ergs\ over yearly timescales \citep[e.g.][]{grise_long-term_2013, gurpide_long-term_2021}. Multi-wavelength observations have revealed several signatures of interaction with the interstellar medium (ISM). 

Optical observations show \theulx\ powers a $\sim$30\,pc photo-ionized nebula showing high-excitation lines of \heii\ and \nev\ \citep{kaaret_photoionized_2009,guo_photoionization_2026}, which incidentally are common features in several BCDs \citep{izotov_detection_2012}. The photo-ionized nebulae, particularly its high-excitation lines, have been used as a calorimeter to estimate the luminosity of the central compact object. \citet{kaaret_photoionized_2009} argued the inferred luminosity was broadly consistent with the flux derived from the observed X-ray spectrum along the line of sight. However, a more recent study has found the nebular fluxes and morphology are incompatible with the line-of-sight spectrum, suggesting the emission from the central source is anisotropic \citep{guo_photoionization_2026}, a hallmark of super-Eddington accretion \citep[e.g.][]{shakura_black_1973,poutanen_supercritically_2007}.

 Radio observations have revealed an optically-thin synchrotron extended radio nebula, requiring an energy of 1$\times$10$^{49}$ erg and interpreted as due to a jet drilling the ISM. In the X-rays, high-resolution spectroscopy has revealed the presence of relativistic ($\sim$0.2c) outflows \citep{pinto_resolved_2016}, though the environment shows no evidence of shocks \citep{cseh_black_2012}. 


The presence of the ULX, showing clear signatures of interaction with the ISM, together with the subsolar metallicity \citep[$\sim$20\% $Z_\odot$;][]{mendes_de_oliveira_k_2006} and relative proximity ($D\sim$5\,Mpc) make \thegalaxy\ an ideal testbed to examine the so-called 'nebular' \heii\ problem \citep{garnett_he_1991}. This long-standing issue arises from attempts to explain observations of metal-poor star-forming galaxies, which often show the presence of high-excitation lines (including \heii\ and \nev), and which require photons in excess of $>$54 eV. There have been various mechanisms proposed to explain its presence \citep{garnett_he_1991}, such as populations of X-ray binaries (XRBs)/ULXs \citep{schaerer_x-ray_2019, simmonds_can_2021}, young stellar populations including binaries \citep{lecroq_nebular_2023}, WR stars \citep{schaerer_about_1996, schaerer_new_1998, guseva_spectroscopic_2000, roy_strong_2025}, hot plasma inside superbubbles blown by young massive star clusters \citep{oskinova_ionization_2022}, radiative shocks from supernova remnants (SNRs) \citep{izotov_detection_2012}, among others, but no single mechanism seems to fit all observables \citep[e.g.][]{guseva_spectroscopic_2000, izotov_detection_2012, senchyna_high-mass_2020, mingozzi_exploring_2025}.

Clues regarding the nature of this high-energy emission have largely come from studies of samples of distant galaxies with limited to no spatial information, where focusing on integrated quantities largely simplifies the analysis \citep[e.g.][]{shirazi_strongly_2012, schaerer_x-ray_2019, senchyna_high-mass_2020, simmonds_can_2021, kouroumpatzakis_gas_2025}. Optical studies have shown the presence of the \heii\ line is often, but not always, associated with WR features \citep{guseva_spectroscopic_2000,papaderos_oxygen_2006, shirazi_strongly_2012, izotov_detection_2012}. The fraction of galaxies showing WR features decreases with decreasing metallicity, suggesting another mechanism must be responsible for the \heii\ emission at low metallicities. Another important clue regarding its origin comes from the observed anti-correlation of \heii\ intensity with metallicity \citep{shirazi_strongly_2012, schaerer_x-ray_2019,plat_constraints_2019}. This led some authors to suggest populations of XRBs or ULXs as the engine behind the nebular \heii\ \citep[e.g.][]{schaerer_x-ray_2019,simmonds_can_2021}, because the production of X-ray emission via accreting X-ray binaries is enhanced at low-metallicities. This is typically quantified via the X-ray luminosity $L_X$ per unit of star-formation rate (SFR), which is observed to increase with decreasing metallicity \citep[e.g.][]{kovlakas_census_2020,lehmer_metallicity_2021}. Further evidence for this scenario is implicit in the work of \citet{kouroumpatzakis_gas_2025}, who found the X-ray and the \heii\ luminosities are well correlated in both star-forming galaxies and galaxies hosting active galactic nuclei (AGNs). However, \citet{senchyna_high-mass_2020} assembled a sample of star-forming galaxies with X-ray detections, carefully examining their spatial association, and found no relationship between \heii/\hb\ and $L_X$/SFR, challenging the idea of X-rays being behind the \heii\ problem.

In recent years, integral-field unit (IFU) spectroscopy instrumentation such as the Multi-Unit Spectroscopic Explorer (MUSE) \citep{bacon_muse_2017} on the Very Large Telescope and the Mid-Infrared Instrument \citep[MIRI;][]{wright_mid-infrared_2023} onboard the \textit{James Webb Space Telescope} (\textit{JWST}) have provided a new window into the problem, by providing both the necessary spatial and spectral information to resolve the high-excitation regions in local galaxies, allowing to spatially associate them with high-energy sources through dedicated multi-wavelength observations. What studies of these type have shown so far is that X-rays are not always correlated with the presence of \heii. Instead, there are seemingly various mechanisms capable of explaining the high-excitation signatures found in the optical and the IR.

For instance, \citet{mayya_detection_2023} found that most of the He\,{\sc iii} regions in the Cartwheel galaxy -- associated with 10 ULXs -- can be explained by photo-ionization by WR stars, while in two of them ULXs may play a dominant role\footnote{In some regions the authors rule out ULXs based on the observed low line ratios (e.g. [O I]$\lambda$6300/\ha) compared to those observed around the ULX NGC~1313~X--1 \citep{gurpide_muse_2022}. We caution this argument is problematic as the spatial scales in which the comparisons are carried out are significantly different, which should be borne in mind when comparing line ratios.}. Similarly, \citet{kehrig_contribution_2021} performed optical IFU spectroscopy of the extremely metal-poor ($\lesssim$3\% $Z_\odot$) BCD galaxy \iz\ and concluded that the ULX in there -- with an observed $L_{X, 0.5-8 \mathrm{keV}} \sim(5-10) \times10^{39}$ erg/s -- is insufficient to explain the whole of the \heii\ nebular emission. Moreover, they found the peak of the He{\sc iii} region to be $\sim$\,200 pc offset from the ULX position. A similar conclusions was reached in the other known extremely metal-poor galaxy, SBS 0335 -- 052E \citep[$Z\sim$4\% $Z_\odot$;][]{izotov_unusually_1990,papaderos_oxygen_2006}, where the photon budget from its ULX \citep[$L_{X,0.5 - 10 \mathrm{keV}} \approx 4\times10^{39}$ \ergs;][]{thuan_chandra_2004} seems also insufficient to explain the whole of the nebular \heii\ emission \citep{kehrig_extended_2018}.

Subsequent spatially-resolved analysis with \textit{JWST} MIRI have found the line ratios in the northern part of \iz\ are well reproduced by a model involving a population of metal-poor binary stars \citep[self-consistently producing XRBs/ULXs;][]{hunt_interstellar_2025}. The southern part instead is well reproduced by several WR stars, or a single WR star similar to the extreme WR-O binary AB37 \citep{tarantino_modeling_2024}, which produces photons at $\sim$ 50 eV in similar numbers to models combining population of metal-poor stars with a ULX \citep{hunt_interstellar_2025}. The case of SBS 0335 -- 052E is less clear, but no ionizing source (e.g. shocks, XRBs, AGN) seems to simultaneously account for the all the MIR line ratios \citep{mingozzi_exploring_2025}. In summary, these studies highlight the importance of the spatial distribution of the gas and suggest a variety of factors likely contribute to the \heii\ emission.
 
Here, combining optical IFU spectroscopy and X-ray observations, we show different mechanisms contribute to the total nebular \heii\ in \thegalaxy: the prototypical ULX \theulx, which despite carrying the bulk of the X-ray emission barely contributes to the nebular \heii; a seemingly dim X-ray source but which was either brighter in the past or which emits anisotropically with its funnel not directed towards our line of sight; and groups of WR stars, which provide the bulk of the \heii\ emission with no associated X-rays. We will also show that at least in this galaxy, SNRs, despite being present, do not play a significant role in the overall \heii\ budget. Our work adds to the increasing evidence that several factors contribute to the appearance of this line in metal-poor star-forming galaxies and that the line is not necessarily correlated with X-rays.

This paper is organised as follows: in Section~\ref{sec:data_reduction} we explain the data employed and its reduction. In Section~\ref{sec:data_analysis} we derive line maps for several diagnostic lines and provide a detail analysis of the high-excitation sources: the ULX environment (Section~\ref{sub:ngc5408x1}), the starburst region (Section~\ref{sub:starburst}) and another region of extended \heii\ south west from the main starburst region (Section~\ref{sub:southwest}). In Section~\ref{sec:discussion} we discuss our results in the context of the nebular \heii\ problem and in Section~\ref{sec:conclusions} we present our conclusions. 

We adopt a distance to the galaxy of 4.8 Mpc \citep{karachentsev_new_2002}, which was measured through the tip of the red-giant branch method. More recent estimates put the galaxy a bit further, at 5.3 Mpc \citep{tully_cosmicflows-2_2013, tully_cosmicflows-3_2016} but we adopt the former measurement for consistency with previous works. Throughout the paper, uncertainties are given at the 1$\sigma$ confidence level, unless stated otherwise.

\section{Data reduction}\label{sec:data_reduction}
\subsection{The Multi-Unit Spectroscopic Explorer}
The galaxy \thegalaxy\ was observed by MUSE in four instances (PI H. Feng), targeting the ULX \theulx. All observations were taken in seeing-limited, Wide Field (1'$\times$1') Extended (WFM-E) Mode configuration, which extends the wavelength range down to $\sim$4650\AA\ compared to the nominal 4800-9300\AA\ range. We downloaded the data cubes from the ESO Science Portal\footnote{\url{http://archive.eso.org/scienceportal/home}}, which provides the data reduced by the automatic dedicated pipeline \citep{weilbacher_data_2020} and ready for scientific analysis. The details of these observations are given in Table~\ref{tab:log_data}. 

During the analysis we identified some issues affecting the reduced dataproducts, including the automatic determination of the FWHM point spread function (PSF) and their absolute flux calibration. In Appendix~\ref{sec:data_quality_appendix} we detail the comparison undertaken and the steps we followed to ensure the absolute flux calibration was correct. Based on the data quality and analysis of the 4 available cubes, we retained and focused mostly on the results from cube ADP.2024-07-27T00:33:08.114, as it had significantly higher signal-to-noise (S/N) compared to the other data cubes. Cube ADP.2024-05-15T08:15:03:656 was used to check the main findings as although it had worse S/N, it had a better angular resolution. The other two cubes were severly affected by strong residuals due to the sky subtraction and an overall much lower S/N. By comparing the results obtained prior to any data correction to the results after the correction, we verified the corrections undertaken in Section~\ref{sec:data_quality_appendix} had a minimal impact on the results obtained from the main cube.


Along with the datacubes, we made use of archival \hst\ images from the Hubble Legacy Archive\footnote{\url{https://hla.stsci.edu/}} taken with the WFCP2 camera in the wide F606W, F814W, F439W and in the narrow F656N filters. These were used mainly to identify the position of the optical counterpart of \theulx\ in the datacubes and aid in the identification of other structures in the field. 

\begin{figure}
    \centering
    \includegraphics[width=\linewidth]{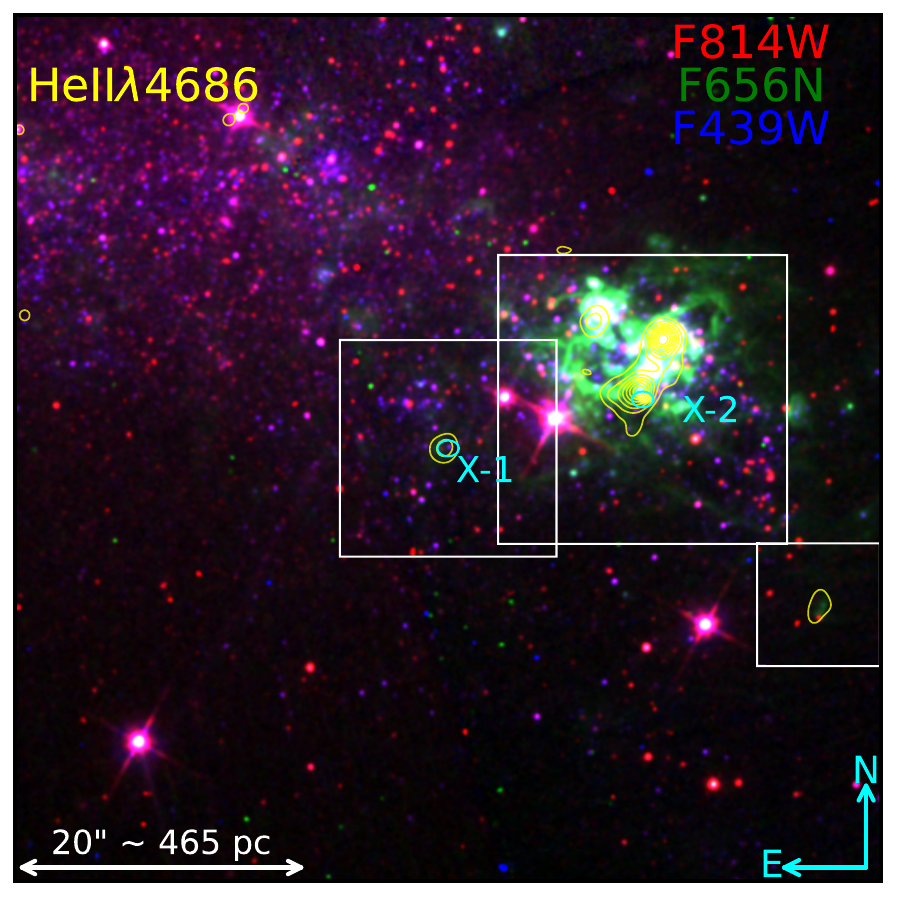}
        \caption{\hst\ false colour RGB images (R = F814W, G = F656N, B = F439W) centred on \theulx\ and encompassing approximately the MUSE FOV footprint (60"$\times60$"). Three regions where high-excitation has been detected are highlighted with white boxes (see Fig.~\ref{fig:hst_rgb_closeup}). The yellow contours show the nebular \heii\ flux derived from the MUSE observations. The cyan ellipses show the positional uncertainty of the ULX \theulx\ and X--2 on the data cube. } \label{fig:hst_rgb}
\end{figure}

In order to align the MUSE and \hst\ images to a common frame of reference, we first aligned the \hst\ images to a common frame of reference using the \texttt{tweakreg} tool from the \texttt{astrodrizzle} package. To this end, we first performed source detection in the F606W filter image, which had the largest field of view and broadest filter. Then the detected sources were cross-matched to those detected in the F814W image and after alignment, a new, expanded catalog of both images was used to cross-match the final image in the F656N filter, which had less sources owing to the narrower filter compared to the other two images. Figure~\ref{fig:hst_rgb} shows a false colour RGB image (R = F814W, G = F656N, B = F439W) centred on \theulx\ and encompassing approximately the footprint of the MUSE observations ($\sim$60"$\times$60").

The optical counterpart of \theulx\ was identified by \cite{lang_radio_2007}, and is depicted in the \hst\ image in Figure \ref{fig:hst_rgb} as a cyan ellipse. To identify the position of the counterpart in the MUSE cube, we used the \hst\ image taken in the WFCP2/F555W filter to correct the astrometry of the cube and register it to the \hst\ coordinates. This particular filter image was used as it had the largest overlap in both wavelength and field of view with the MUSE datacube. To align the cube, we first generated a MUSE image in the F555W filter that we could cross-correlate with the \hst\ image. To this end, we used the \texttt{python} package \texttt{mpdaf} \citep{piqueras_mpdaf_2017} to integrate the MUSE cube in wavelength space, weighting each wavelength by the WFCP2/F555W filter throughput. We then used the task \texttt{adjust\_coordinates} from the same package, to run an autocorrelation function between the F555W MUSE and the \hst\ image. The maximum of the autocorrelation function was used to shift the cube coordinates relative to the \hst\ image and register its coordinates to this reference image. 


The uncertainty on the position of \theulx\ in the cube is a combination of the residual mismatch between the two images and the centroid position uncertainty on the \hst\ image. We estimated the uncertainty arising from the former source of uncertainty by comparing the 2D Gaussian centroid position of the ten brightest stars from the \textit{Gaia} \citep{prusti_gaia_2016} DR3 catalog \citep{vallenari_gaia_2023} common to both \hst\ and MUSE fields. The mean difference in both RA and Dec between the ten pairs of stars was found to be $\delta$RA = 0.25" and $\delta$Dec = 0.18". The uncertainty arising from the centroid uncertainty in the position of \theulx\ (or X--2; see Section~\ref{sub:line_maps}) in the \hst\ image was found to be negligible compared to these values. Therefore we considered them as our final estimate for the 1$\sigma$ positional uncertainty. The cyan circle in Fig.~\ref{fig:hst_rgb} shows the final 3$\sigma$ positional uncertainty of X--1 (and X--2).

\subsection{The Chandra X-ray Observatory}

It has become increasingly clear that the \heii\ nebular problem cannot be tackled without examining the role of the X-ray emission \citep[e.g.][]{kehrig_contribution_2021, kouroumpatzakis_gas_2025}. For this reason, we have also made used of the archival data from the Chandra X-ray Observatory \citep[][]{weisskopf_overview_2002} to aid in the identification of the nature of the ionizing sources and its role in producing the nebular \heii\ line. 

The galaxy \thegalaxy\ was observed by \chandra\ in 9 occasions. The details of these observations are reported in Table~\ref{tab:log_data}. The data was reprocessed using the \textit{chandra\_repro} script with \textsc{CIAO} software \citep{fruscione_ciao_2006,fruscione_ciao_2026} version 4.18 and latest calibration files as of 2026-04-23 (\textsc{CALDB} version 4.12.4).

Our main focus was to identify additional sources of X-rays besides the well-known ULX \theulx. To this end, we carried out the following steps to generate a stack of the archival \chandra\ observations combining the $\sim$67 ks exposure.

We first used the tool \textsc{wavdetect} to detect the sources in each of the individual observations. The tool was run on broadband 0.5 --7 keV images oversampling the ACIS native pixel scale by a factor of 2, since some of the sources of interest were relatively close and near the aimpoint, where the core of the PSF can be smaller than the native ACIS pixel size of 0.492"\footnote{See e.g. \url{https://cxc.cfa.harvard.edu/ciao/why/acissubpix.html}}. We then used \textsc{wcs\_match} and \textsc{wcs\_update} to correct the relative astrometry of the images and align them to the longest-exposure observation (ObsID 11033) based on the detected sources in each image. Finally, we combined the astrometrically-corrected images using the tool \textsc{merge\_obs}. We then re-ran \textsc{wavdetect} on the combined image. We compared the final astrometry from \textit{Chandra} with the \textit{HST} images. We found three X-ray sources with unique matches in the optical images, the ULX, X--2 and 2CXO J140318.8-412231 (see below). The aligment for all three was good, around $\approx$0\arcsec.1, hence we did not apply any further astrometric alignment.

\begin{figure*}
\centering
\includegraphics[width=0.49\linewidth]{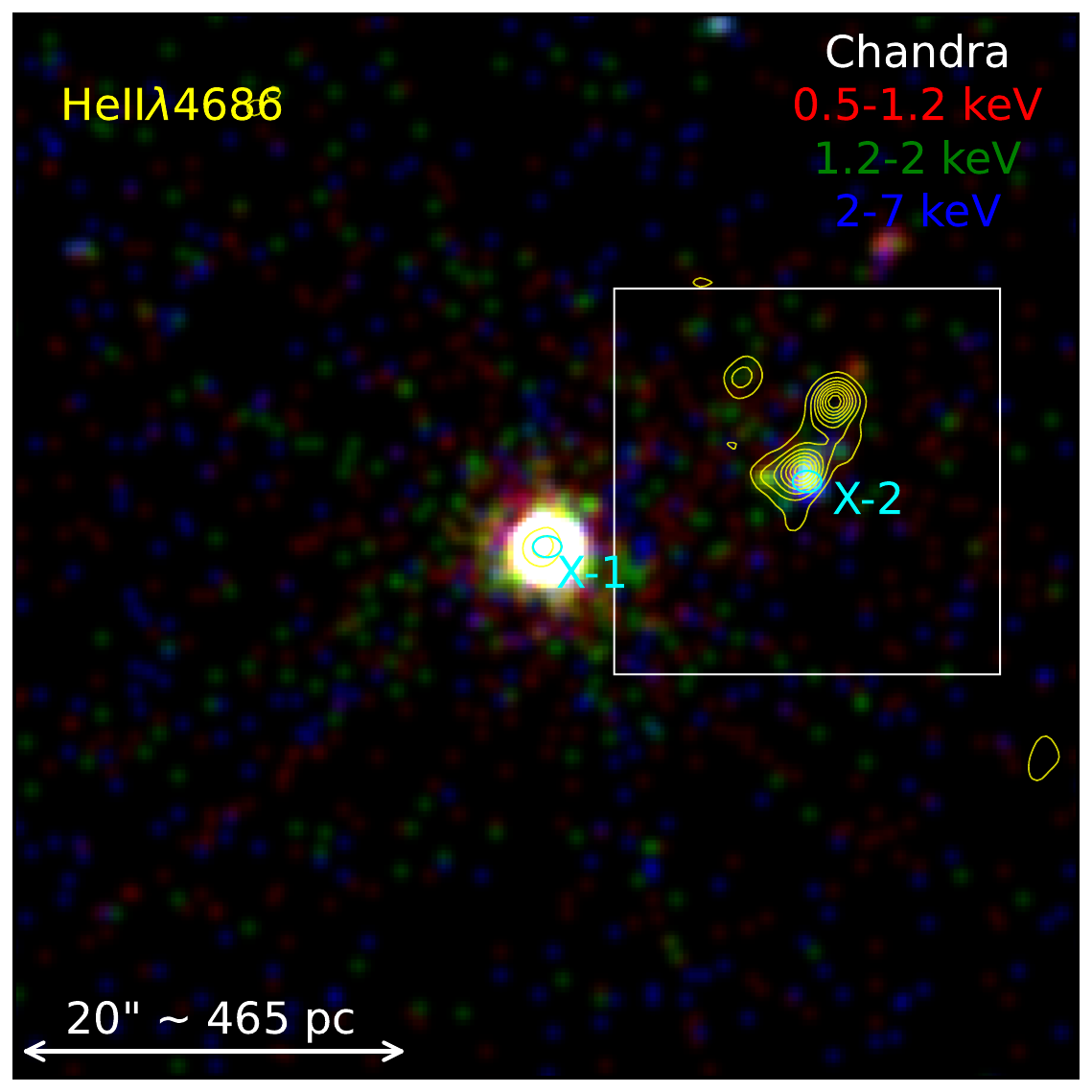}
\includegraphics[width=0.49\linewidth]{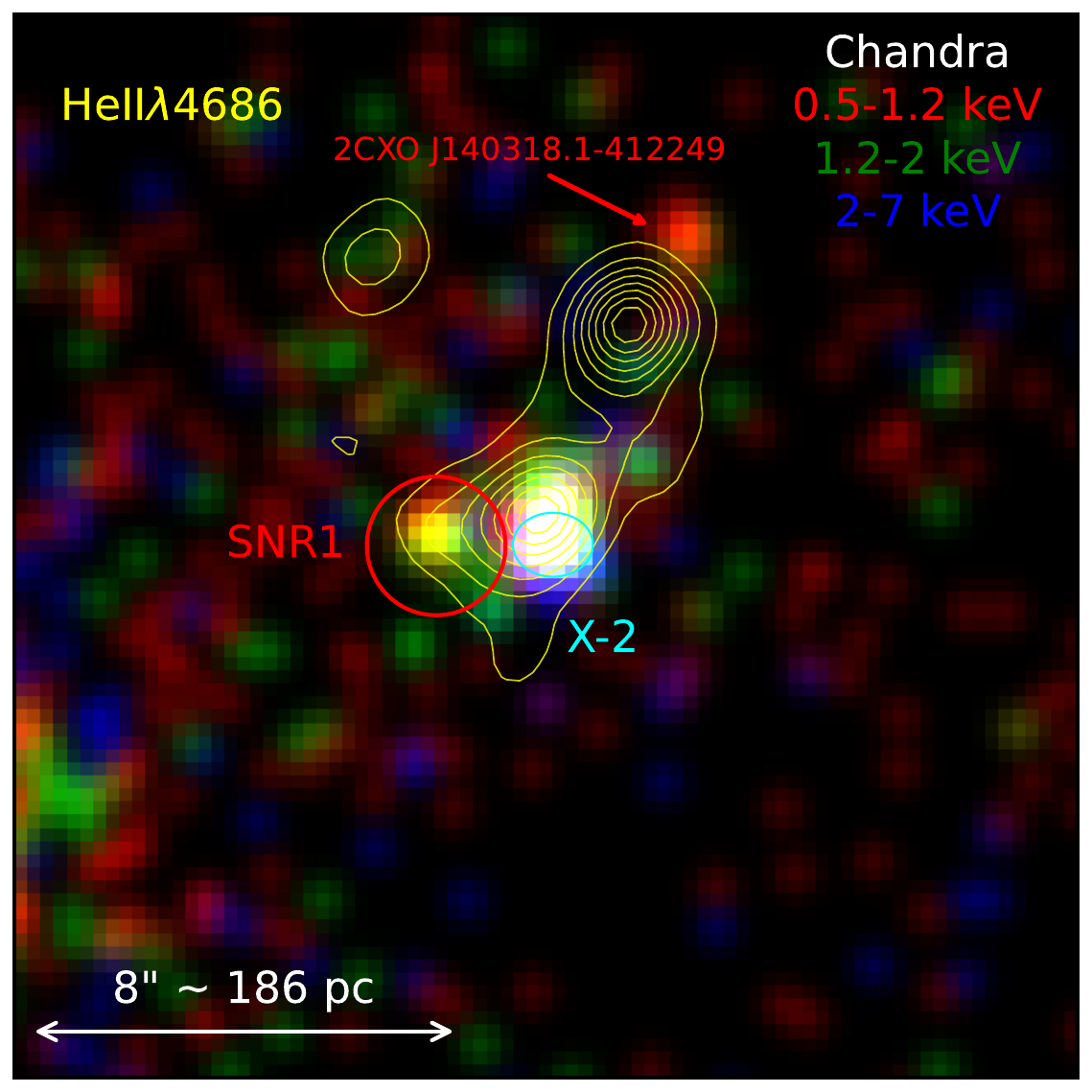}
\caption{Combined \textit{Chandra} RGB image of \thegalaxy, where red, green and blue show the 0.5 - 1.2, 1.2 - 2, and 2 - 7 keV bands, respectively. (Left) Image covering the same region as Fig.~\ref{fig:hst_rgb} in log scale, with the position of \theulx\ and X--2 indicated. (Right) Inset zoomed into the white box showing the same starburst region as in the central panel of Fig.~\ref{fig:hst_rgb_closeup}. The detected sources are marked. The images have been smoothed with a 3$\times3$ Gaussian kernel.} \label{fig:chandra_rgb}
\end{figure*}

Figure~\ref{fig:chandra_rgb} shows the combined \textit{Chandra} RGB image of NGC 5408, where red, green and blue show the 0.5 -- 1.2, 1.2 -- 2, and 2 -- 7 keV bands, respectively. The left panel shows the X-ray image of the same region as shown in Fig.~\ref{fig:hst_rgb} in the main panel. The right panel shows the inset zoomed into the white box highlighting the starburst region, where some sources which will be relevant later in Section~\ref{sub:starburst} have been indicated.

In Table~\ref{tab:source_fluxes}, we list the properties of the sources detected in \thegalaxy\ overlapping with the MUSE footprint. Fluxes (and upper limits of undetected sources) were estimated over the 0.5 -7 keV band using \texttt{srcflux}, assuming a powerlaw $F\propto E^{-\Gamma}$ with a photon index of $\Gamma=1.7$ and a \textsc{tbabs} model component \citep{wilms_absorption_2000} with the hydrogen absorption column $N_{\rm H}$ fixed to the value along the line of sight \citep[$N_{\rm H}$ = 5.3$\times10^{20}$ cm$^{-2}$;][]{hi4pi_collaboration_hi4pi_2016} towards the aimpoint of the \textit{Chandra} observations\footnote{A single value for all sources in the field of view was adopted owing to the coarse resolution of the H{\sc i} maps.}. Suitable source and background apertures for each source were calculated using the 'optimized' option within \texttt{srcflux}. Briefly, source apertures were calculated by simulating the PSF with \texttt{marx} at the source coordinates, and adjusting the aperture size to enclose 90\% of the simulated PSF. Background apertures were taken as an annulus with inner radius excluding 95\% of the PSF and outer radius chosen to enclose 50 counts. All detected sources were included in the analysis, so that neighbouring sources could be dealt with by shrinking source regions to avoid overlapping sources or by excluding them from the background regions.

\begin{table*}
\centering
\caption{Properties of relevant sources detected in \thegalaxy\ overlapping with the MUSE observations. Observed fluxes were calculated over the 0.5 -- 7 keV band using \texttt{srcflux}, assuming a power-law photon index of $\Gamma=1.7$ and Galactic $N_{\rm H}$ along the line of sight. Luminosities were calculated assuming a distance of $4.8$ Mpc.} \label{tab:source_fluxes}
\begin{tabular}{lcccccc}
\hline
\hline
\noalign{\smallskip}
Source & R.A. & Decl. & SRC\_SIG & Net counts & Flux & $L_X$ \\
 & deg & deg &  &  & $10^{-15}$ erg s$^{-1}$ cm$^{-2}$ & $10^{37}$ erg s$^{-1}$ \\
\noalign{\smallskip}
\hline
\noalign{\smallskip}
\theulx & 210.8317 & -41.38299 & 354 & $16787 \pm 138$ & $2232\pm17$ & $615 \pm 5$ \\
X--2 & 210.8266 & -41.38200 & 14.6 & $76 \pm 10$ & $8\pm1$ & $2.4\pm0.3$ \\
2CXO J140318.1-412249 & 210.8258 & -41.38042 & 4.2 & $10\pm 3$ & $1.4^{+0.5}_{-0.4}$ & $0.38^{+0.2}_{-0.1}$ \\
2CXO J140321.7-412243 & 210.8405 & -41.37880 & 2.96 & $6 \pm 3$ & $1.0^{+0.5}_{-0.4}$ & $0.3\pm0.1$ \\
2CXO J140318.8-412231 & 210.8283 & -41.37542 & 6.32 & $16 \pm 4$ & $2.2^{+0.7}_{-0.6}$ & $0.6\pm0.2$ \\
SNR1 & 210.8274 & -41.38194 & 5.4 & $19 \pm 5$ & $2.2^{+0.6}_{-0.5}$ & $0.6\pm0.2$ \\
2CXO J140318.0-412242 & 210.8252 & -41.37866 & 5.63 & $15 \pm 4$ & $3.7^{+0.9}_{-0.7}$ & $1.0\pm0.2$ \\
\noalign{\smallskip}
\hline
\noalign{\smallskip}
WR1 & 210.82794 & -41.38034 & - & - & $<1.52\tablefootmark{a}$ & $<0.4$ \\
WR2 & 210.82614 & -41.38078 & - & - & $<0.9$ & $<0.3$ \\
SNR2 & 210.82954 & -41.38117 & - & - & $<1$ & $<0.3$ \\
\noalign{\smallskip}
\hline
\end{tabular}
\tablefoot{\tablefoottext{a}{3$\sigma$ upper limit.} \\
}
\end{table*}

\section{Data analysis and results}\label{sec:data_analysis}

\subsection{Line maps} \label{sub:line_maps}
In order to derive physical quantities from the main nebular lines, we employed a pixel-by-pixel Gaussian line weighted-least-square residual ($\chi^2$) fitting approach, based on the \texttt{python} package \texttt{lmfit}. We modelled each emission line with a single Gaussian component, which was sufficient for most of the galaxy (see below discussion on the goodness of the fit and Sections~\ref{sub:ngc5408x1} and ~\ref{sub:starburst} for more detail line broadening analysis). We fitted the major emission lines that had noticeable extended emission after a preliminary inspection of the cube. The fit was performed in six groups of neighbouring lines, splitting the spectral range around them so the continuum could be approximated by a simple function in each group (see below). The groups of lines thus considered, in ascending wavelength order, were: \heii\ + [Ar {\sc iv}]$\lambda$4711,4740, \hb\ + [O {\sc iii}]$\lambda4959,5007$, [O {\sc i}]$\lambda$6300,6363 (along with the atmospheric lines at O {\sc i}]$\lambda$6300,6363 which we fixed to zero redshift) + [S {\sc iii}]$\lambda$6312, \ha\ + [N {\sc ii}]$\lambda6548,6583$, He{\sc i}$\lambda$6678 + [S {\sc ii}]$\lambda$6716,6731,  and [S {\sc iii}]$\lambda$9069.


For each spaxel, we adjusted the continuum based on the complexity of the data by performing two set of fits: one where the continuum was modelled with a constant and one where it was modelled with a linear function. We used the Bayesian Information Criterion \citep{schwarz_estimating_1978}:
\begin{equation}\label{eq:BIC}
    \mathrm{BIC} = k \ln n + \chi^2
\end{equation}
to adjust the continuum complexity to the data quality. Here $k$ is the number of model parameters, $n$ the number of spectral datapoints in the spaxels and $\chi^2$ is the usual likelihood for Gaussianly distributed data. We chose to keep the more complex continuum model in cases where the difference between the two fits fulfilled $\Delta $BIC $>$6, which is a typical threshold to consider the alternative, more complex model as strongly favoured.

The lines had their fluxes, dispersion and line-of-sight velocity (which we initially set to the expected line position based on the redshift of the galaxy) free to vary, except for the doublets ([Ar {\sc iv}]$\lambda\lambda$4711,4740, [O \textsc{iii}]$\lambda\lambda4959,5007$, [O {\sc i}]$\lambda\lambda6300,6363$, [N {\sc ii}]$\lambda\lambda6548,6583$, [S {\sc ii}]$\lambda\lambda$6716,6731) which had their line-of-sight velocity and dispersion tied. For the doublets with large critical densities, the relative fluxes were fixed by the theoretical branching ratios set by the radiative decay probabilities \citep{osterbrock_astrophysics_2006} (although some room was left to account for deviations introduced by the data quality, extinction and/or partial collisional de-excitation). The velocity of the lines was constrained to $\pm$400 km s$^{-1}$ from the expected position based on the systemic redshift. The full-width half-maximum (FWHM) of all lines was bracketed between 0.7$\times$FWHM$_\mathrm{inst}(\lambda)<$ FWHM < 4$\times$FWHM$_\mathrm{inst}(\lambda)$ to avoid fitting noise. Here FWHM$_\mathrm{inst}$ represents the FWHM of MUSE line-spread function, which can be parametrized as \citep{bacon_muse_2017}:
\begin{equation}
    \mathrm{FWHM}_\mathrm{inst} (\lambda) = 5.866 \times10^{-8} \lambda^2 - 9.187 \times 10^{-4} \lambda + 6.04
\end{equation}
where $\lambda$ is the observed wavelength in angstroms. The dispersion maps were then corrected for instrumental broadening by subtracting in quadrature the FWHM$_\mathrm{inst}$ to the observed value. Finally, in order to reflect the local velocity of the gas, we corrected the line-of-sight velocity values from the system redshift following \citet{davis_deriving_2014}.

\begin{figure}
    \centering
    \includegraphics[width=0.49\textwidth]{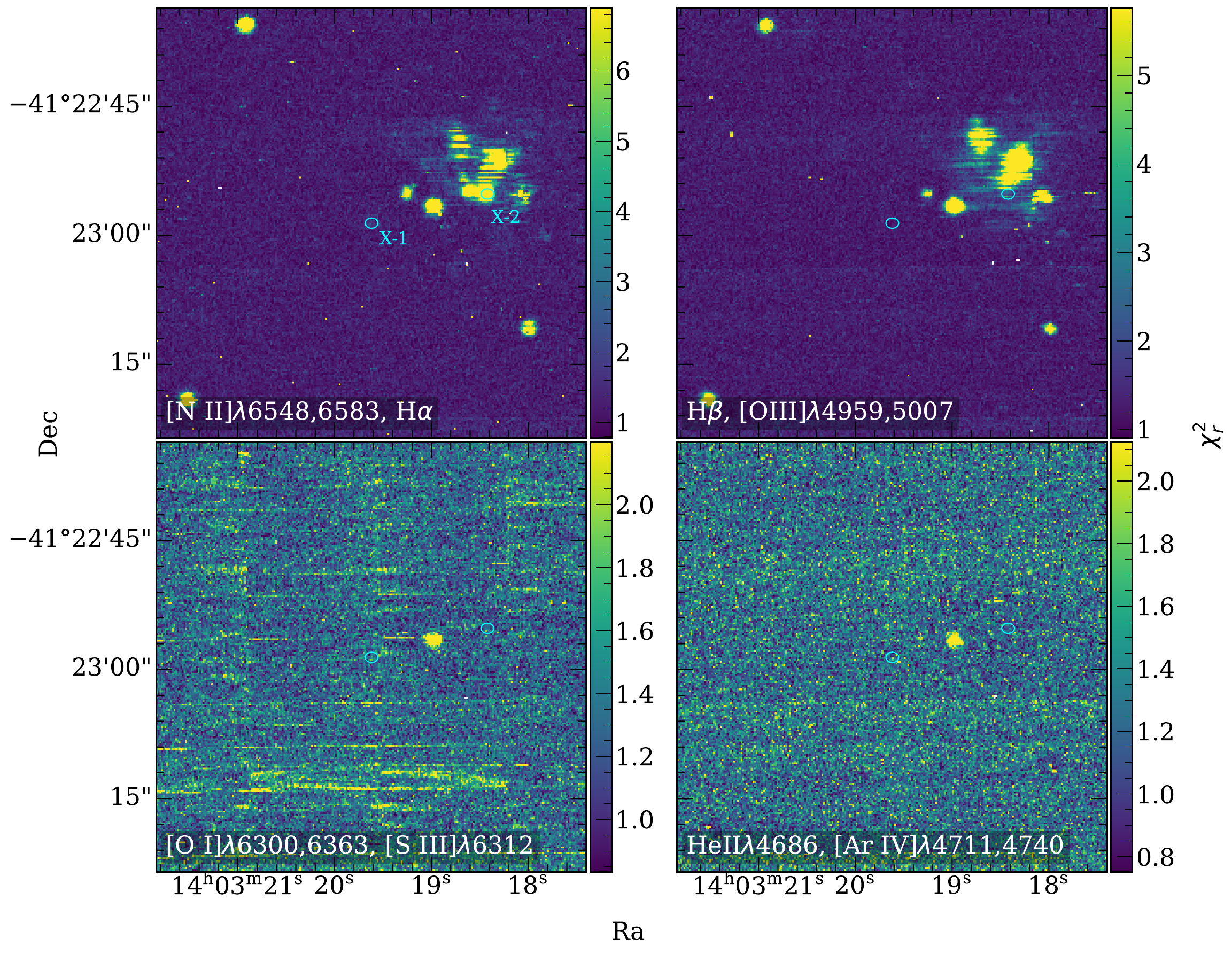}
    \caption{Reduced $\chi^2$ ($\chi^2_r$) of the most prominent group of lines that were fitted together. The cyan circles indicate the 3$\sigma$ positional uncertainty of both X-1 and X-2.}
    \label{fig:chi2maps}
\end{figure}

Figure~\ref{fig:chi2maps} show the resulting reduced $\chi^2$ ($\chi^2_r = \chi^2$/dof, where dof are the degrees of freedom of the model) for four of the major groups of lines considered. The location and 1$\sigma$ positional uncertainty of both sources is shown as cyan circles. We can see that most of the lines are well described with a single Gaussian component. Most of the areas with high $\chi^2_r$ are due to stars (cf. Fig.~\ref{fig:hst_rgb}), where the continuum is not well approximated by a linear function, particularly for the groups encompassing a broad wavelength range (e.g. [N II]$\lambda$6548,6583,\ha). These are nevertheless absent of emission line and are filtered out when considering the S/N of the lines (see below). The only exception where the single Gaussian component is not a good description of the emission lines is a region south-east of the main starburst region (including X--2; see in particular the \ha\ map), which indicates the lines are broadened in this area. We return to this point in Section~\ref{sub:starburst}, but for now we note that most of the emission is well captured by the single Gaussian line component.

\begin{figure*}
    \centering
\includegraphics[width=0.99\textwidth]{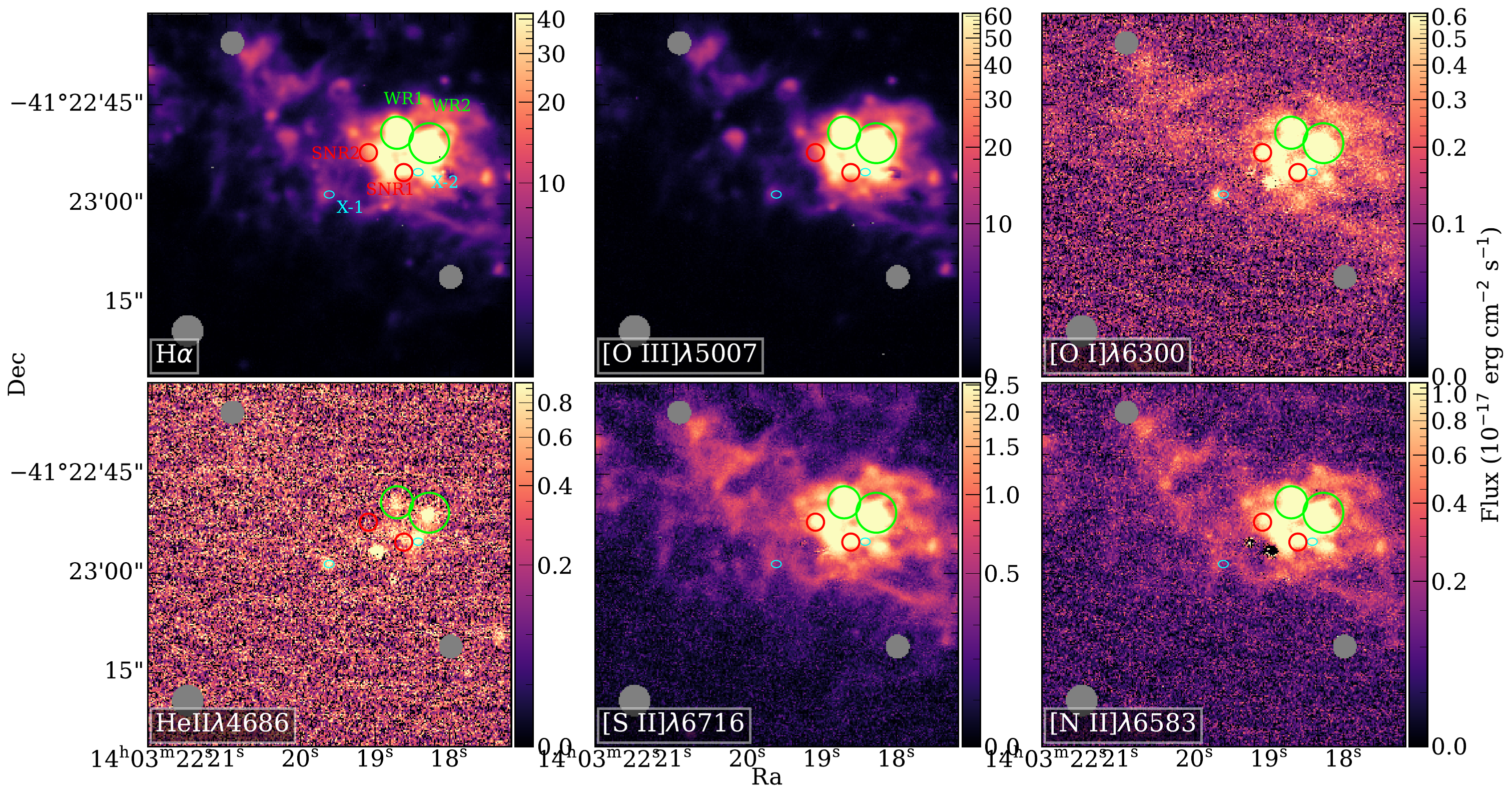}
    \caption{Flux maps for (clockwise direction) \ha, [O~III]$\lambda$5007 , [O~I]$\lambda$6300, \heii, [S~II]$\lambda$6716 and [N II]$\lambda$6583. The cyan ellipse indicate the position of \theulx\ and NGC~5408~X--2 and their 3$\sigma$ positional uncertainty (see text for details). The map are shown unsmooth and without masking low S/N pixels so that the noise level can be appreciated. The grey pixels correspond to three bright stars which have been masked.}
    \label{fig:flux_maps}
\end{figure*}

\begin{figure*}
    \centering
\includegraphics[width=0.99\textwidth]{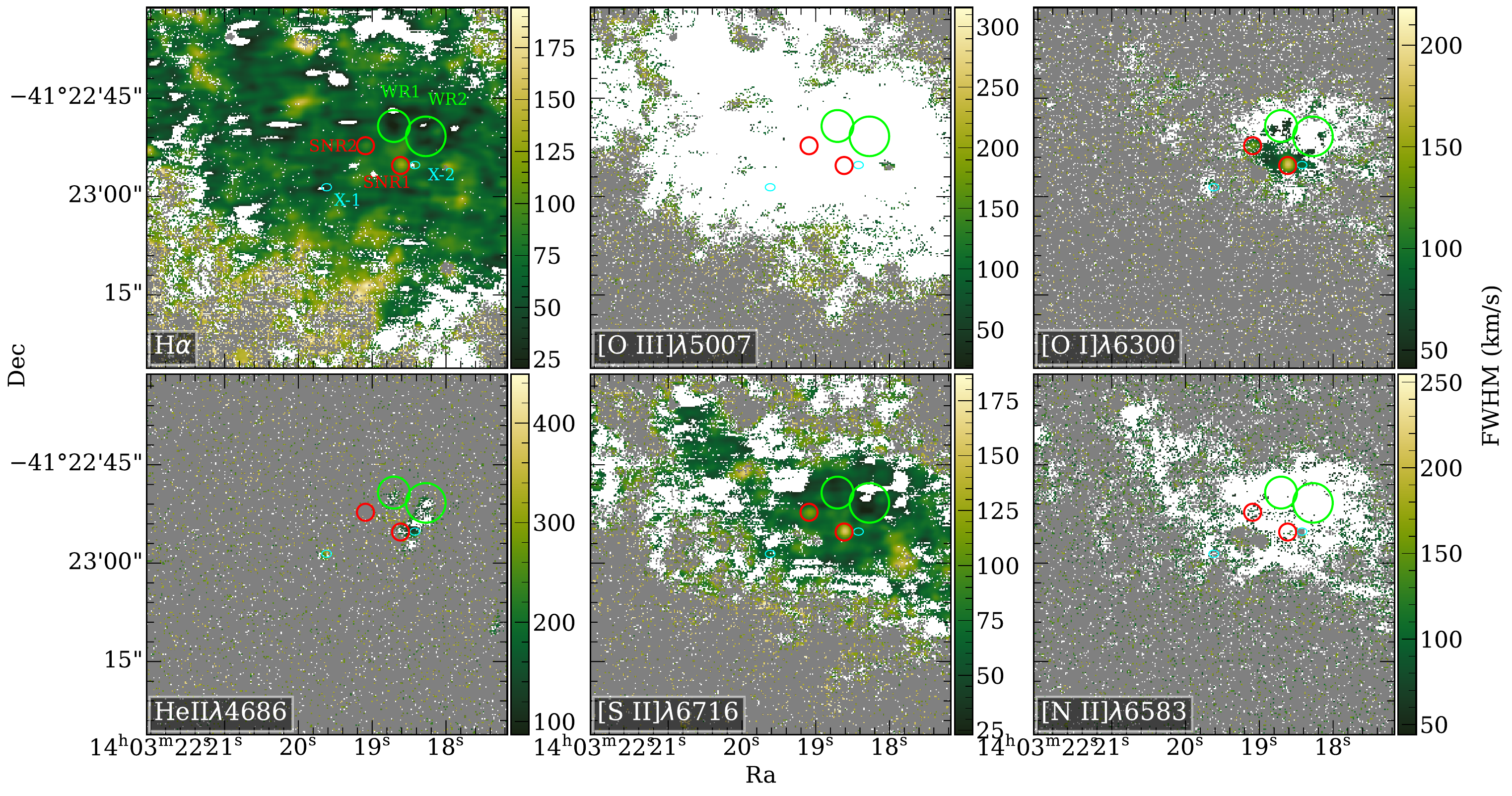}
    \caption{As per Figure \ref{fig:flux_maps} but showing the instrumental-corrected line dispersion or broadening (FWHM). Undetected (S/N $<3$) and unresolved lines are shown as grey and white pixels, respectively. The maps have been smoothed with a 2$\times$2 Gaussian kernel for visual purposes.}
\label{fig:dispersion_maps}
\end{figure*}

\begin{figure*}
    \centering
\includegraphics[width=0.99\textwidth]{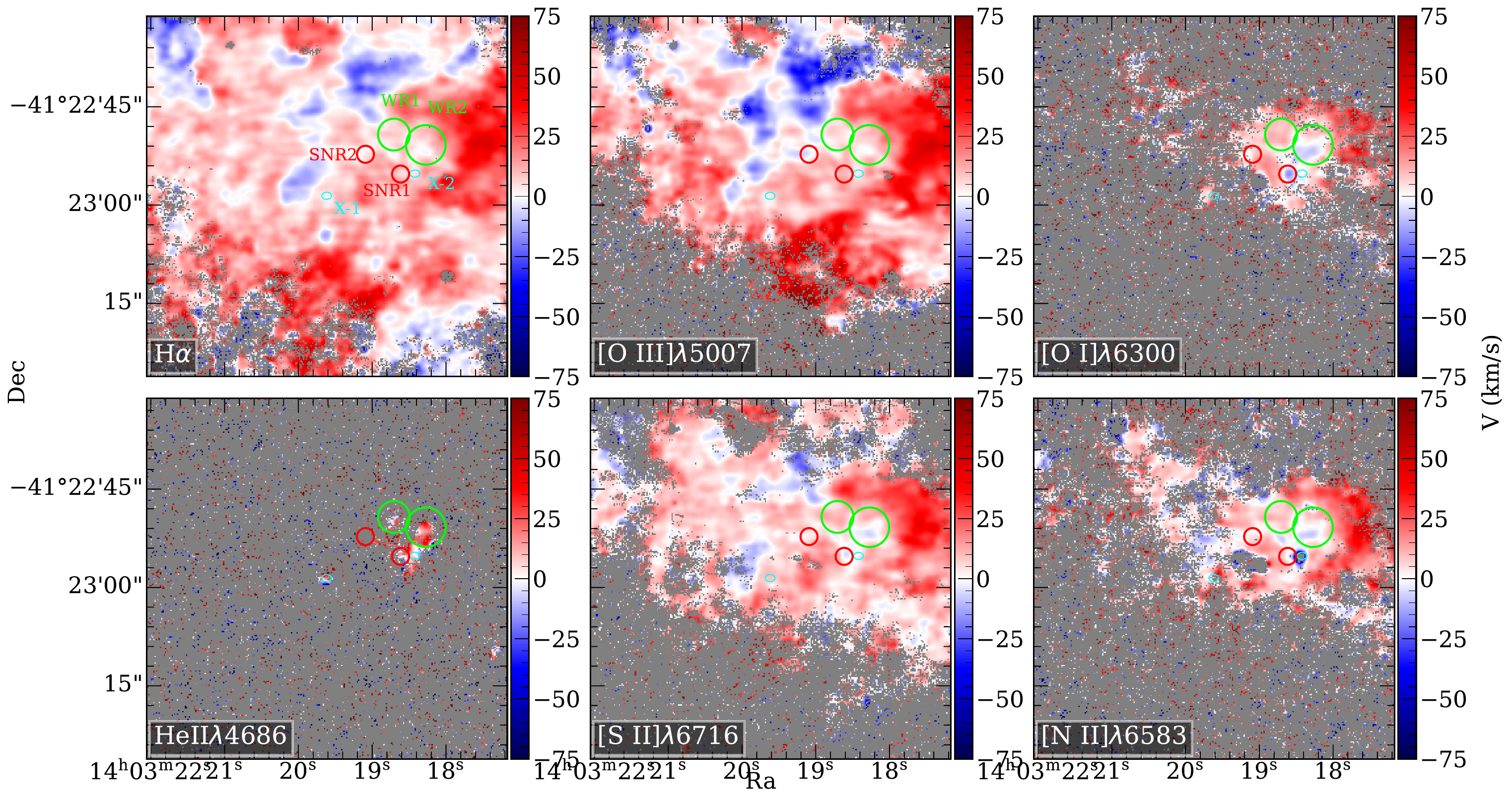}
    \caption{As per Figure \ref{fig:dispersion_maps} but showing the local (i.e. systemic-redshift corrected) line-of-sight velocity.}
    \label{fig:vel_maps}
\end{figure*}

Figures~\ref{fig:flux_maps}, \ref{fig:dispersion_maps} and \ref{fig:vel_maps} show the resulting maps for the line flux, dispersion and line-of-sight velocity of six of the most relevant lines. Pixels with a line detection S/N below 3 have been masked. The S/N of each line in each pixel was calculated as the ratio of the line peak to the root-mean-square of the fit residuals neighbouring the line (around 10$\sigma$ from the line centroid, where $\sigma$ was the line width). A threshold of S/N = 3 was found satisfactory in keeping those pixels where the line was clearly above the noise. We further rejected about $\lesssim0.5$\% of pixels where, despite being no obvious astrophysical signal, the fit converged to an unphysically narrow line, which nonetheless succeeded in minimizing the $\chi^2$. This occurred mostly in the spaxels at the edges of the cube where there was a high amount of invalid pixels in the spectra. We successfully flagged these cases through the coefficient of determination between the observed data ($y$) and the line model ($f(x)$):
\begin{equation}
    R^2 = 1 - \frac{\sum_i(y_i - f(x_i))^2}{\sum_i(y_i - \bar{y})^2}
\end{equation}
Here the sum runs over the spectral datapoints in a given spectrum. The $R^2$ is a simple estimate of how better a given model performs compared to a simple horizontal line equal to the data mean $\bar{y}$. These unphysical fits were all clearly worst than a simple constant continuum, and as a result they were all successfully filtered by keeping detections with $R^2 > 0$.

From the Figures, we can distinguish three main areas of enhanced high-excitation activity, which can be clearly seen in the \heii\ flux map (Fig.~\ref{fig:flux_maps} left bottom panel): the area around the ULX \theulx, the starburst region near X--2 and another region west of the main starburst region. In Fig.~\ref{fig:hst_rgb} these three regions are highlighted by the yellow contours tracing the \heii\ emission and three white squares and Figure~\ref{fig:hst_rgb_closeup} shows close-up views of these three regions. In Appendix~\ref{sec:tableratios} we provide the line ratios derived from spectra extracted for the galaxy as a whole, a 2" region around \theulx\ (see Section~\ref{sub:ngc5408x1}), the starburst region (Section~\ref{sub:starburst}), the regions associated with WR stars (Section~\ref{sub:wr_stars}), the peak of the \heii\ next to X-2 (Section~\ref{sub:x2}) and the region west of the main starburst region (Section~\ref{sub:southwest}). We also show the spectra extracted from the various regions discussed in Fig.~\ref{fig:spectra_all}. In the following, we discuss these three areas separately, focusing on identifying the sources of high-excitation.

\begin{figure*}
    \includegraphics[width=0.32\textwidth]{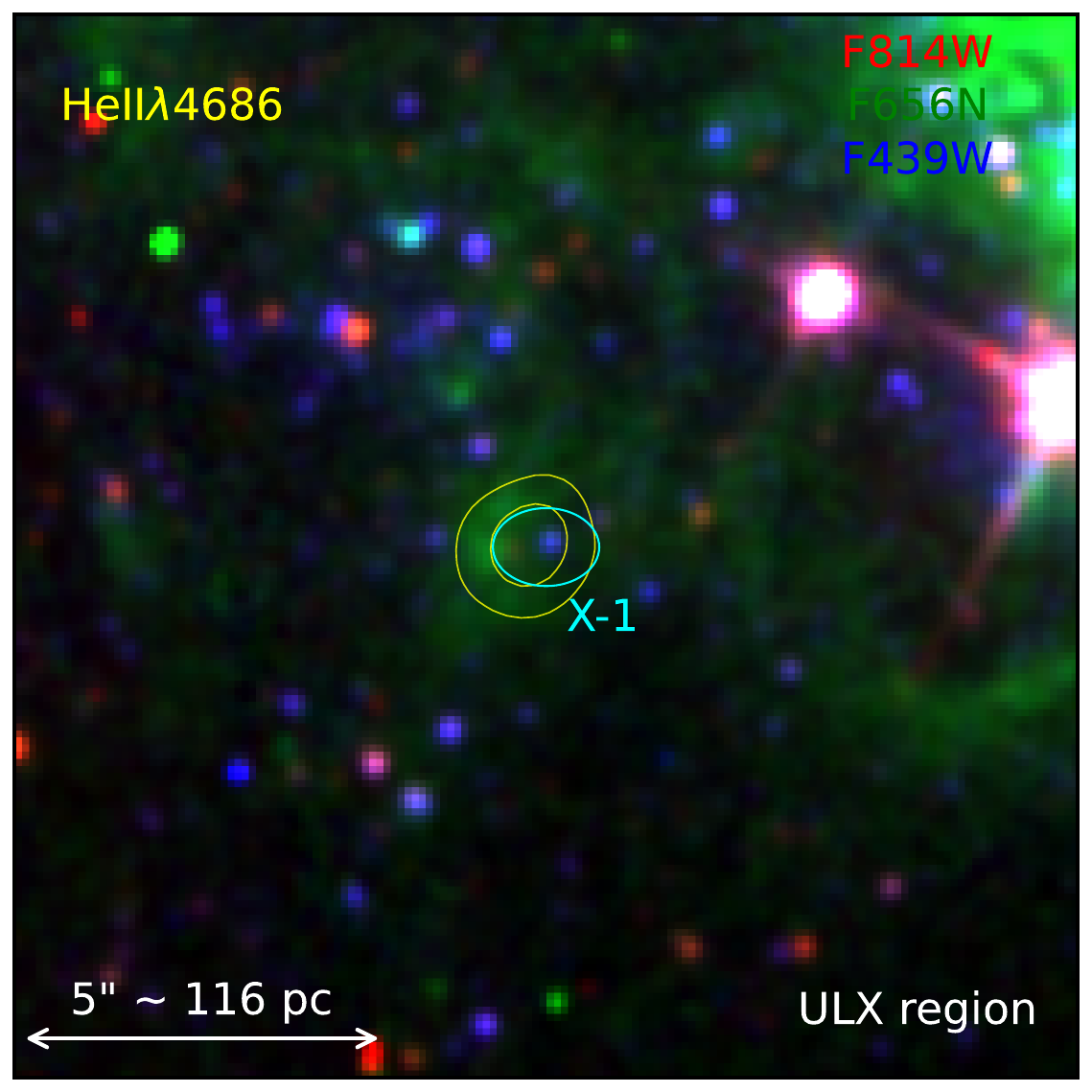}
    \includegraphics[width=0.32\textwidth]{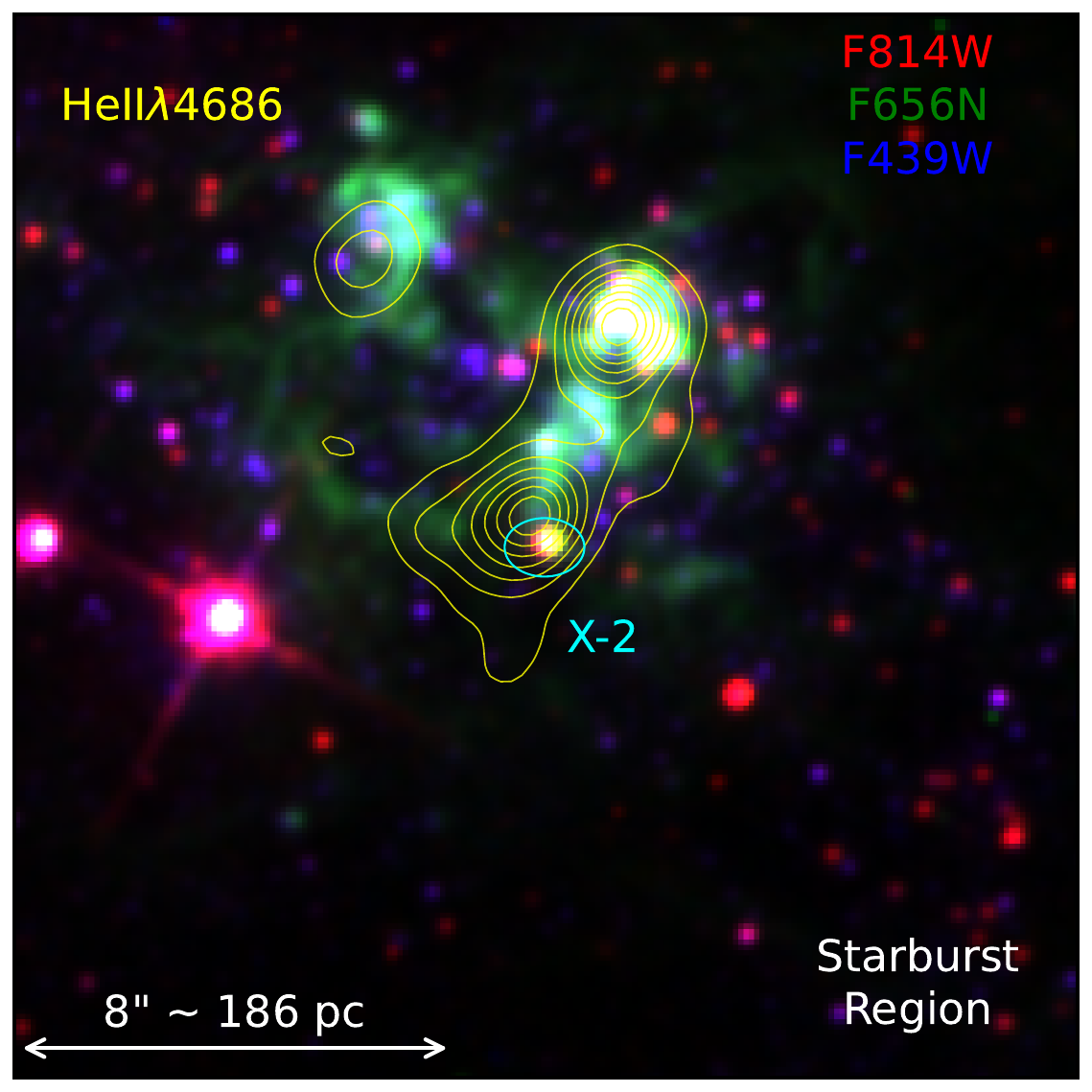}
    \includegraphics[width=0.32\textwidth]{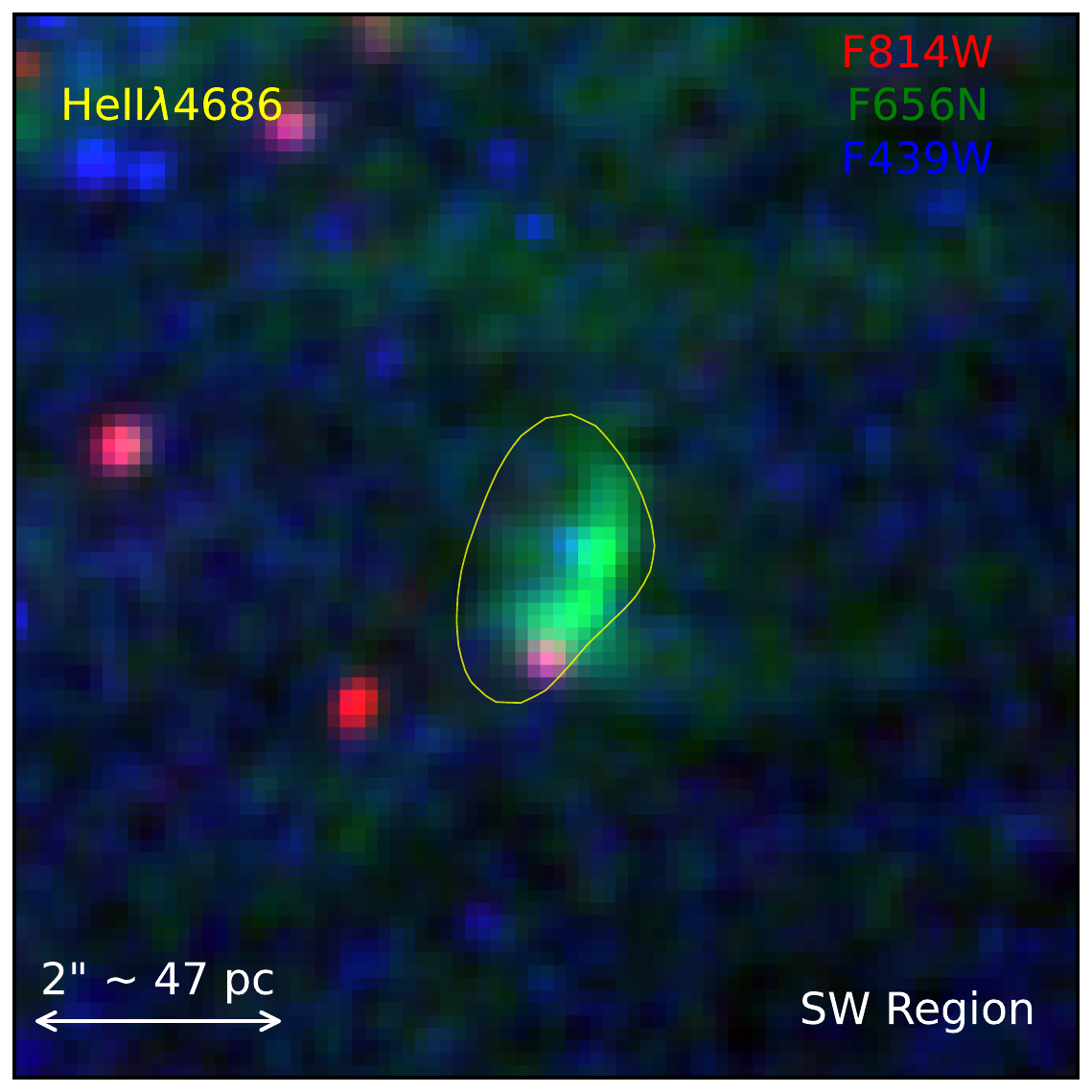}
\caption{Close-up views of the three high-excitation regions identified in Fig.~\ref{fig:hst_rgb} and highlighted with three white squares. (Left) Close-up of the leftmost white square on the main Figure, centered on the \theulx\ and showing a 15"$\times$15" region. (Center) Close-up of the main starburst region (central square on the main Figure), centered on X--2 and showing a 20"$\times$20" region. (Right) Close-up of the rightmost white square on the main Figure where nebular \heii\ is also detected, showing a 8.5"$\times$8.5" region. Symbols and colours as per Fig.~\ref{fig:hst_rgb}.}
\label{fig:hst_rgb_closeup}
\end{figure*} 

\subsection{The ultraluminous X-ray source \theulx}\label{sub:ngc5408x1}
\begin{figure*}
    \centering   
    \includegraphics[width=0.99\textwidth]{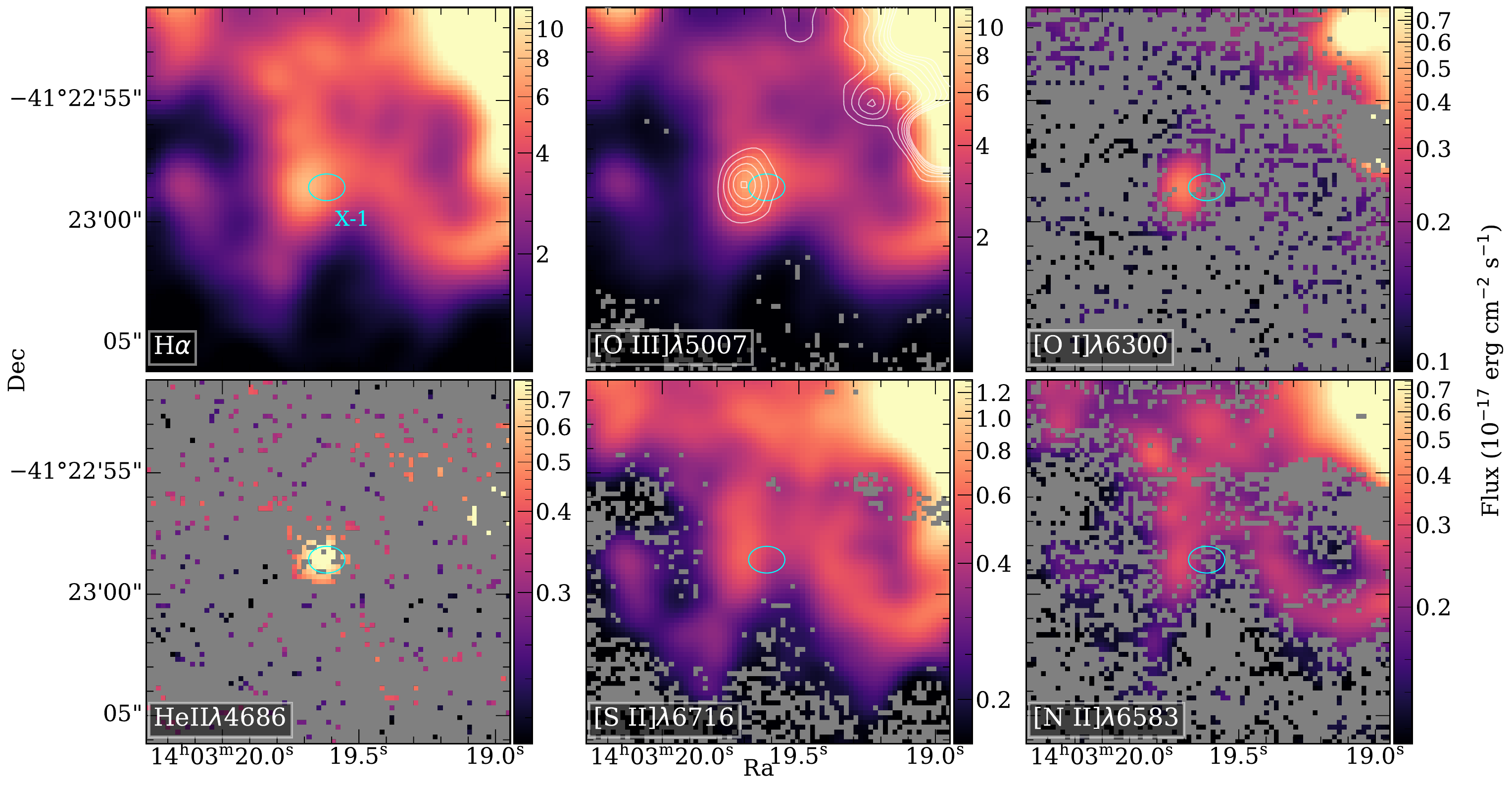}
    \caption{As per Fig.~\ref{fig:flux_maps} but showing a 15"$\times$15" region around \theulx.The maps have been smoothed with a 2$\times$2 Gaussian kernel and pixels with a S/N<3 have been masked and are shown in grey. The contours on the \oiii\ map correspond are derived from the \oi\ map.}
    \label{fig:ngc5408x1_maps}
\end{figure*}

Figure~\ref{fig:ngc5408x1_maps} shows a close-up of Fig.~\ref{fig:flux_maps}, showing a 15"$\times$15" region around \theulx\ corresponding to the region shown in Fig.~\ref{fig:hst_rgb_closeup} (leftmost white box in Fig.~\ref{fig:hst_rgb}). We can see that the IFU spatial information provides effectively a much more detailed picture of the photo-ionized nebula reported by \citet{kaaret_photoionized_2009} through long-slit spectroscopy. These authors reported that the peak of the \hb\ and \oiii\ lines was offset with respect to the source, which was instead coincident with the peak of the \heii\ emission. Here the spatial maps clearly support these findings, as we can see lower-ionization lines such as \oiii, \oi, \ha\ peak east to the source. Instead \theulx\ seems embedded in the He{\sc iii} region. The spatial offset in \oiii\ and \ha\ is also consistent with \hst\ narrow-band observations in the \oiii\ filter \citep{grise_optical_2012} (see also the left panel of Fig.~\ref{fig:hst_rgb_closeup}). 

The fact that lower-ionization lines peak further from the source is expected from EUV/X-ray photo-ionization \citep[e.g.][]{gurpide_muse_2022, gurpide_quasi-isotropic_2024}. \heii, with its higher ionization potential, is produced in a more compact region closer to the source, while lower-ionization lines are produced progressively further from it as the incident flux is diluted and absorbed as it penetrates through the nebula. The fact that we observe strong emission from neutral atoms -- \oi\ -- to the east of the source suggest the nebula is radiation bounded in that direction. The size of the nebula in this direction is about 1.5" or 35\,pc at 4.8 Mpc. Instead, the fact that low-ionization lines are not observed west from the source (see in particular the \oi\ line map) and along the line of sight suggests the nebula is density bounded in these directions.

In order to investigate whether the He\,{\sc iii} region was extended, we first fitted a 2D circular Moffat profile to the \heii\ flux map, fixing the $\beta$ index to the average value derived from the white light images ($\beta = 3.2$; Section~\ref{sec:data_quality_appendix}). We found the FWHM of the region to be $=1.39\pm0.31$" or $\sim$32\,pc at 4.8 Mpc. We then derived the instrumental PSF FWHM as a function of wavelength performing similar fits to the five bright stars in the field (Fig.~\ref{fig:hst_rgb}), with the same $\beta$ index as for the \heii\ region. To increase the SNR we rebinned the cube every 75 channels (93.75\AA) and for each image the FWHM PSF was derived in this manner.

\begin{figure}
    \centering
    \includegraphics[width=0.99\linewidth]{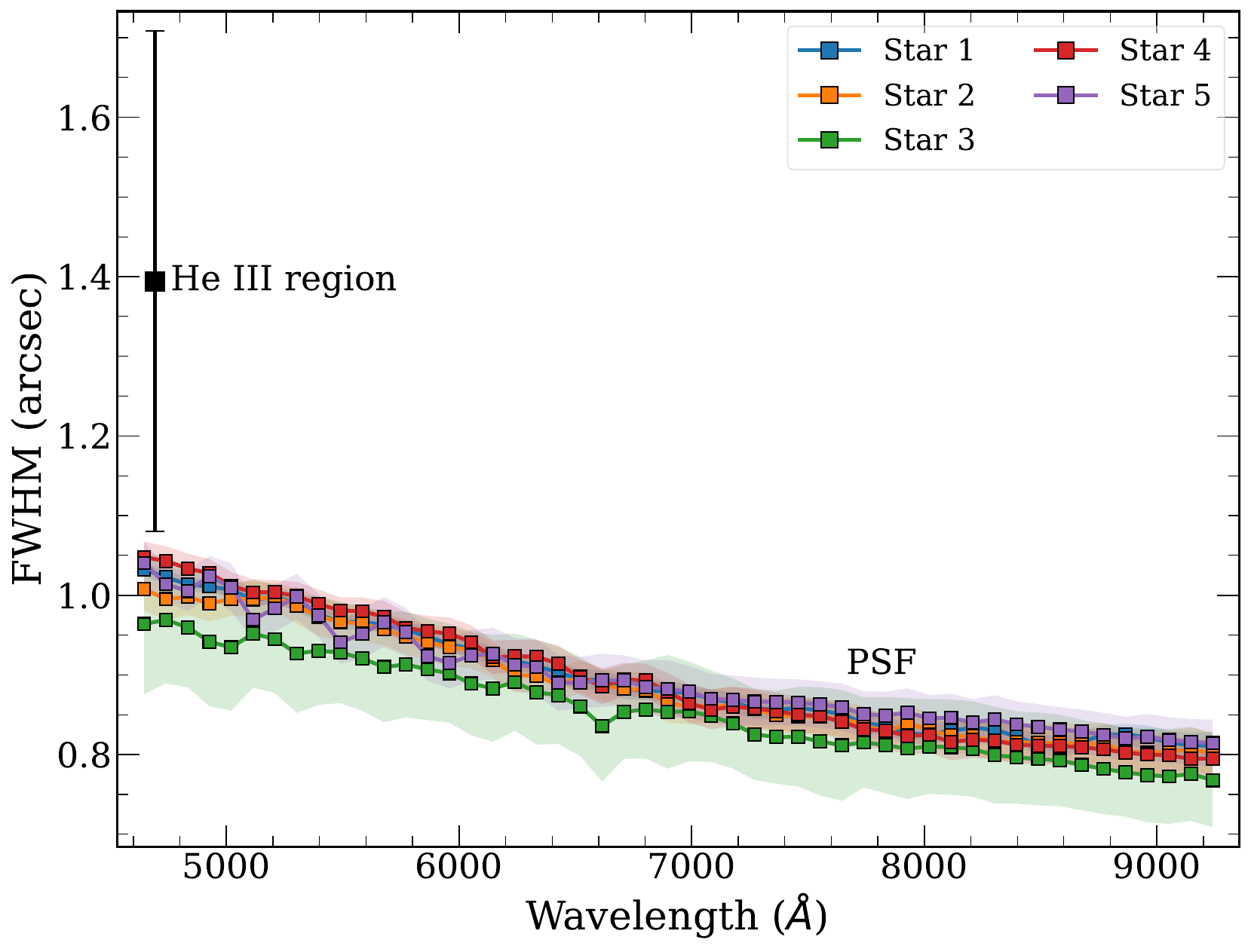}
    \caption{The estimated FWHM of the He{\sc iii} region around \theulx\ compared to the wavelength-dependent PSF FWHM derived from the five bright Galactic stars visible in Fig.~\ref{fig:hst_rgb}. A Moffat profile was employed to approximate the instrumental PSF. The He{\sc iii} region is marginally extended compared to the PSF.}
    \label{fig:psf_comparison}
\end{figure}

Figure~\ref{fig:psf_comparison} shows a comparison between the estimated FWHM of the He{\sc iii} region and that obtained from the stars. This shows
the region is marginally larger than the PSF and therefore extended. The angular size of the He{\sc iii} region is in excellent agreement with that reported by \citet{kaaret_photoionized_2009}. We also analysed Cube 1 in a similar manner, and although we found the region to be extended at larger confidence, the result is highly uncertain due to the region being being poorly detected in this dataset. By convolving a 2D Gaussian with the PSF Moffat profile, we find an intrinsic size of $1.00\pm0.05$\arcsec\ or $\sim$23 pc (the uncertainty comes from bootstrapping the PSF uncertainties). We found consistent results employing a 2D Gaussian for both the region and the PSF.. 

\begin{figure*}
    \centering
    \includegraphics[width=0.46\textwidth]{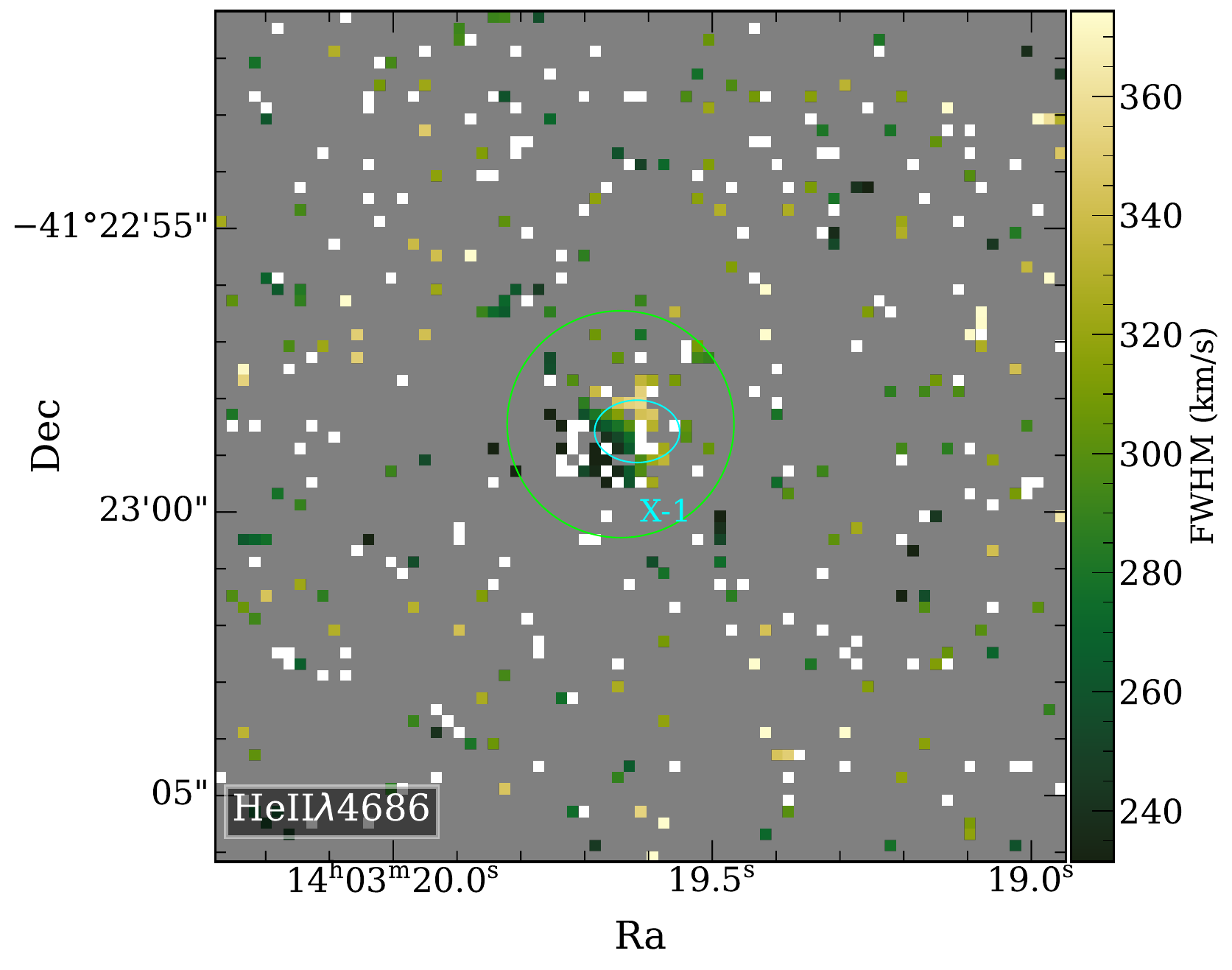}
    \includegraphics[width=0.48\textwidth]{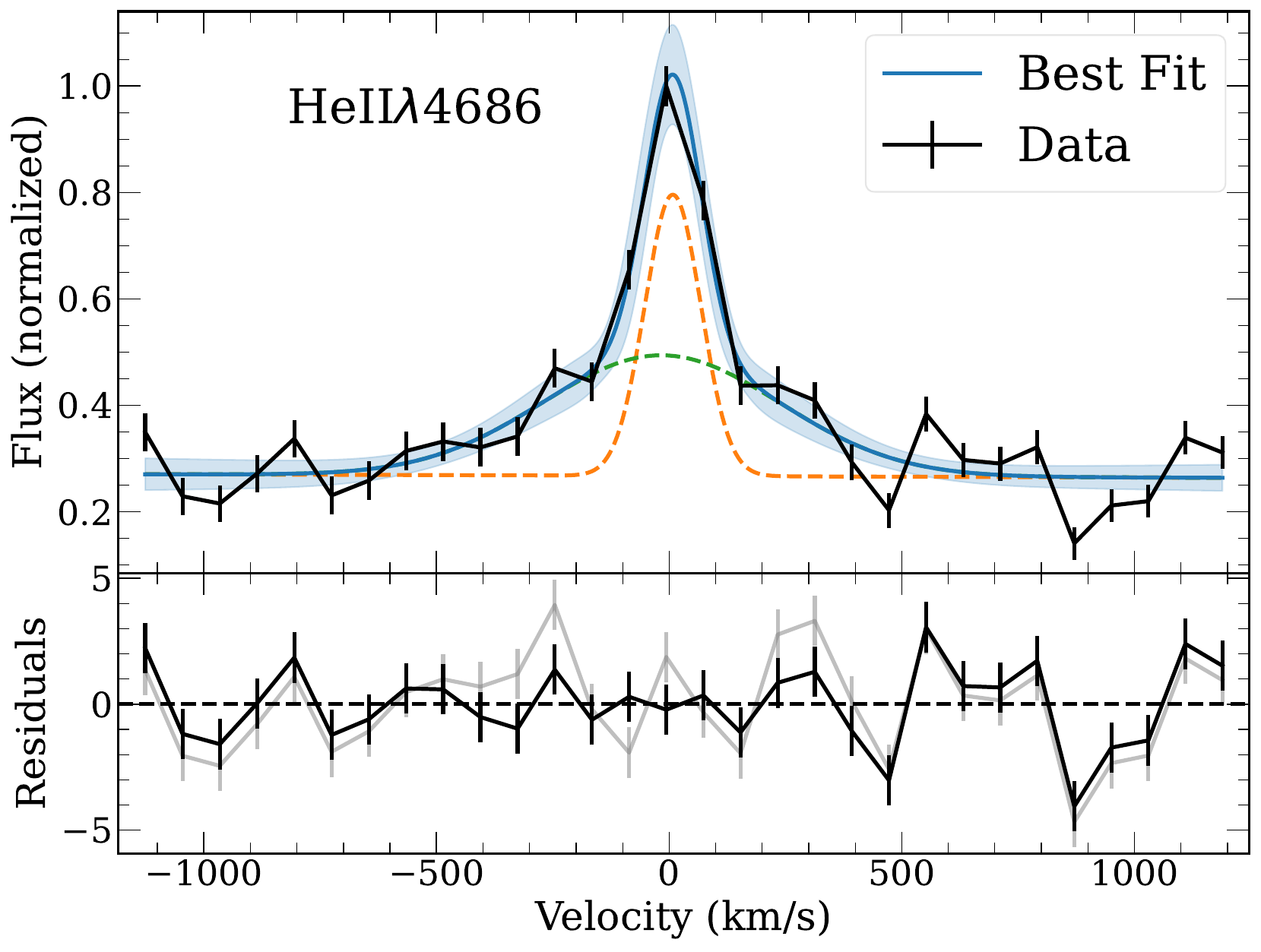}
    \caption{Dispersion of the \heii\ line around \theulx. (Left) Line of sight dispersion map (FWHM) of the \heii\ line around \theulx. The image shows a 15"$\times$15" region around \theulx. The map has been smoothed with a 2$\times2$ Gaussian kernel. Undetected lines are shown in grey. The green circle is centered on the peak of the \heii\ emission and was used to extract the spectrum shown in the right panel (Right) Spectrum extracted from a \aperturezie\ aperture centered on \theulx\ around the \heii\ line (the full spectrum is shown in Figure~\ref{fig:spectra_all}). The best-fit shown is a 2 Gaussian component model for the line with a linear function for the continuum. The lower panel shows the residuals for 1 and 2 Gaussian-line component models in solid grey and black lines, respectively. }
    \label{fig:disp_heII_ngc5408x1}
\end{figure*}

Most of the lines narrow, below the instrumental resolution (Fig.~\ref{fig:dispersion_maps}) or mildly broadened ($\sim40$ km s$^{-1}$ e.g. \ha), except for the \heii\ line, where the intrinsic FWHM reaches $\gtrsim$250 km s$^{-1}$ in our single-Gaussian fits (Fig.~\ref{fig:disp_heII_ngc5408x1} left panel). Both the lack of broadening in most lines and the broadened \heii\ line is consistent with the analysis of \citet{kaaret_photoionized_2009, cseh_broad_2011} \citep[see also][]{cseh_black_2012}. This is also supported by the line-of-sight velocity maps (Fig.~\ref{fig:vel_maps}) which do not show evidence for strong motion around \theulx.

To investigate in detail the broadening of the \heii\ line, we have extracted a spectrum centred on the counterpart integrating the spaxels within a radius of \aperturezie\ to ensure all the \heii\ is contained within the aperture. Figure~\ref{fig:disp_heII_ngc5408x1} right panel shows the spectrum of the counterpart centred on the \heii\ line. The broad wings are apparent. We have modelled the line with one and two Gaussian components along with a linear function for the continuum. Adding the second Gaussian component provided a $\Delta \chi^2 \approx 44$ for three additional degrees of freedom, indicating the broad component is strongly required by the fit. 
 
The narrow component is unresolved at the instrumental resolution (FWHM$_\mathrm{inst}$ $\sim192$ km s$^{-1}$) and in all certainty arises from undisturbed, photo-ionized gas. For the broad component, we measure a FWHM = 570$\pm170$ km s$^{-1}$, in good agreement with \citet{fabrika_supercritical_2015}. We note the \ha\ is also broadened in this spectrum with FWHM$\sim900$ km s$^{-1}$, but the \ha-[N\,{\sc ii}] blend seems more complex than a simple dual Gaussian component (Figure~\ref{fig:spectra_all}).


Both components are consistent with the systemic redshift within uncertainties. To measure their luminosities, we first measured the extinction towards \theulx\ using the Balmer \ha/\hb\ decrement. After correcting for foreground extinction \citep[\ebv\ = 0.06;][]{schlafly_measuring_2011}, we measured \ha/\hb = $3.03\pm0.04$. From our photo-ionization modelling (G\'urpide et al. in prep), we find the theoretical ratio is enhanced compared to the nominal value of 2.86 due to X-ray heating, and is consistent with the measured value. We therefore do not apply any further extinction correction. The extinction-corrected luminosity of the \heii\ narrow and broad components respectively are thus 1.0$\pm0.3$ and 1.8$\pm0.4$ in units of 10$^{36}$ erg/s. The luminosity of the narrow component is in excellent agreement with the value measured by \citet{kaaret_photoionized_2009} using the wide trace of their long-slit spectrum. The value is also consistent withing uncertainties with the value reported by \citet{guo_photoionization_2026}. 

\begin{figure}
    \centering
    \includegraphics[width=0.98\linewidth]{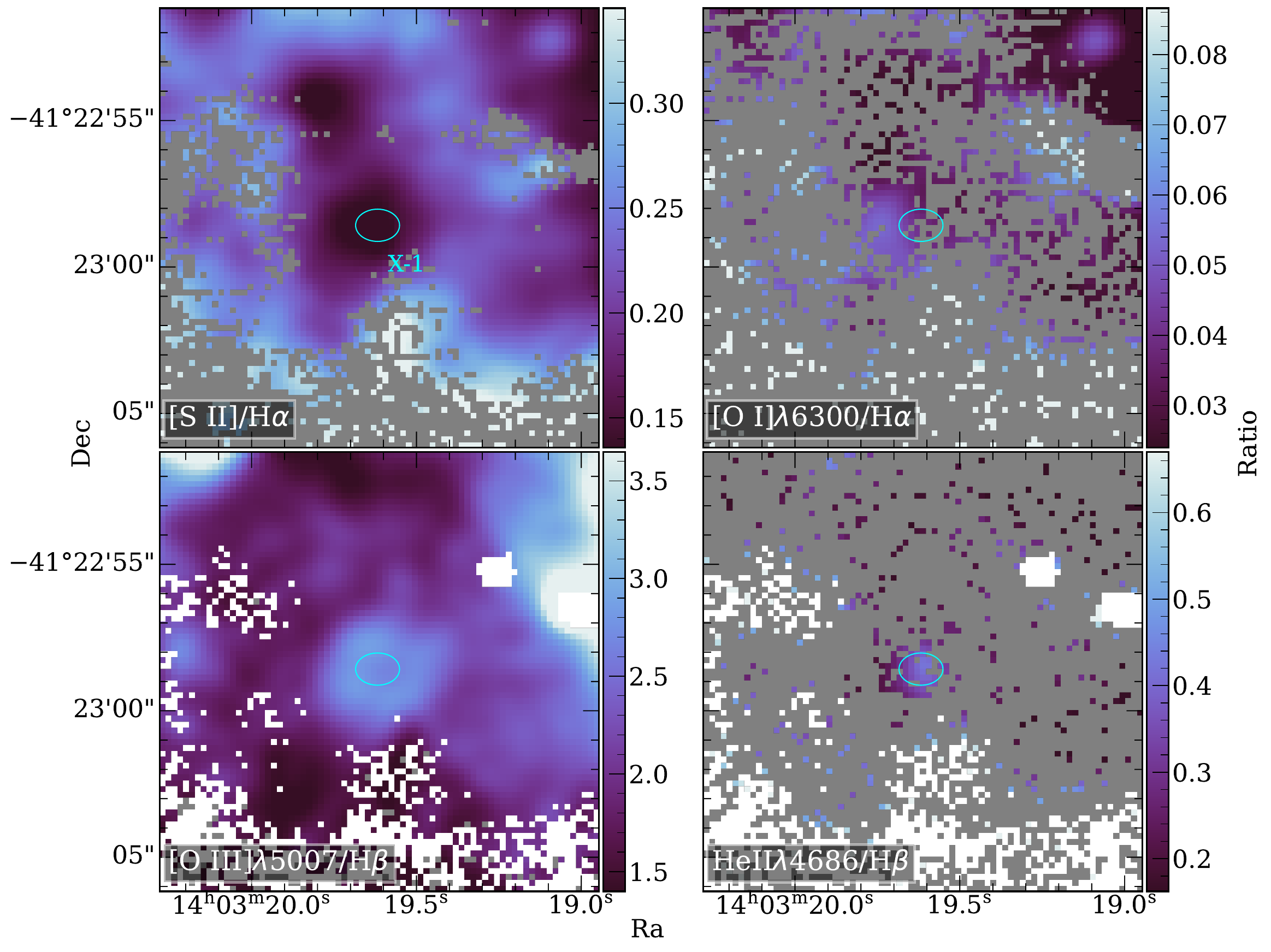}
    \caption{Diagnostic line ratios near \theulx. Clockwise the maps show [S { \sc ii}]/\ha, \oi/\ha, \oiii/\hb, and \heii/\hb\ in a region of 15"$\times15$" around \theulx. Gray colours show pixels where only the numerator line is undetected, while white pixels show pixels where both lines are undetected. The cyan circle represents its 3$\sigma$ positional uncertainty. The low [S { \sc ii}]/\ha\ suggest a lack of shock-ionization, while the enhanced \oiii/\hb, \heii/\hb\ and \oi/\ha\ and their morphology point to photo-ionization by the ULX.}
    \label{fig:lineratios_ngc5408X-1}
\end{figure}

Figure~\ref{fig:lineratios_ngc5408X-1} shows the  [S\,{\sc ii}]/\ha, \oi/\ha, \oiii/\hb, \heii/\hb\ line ratio maps in the vicinity of \theulx. These ratios are useful in discriminating shocks from photo-ionization. For instance, SNR are traditionally identified through high ($\gtrsim$0.4) [S{\sc ii}]/\ha, which is a diagnostic commonly employed to identified shocked gas \citep[e.g.][]{fesen_optical_1985} and which is also observed around a few ULX-bubbles \citep{roberts_unusual_2003, pakull_ultraluminous_2006, gurpide_muse_2022, zhou_very_2022}. Instead, the observed [S\,{\sc ii}]/\ha\ ratio here is low near \theulx. The source is instead embedded in a doughnut-like region of moderately high \oiii/\hb $\sim$ 3. The near uniform aspect of this map compared to the asymmetric \oiii\ flux map (cf. Fig.~\ref{fig:ngc5408x1_maps}) indicates the asymmetry of the nebula likely arises from density differences in the east and west direction, as stated above. Although the observed \oiii/\hb\ ratios are not as extreme as in other EUV/X-ray photo-ionized nebulae \citep{gurpide_muse_2022, abolmasov_kinematics_2008}, this may be due to higher density (Section~\ref{sub:eletron_density}) or a lower UV emission. Overall, the lack of broadening and the line ratios suggest a lack of shock-ionization, a conclusion reached too by \citet{cseh_black_2012} based on the low [S {\sc ii}]/\ha\ ratio. The broadening observed in the \heii\ and \ha\ may thus indicate it is produced in the accretion disc \citep{cseh_broad_2011, cseh_towards_2013} or in an outflowing wind \citep{fabrika_supercritical_2015}.

The \heii/\hb\ as measured from the spectrum extracted above is 0.16$\pm$0.03 using both broad and narrow components for the \heii\ line. The ratio is lower than reported by \cite{kaaret_photoionized_2009} but most likely this is due to our extraction region encompassing a higher contribution from \hb. If we restrict the ratio over the pixels where \heii\ is detected, we measure \heii/\hb\ = 0.32$\pm0.16$, in good agreement with \cite{kaaret_photoionized_2009}. The \oi/\ha\ peaks at $\sim0.06$ east of the ULX. This is much higher than in the rest of the galaxy; the other only two regions showing elevated \oi/\ha\ correspond to two SNRs in the starburst region (see below Section~\ref{sub:supernova_remnants}). While these line ratios already point to a high-excitation source, they are lower than in the photo-ionized region surrounding NGC~1313~X--1 \citep{gurpide_muse_2022}, which again reinforces the idea that the nebula is density bounded in the east direction.

\subsection{The starburst region and X--2}\label{sub:starburst}



\begin{figure*}
    \centering   
    \includegraphics[width=0.95\textwidth]{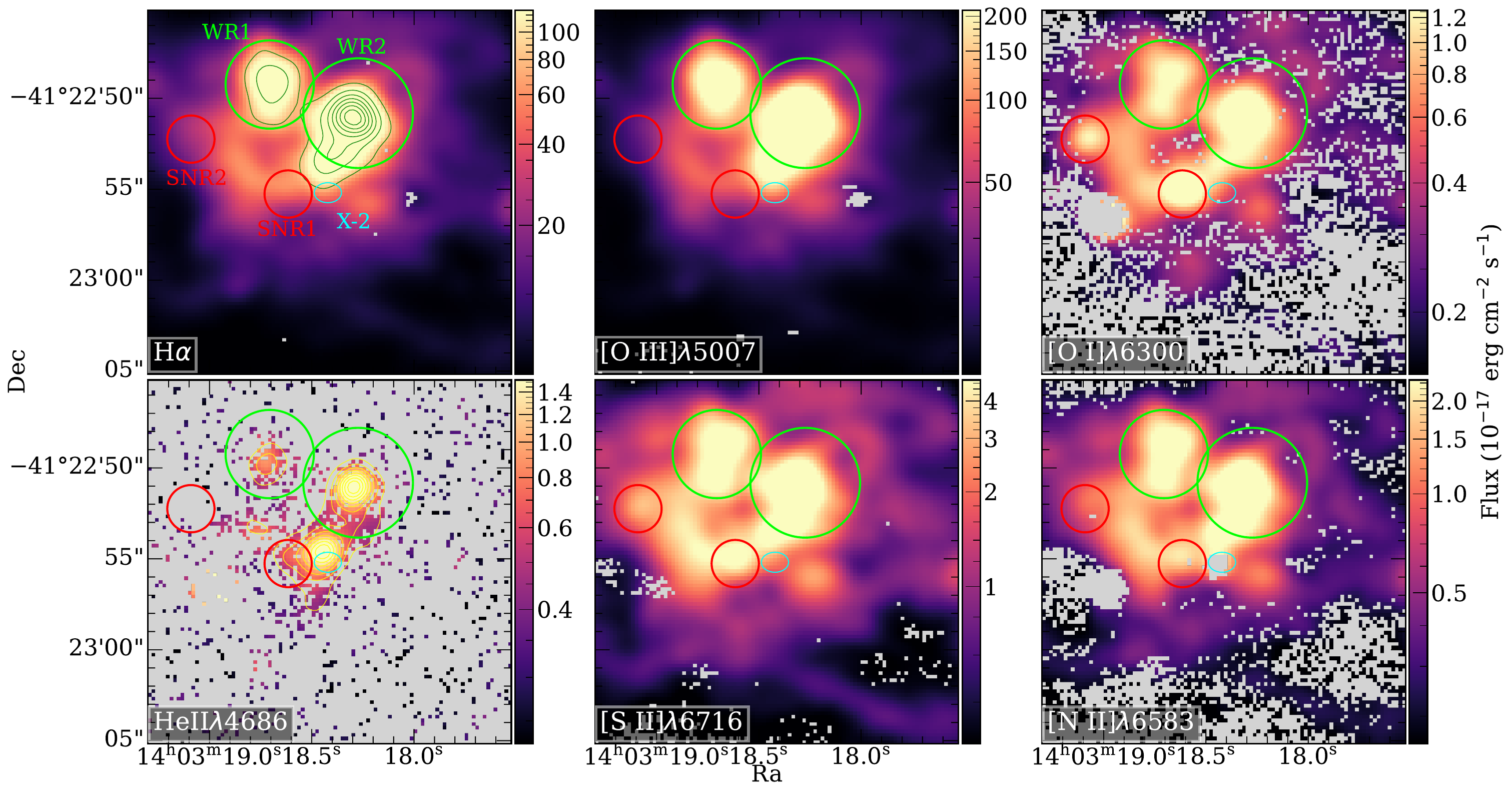}
\includegraphics[width=0.95\textwidth]{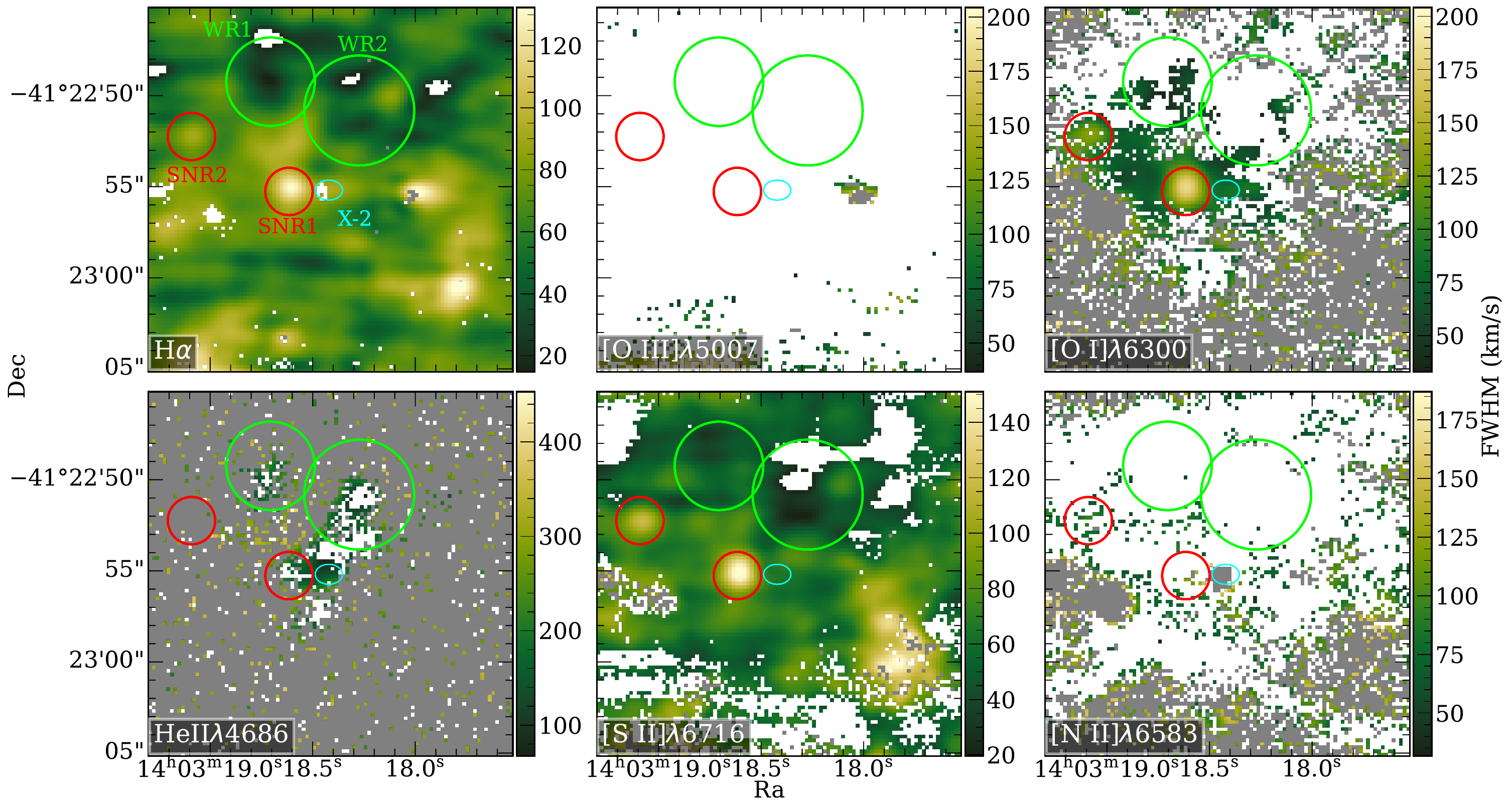}
    \caption{As per Figs.~\ref{fig:flux_maps} and ~\ref{fig:dispersion_maps} but showing a 20"$\times$20" region around NGC~5408~X--2. The region corresponds to the central box shown in Fig.~\ref{fig:hst_rgb} and enlarged in the central panel of Figure~\ref{fig:hst_rgb_closeup}. The cyan circle indicates the 3$\sigma$ positional uncertainty of X--2. The identified SNRs (red circles) and regions with WR features (green circles) are also shown. Maps have been smoothed with a 2$\times2$ Gaussian kernel. Pixels with a S/N $<3$ are shown in grey. In the dispersion maps, unresolved lines are shown in white.}
    \label{fig:ngc5408x2_maps}
\end{figure*}

Figure~\ref{fig:ngc5408x2_maps} shows a close-up (20"$\times$20") of the flux and dispersion maps to the starburst region north-west of \theulx\ corresponding to the central panel in Fig.~\ref{fig:hst_rgb_closeup} (central box in Fig.~\ref{fig:hst_rgb}). The image is centered on the optical counterpart of a deceivingly dim X-ray source, which has so far received little attention but whose multi-wavelength properties point to a source potentially even more energetic than the famous ULX \citep[hereafter X--2;][]{pakull_ngc_2017}. The position of the optical counterpart of X--2 is also shown in Figs.~\ref{fig:hst_rgb} and ~\ref{fig:hst_rgb_closeup}. A more detailed study on the multiwavelength properties of X--2 is discussed in \cite{soria_jets_2026}. Here we will focus on X--2 and several other sources of high-excitation which we have highlighted on these maps, and on which we elaborate in more detail below.

\subsubsection{The X-ray source NGC5408~X--2} \label{sub:x2}
Arguably one of the most striking feature of this region is the strong \heii\ emission despite the lack of bright X-ray sources. There are three distinct X-ray sources in this region (Fig.~\ref{fig:chandra_rgb}; Table~\ref{tab:source_fluxes}), but none of these is nearly as bright as \theulx\ \citep[Table~\ref{tab:source_fluxes}; see also][]{soria_jets_2026}. These areas of high excitation are also coincident with optically thin synchrotron emission \citep{soria_jets_2026}, and in particular, X-2 has been shown to be associated with the brightest radio emission of the whole galaxy \citep{kaaret_radio_2003, pakull_ngc_2017}. A more refined analysis of the X-ray emission associated with X-2 is presented in \cite{soria_jets_2026}, which shows that while the hard X-ray emission is associated with the core of the source, the soft X-ray emission is displaced and coincident with the peak of the nebular \heii. This fact can also be hinted at in our combined image (Fig.~\ref{fig:chandra_rgb}, right panel).

Here we also argue that the the peak of the diffuse \heii\ emission is associated (at least partially) with X-2, despite the source is offset from the peak of the \heii\ by about 0.7\arcsec, corresponding to 16pc at 4.8 Mpc (see also the central panel of Fig.~\ref{fig:hst_rgb_closeup}). The question is whether the \heii\ emission is due to photo-ionization or due to shocks due to e.g. the jet activity hinted at by the radio emission and the broad optical lines from the optical spectrum \citep{soria_jets_2026}.

\begin{figure}
    \centering
\includegraphics[width=\linewidth]{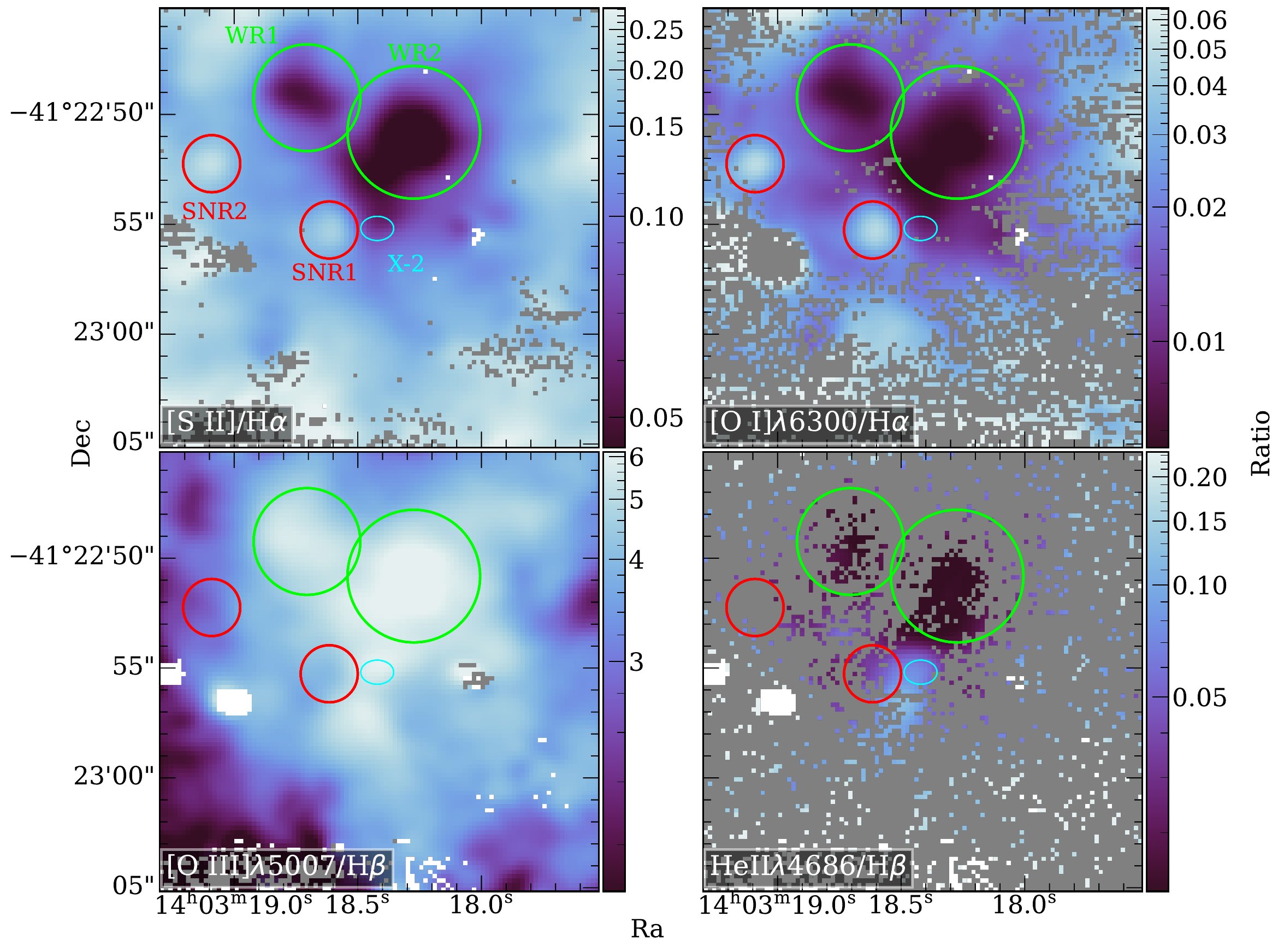}
    \caption{As per Fig.~\ref{fig:lineratios_ngc5408X-1} but now showing the line ratios in a region of 20"$\times$20" around X--2.}
    \label{fig:lineratios_X2}
\end{figure}

There are a few reasons why photo-ionization seems plausible here. First, the \heii\ and \ha\ contours seem continuous from the nebular emission associated with WR1 (see below Section~\ref{sub:wr_stars}), which could indicate WR stars still play a role in this region. The line ratios in this region (Fig.~\ref{fig:lineratios_X2}) show elevated \oiii/\hb\ and \heii/\hb\ near X-2, albeit the latter ratio peaks at $\sim0.1$ (cf. $\sim$0.3 near X--1; Fig.~\ref{fig:lineratios_ngc5408X-1}). This may suggest the number of He\,{\sc ii} ionizing photons produced by X--2 is actually lower than X--1, as also suggested by their X-ray luminosities. The enhanced high-excitation ratios together with the low [S\,{\sc ii}]/\ha\ and \oi/\ha\ ratios suggest photo-ionization as the main source of ionization. The higher \oiii/\hb\ compared to the vicinity of X--1 (cf. Fig.~\ref{fig:lineratios_ngc5408X-1}) may indeed suggest additional contribution from O/WR stars. The temperature in this region is around $\sim$14,000 K (Figure~\ref{fig:electron_density}) somewhat hotter than typical H\,{\sc ii} regions but lower than expected for shocks \citep{osterbrock_astrophysics_2006, pakull_300-parsec-long_2010}.

Notably as well, we do not find any evidence for broadening of the \heii\ line which could indicate the presence of fast shocks (although see below). This also however implies we cannot confidently attribute the \heii\ emission to WR stars by detecting their ``blue blump'' as we show below in Section~\ref{sub:wr_stars}. We cannot rule out however that the number of WR stars is lower in this region, or that the emission is still being ionized by the WR stars north east from the peak of \heii\ region.

At face value, the relatively dim X-ray luminosity ($L_X \approx 2\times10^{37}$ \ergs), makes hard X-ray photo-ionization by the core unlikely. Photo-counting arguments \citep{soria_jets_2026} (see also Appendix~\ref{sec:wr_properties}) from the observed X-ray luminosity suggest the He$^{+}$ ionizing flux is about 2 orders of magnitude lower than required to explain the nebular \heii\ luminosity. However, the hard X-ray flux pointed away from our line of sight could be much higher if X-2 is an anisotropic super-Eddington accretor whose funnel is not pointed towards us. This could also explain the slight offset between the source and the nebular emission. Our electron density map seems to reveals the density near the peak of the \heii\ ($n_\mathrm{e} \sim$180 cm$^{-3}$) is somewhat higher than the core ($\sim140$ cm$^{-3}$), which could also help explain the offset. Most likely both WR stars and the X-ray source could be acting together as we discuss in more detail in the Discussion.

What complicates the picture is that, despite the maps not revealing significant broadening in this region (Figure~\ref{fig:flux_maps}) we do find some lines are broadened when extracting spectra from the interaction region. In particular, we have used cube 1 due to its higher spatial resolution to extract a spectrum from a 1\arcsec-radius circle around the peak of the \heii\ emission. The small region does not encompass the full extent of the emission, but it reduces contamination from the nearby SNR1 and is useful to investigate the line profiles in this region. Integrating the Moffat PSF over this aperture we find that contamination by the wings of the PSF due to the SNR is less than $\sim$4\%. This spectrum is shown in Fig.~\ref{fig:spectra_all}.

In this spectra we find that in particular the \sii\ and the \oiii\ are broadened with FWHM = 255$\pm30$ and 313$\pm73$ km/s (\oi\ is potentially broadened too but the sky residuals at 6300\AA\ makes this less certain). We focus on these lines as they are confidently of nebular origin, while the hydrogen Balmer lines cannot be resolved from the broadened components from the core \citep{soria_jets_2026}. \nii\ is equally affected by the broad \ha\ wings, which is the reason for the high $\chi^2$ values in this region (Fig.~\ref{fig:chi2maps}) and the fact that \nii\ was undetected in the simple Gaussian flux maps (Fig.~\ref{fig:ngc5408x2_maps}).

The shock velocities are lower than implied by the soft X-ray emission \citep[$\vshock \sim 900$ km/s; ][]{soria_jets_2026}, but may indicate we are probing slower ejecta encountering denser parts of the ISM. Indeed, they are compatible with the shock velocities found around the famous microquasar NGC 7793 S26 \citep{pakull_300-parsec-long_2010,soria_radio_2010}. It is unclear however whether we can attribute the narrow \heii\ component to the shock precursor. Using the \textsc{MAPPINGS V} \citep{2018ascl.soft07005S} runs compiled by \citet{alarie_extensive_2019}, we find that the \heii\ flux from the precursor only becomes comparable to that of the shocked gas at shock velocities $\gtrsim300$ km/s for models with Small Magellanic Cloud (SMC) (\met\ = 8.03$\pm0.10$) abundances, which provide a good match to the metallicity of \thegalaxy\ (Section~\ref{sub:metalliticy}). Most likely the \heii\ narrow emission here is likely due to a mixture of photo-ionization and shock-ionization acting together. We discuss this in more detail in the Discussion.

\subsubsection{Wolf-Rayet stars}\label{sub:wr_stars}

The \heii/\hb\ ratios near X--2 are however higher than in the northern blob of \heii\ (Fig.~\ref{fig:lineratios_X2}). This northern region has also enhanced \oiii/\hb\ ($\sim5$) but is again weak in low-ionization lines (\oi\ or [S\,{\sc ii}]). Together, this suggest a lower source of ionization compared to X--2. In the following we show this region is excited by photo-ionization from O and WR stars.

The most prominent spectral feature of WR stars is their ``blue bump'', which is actually a combination of a broad \heii\ component originating in their fast winds ($\sim1000$\,km s$^{-1}$) and the presence of processed elements such as C and N near 4600\AA\ \citep[e.g.][]{schaerer_new_1998}. This feature is produced predominantly by WN stars \citep{lopez-sanchez_massive_2009}. Another, much fainter signature known as the ``red bump'' \citep[e.g.][]{guseva_spectroscopic_2000} is produced by a combination of C\,{\sc iii}\,$\lambda$5698 and C\,{\sc iv}$\lambda$5808 lines around 5800\AA, and is mainly produced by WC stars \citep{guseva_spectroscopic_2000, lopez-sanchez_massive_2009}. Here we focus on identifying the blue bump, which is more prominent and easier to detect.

\begin{figure}
    \centering
    \includegraphics[width=0.45\textwidth]{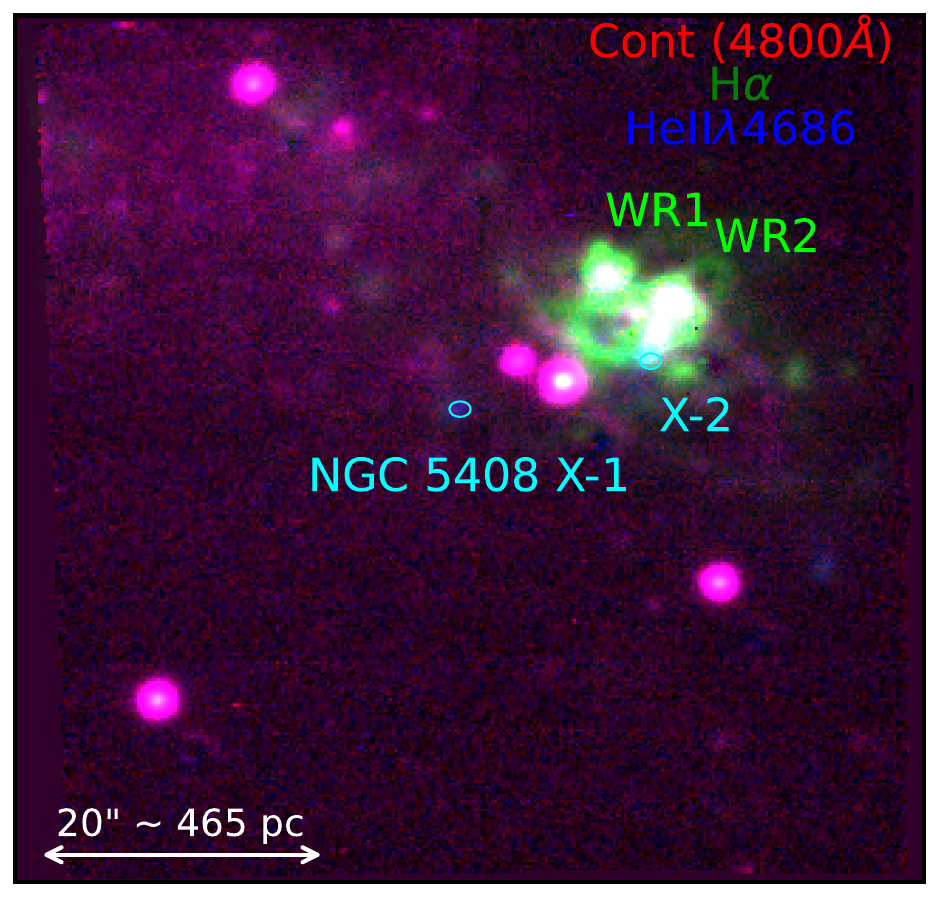}
    \caption{Colour-composite image created from three narrow channels (3\AA) around the continuum at 4800\AA\ (red), \ha\ (green) and \heii\ (blue) --all redshifted at the systemic redshift of \thegalaxy -- constructed in order to identify WR stars. The two green circles marked the regions identified as containing WR stars.}\label{fig:rgb_wr_features}
\end{figure}

To inspect these regions for the presence of WR stars, we followed \citet{gomez-gonzalez_wolf-rayet_2021} and first created colour-composite 3\AA-wide band images centered at wavelenghts constructed to reveal these WR features: one centred at 4686\AA\ (\heii) targeting the characteristic ``blue bump", one at 4800\AA\ for the continuum and one at \ha\ (to trace the ionized gas) -- all redshifted to the systemic redshift of \thegalaxy. WR stars should appear bright in these three bands. Fig.~\ref{fig:rgb_wr_features} shows the region north of X--2 is where most of these bright features are present.

\begin{figure*}
    \centering
\includegraphics[width=0.95\linewidth]{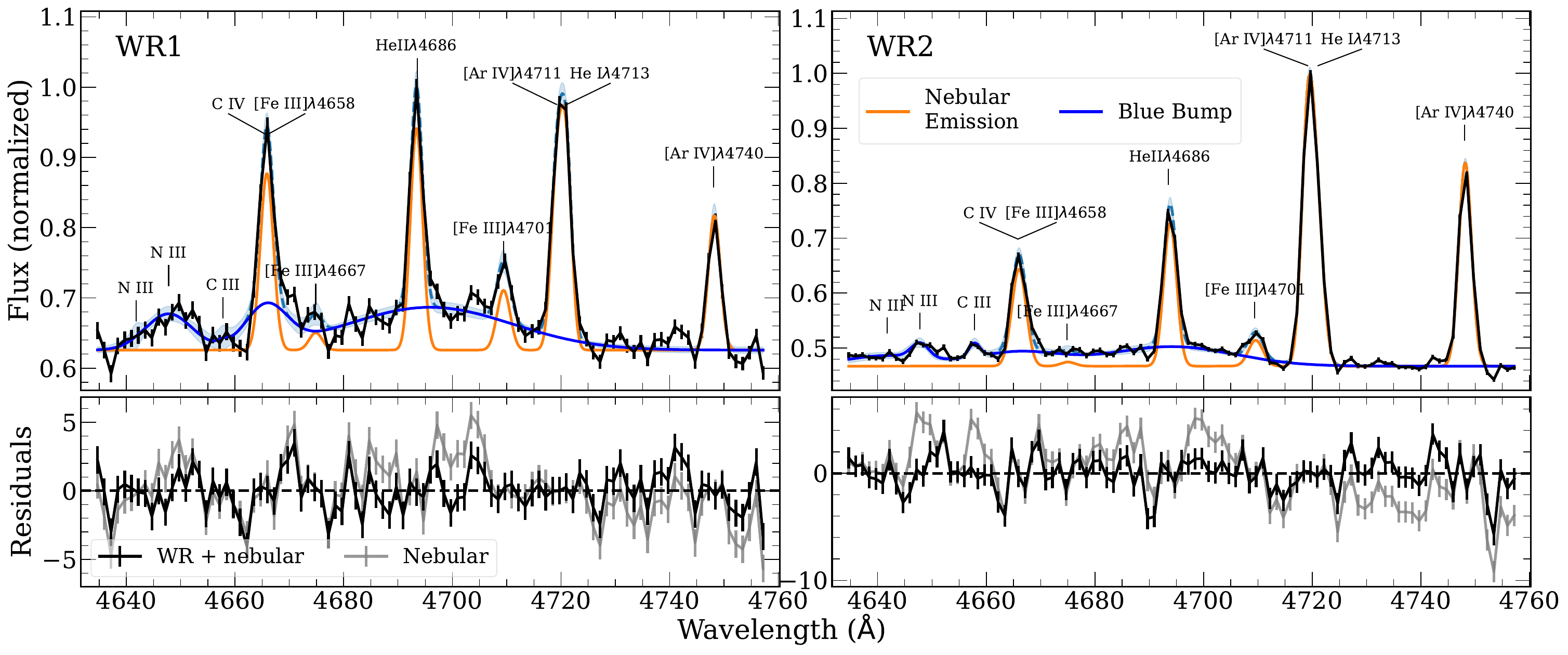}
    \caption{Modelling of WR features in the spectra extracted from regions labelled as WR1 and WR2 in Fig.~\ref{fig:rgb_wr_features}. (Left) Modelling for the WR1 region. (Right) Modelling for WR2 region. In both panels, the WR features (blue bump) and the nebular emission are shown as solid blue and orange lines, respectively, while the total model is shown as a dashed blue line. The bottom panels show the residuals without the WR features (black line) and with them (grey lines). Note the different in the y-axis scale between the two top panels.}
    \label{fig:wr_features}
\end{figure*}

 In order to examine whether such features were present, we then extracted spectra from the regions identified from the images as potential sites containing WR stars (in particular we selected two regions shown as green circles in Fig.~\ref{fig:rgb_wr_features}). The blue part ($<4760$\AA) of the extracted spectra is shown in Fig.~\ref{fig:wr_features}, where the WR features should be most prominent. We will refer to these two regions as WR1 and WR2 regions, respectively. 

To find whether we could identify such features in these spectra, we followed \cite{brinchmann_galaxies_2008} and constructed a model comprised of the nebular emission plus the WR features. [Fe\,{\sc iii}]$\lambda\lambda$4658,4667, \heii, [Fe\,{\sc iii}]$\lambda$4701, He\,{\sc i}$\lambda$4713 and the [Ar\,{\sc iv}]$\lambda\lambda$4711,4740 doublet were fitted for the nebular emission, while for the WR features, we fitted for N\,{\sc iii}$\lambda$4634,4640, C\,{\sc iii}$\lambda$4650 and \heii. We also include the C\,{\sc iv}$\lambda$4658 feature for the WR model, although we note is indistinguishable from the [Fe\,{\sc iii}]$\lambda$4658 nebular line. To mitigate blending issues, for the iron line at [Fe\,{\sc iii}]$\lambda$4658 we tied its velocity and FWHM to the other bright nebular iron line ([Fe\,{\sc iii}]$\lambda$4701). Similarly, we also froze the centroid of the He\,{\sc i}$\lambda$4713 line given its blended with [Ar\,{\sc iv}]$\lambda$4711. The nebular lines were forced to be narrow by setting an upper limit on the FWHM to twice the instrumental value at the given wavelength, while the WR features were allowed to be broad (FWHM$\sim$2,000 km s$^{-1}$).

The fit was performed following a two-step process: first, the nebular lines were adjusted to the data, and subsequently a new fit was performed, starting from the retrieved nebular parameters as the initial values for the fit with the WR features added. Due to the limited data quality and faintness of some lines, we fixed the centroid of the weak WR features to the systemic redshift, and also tied the weak [Fe\,{\sc iii}]$\lambda$4667 velocity and FWHM with the other two iron lines. The continuum was approximated as a constant function around the WR features (a linear function was not supported by the BIC but gave consistent results).

Figure~\ref{fig:wr_features} shows the resulting fits for both regions. In both instances a broad \heii\ component is clearly detected (FWHM $\sim$1700--2230 km s$^{-1}$). The narrow \heii\ component is instead unresolved, consistent with photo-ionization. Some of the N, C features are also clearly detected (see the difference between the nebular-only fit and the WR + nebular emission in the lower panels). Therefore, we can confidently attribute the high-excitation of these regions to photo-ionization by WR stars. We also inspected the spectral region around 5800\AA, but did not detect any feature consistent with the red bump. The S/N of any C\,{\sc iii}\,$\lambda$5698 line (the brightest in this region) is $\lesssim1.6$.

We do not detect X-ray emission from the center of these regions. In both cases, the 3$\sigma$ upper limit is around 3$\times10^{36}$ \ergs (Table~\ref{tab:source_fluxes}). We do detect a faint ($L_X \approx4\times 10^{36}$ \ergs; Table~\ref{tab:source_fluxes}) X-ray source within the region labelled as WR2, but outside the bulk of the nebular \heii\ emission (Fig.~\ref{fig:chandra_rgb}, right panel), at 1.8" (or 40 pc at 4.8 Mpc) from the peak of the nebular \heii\ emission associated with WR2. This source also appears in the \textit{Chandra} Source Catalog as 2CXO J140318.1-412249 \citep{evans_chandra_2024} and is also listed as source number 2 in \thegalaxy\ in the catalog of \citet{lehmer_empirical_2024}. The source does not appear extended and according to the machine learning classifier from \cite{yang_classifying_2022}, the most probable classifications are a neutron star (30$\pm$20\%) or a low-mass X-ray binary (30$\pm20$\%).

We consider it unlikely the source is related or contributing significantly to the nebular \heii\ in the WR2 region for the following reasons. First, owing to the already mentioned spatial offset: it is more than a factor 2 larger than that of X--2, and, unlike X--2, 2CXO J140318.1-412249 appears to be unconnected to the extended \heii\ emission (Fig.~\ref{fig:chandra_rgb}, right panel). Secondly, as described in the Appendix~\ref{sec:wr_properties}, using photo-counting arguments we find a He$^{+}$-ionizing rate of 4$\times10^{48}$ and $1.1\times10^{49}$ photons s$^{-1}$ is required to explain the \heii\ nebular luminosities in regions WR1 and WR2, respectively. Meanwhile, the $\Gamma = 1.7$ powerlaw used to infer the flux of 2CXO J140318.1-412249 produces only $\sim 4\times10^{45}$ photons s$^{-1}$ above the ionization potential of He$^{+}$, in the 54 -- 300 eV band. This is an upper limit because the powerlaw extrapolates unphysically towards lower energies. A multi-colour black-body disc \citep{mitsuda_energy_1984} matching the unabsorbed luminosity and with an inner temperature $T_\mathrm{in} = 1$ keV typical of XRBs produces about 4 times less ionizing photons.

Finally, the properties of these regions seem easily explained by a population of O/WR stars alone. In Table~\ref{tab:wr_properties} we have derived some measurements used to estimate the number and type of O/WR stars powering these regions using the formulae from \citet{schaerer_new_1998}. Based on the metallicity of \thegalaxy\ (12 + $\log$(O/H) $\sim8$; Section~\ref{sub:metalliticy}), the luminosity of the broad \heii\ component and the [N\,{\sc iii}]$\lambda$4640/\heii\ ratio, we estimate about 50 WR stars per region, dominated by WNL subtype, with the fraction of WR to O stars being $\sim 0.16$. Based on the EW(\hb), we estimate an age of the population of $t\sim$3-4 Myr, which is when WR start to develop \citep{schaerer_new_1998}. The narrow \heii\ component translates to a He$^{+}$ ionizing rate of (1--3) $\times10^{47}$ photons s$^{-1}$ per WR star, which is low, but expected for cooler, WNL stars.

\subsubsection{Supernova Remnants}\label{sub:supernova_remnants}

The last sources of high-excitation in this region can be found east and north-east of X--2, where there are two localized regions showing enhanced [S\,{\sc ii}]$\lambda$6716/\ha\ and \oi\/\ha\ (Fig.~\ref{fig:lineratios_X2}) with strong line broadening (Fig.~\ref{fig:ngc5408x2_maps}), particularly clear in the \oi\ and [S\,{\sc ii}] lines. We have marked these regions as SNR1 and SNR2. The region labelled as SNR1 is also clearly mismodelled by a single Gaussian line as shown by the reduced $\chi^2$ plots shown in Fig.~\ref{fig:chi2maps} (see in particular the \ha\ map). This same region is also coincident with an enhacement in electron density $n_e$ (Section~\ref{fig:electron_density}), which could indicate compressed gas. The \oiii/\hb\ ratio in these regions is instead not enhanced.

SNR1 is also detected in the soft X-rays ($L_X \approx 6 \times 10^{36}$ \ergs; Table~\ref{tab:source_fluxes})\footnote{It also appears in the Chandra Source Catalog \citep{evans_chandra_2024} as 2CXO J140318.6-412254.} and radio \citep{stevens_radio_2002, soria_jets_2026} with a spectral index indicative of optically-thin synchrotron radiation. As we show in more detail below, these are all clear signatures of SNRs. Because shocks (from e.g. supernovae) have been proposed as a mechanism to explain the presence of nebular \heii\ in metal-poor star-forming galaxies \citep{izotov_detection_2012}, we also examine to what extent these SNRs can contribute to the overall \heii\ emission.

\begin{figure*} 
    \centering
    \includegraphics[width=0.95\linewidth]{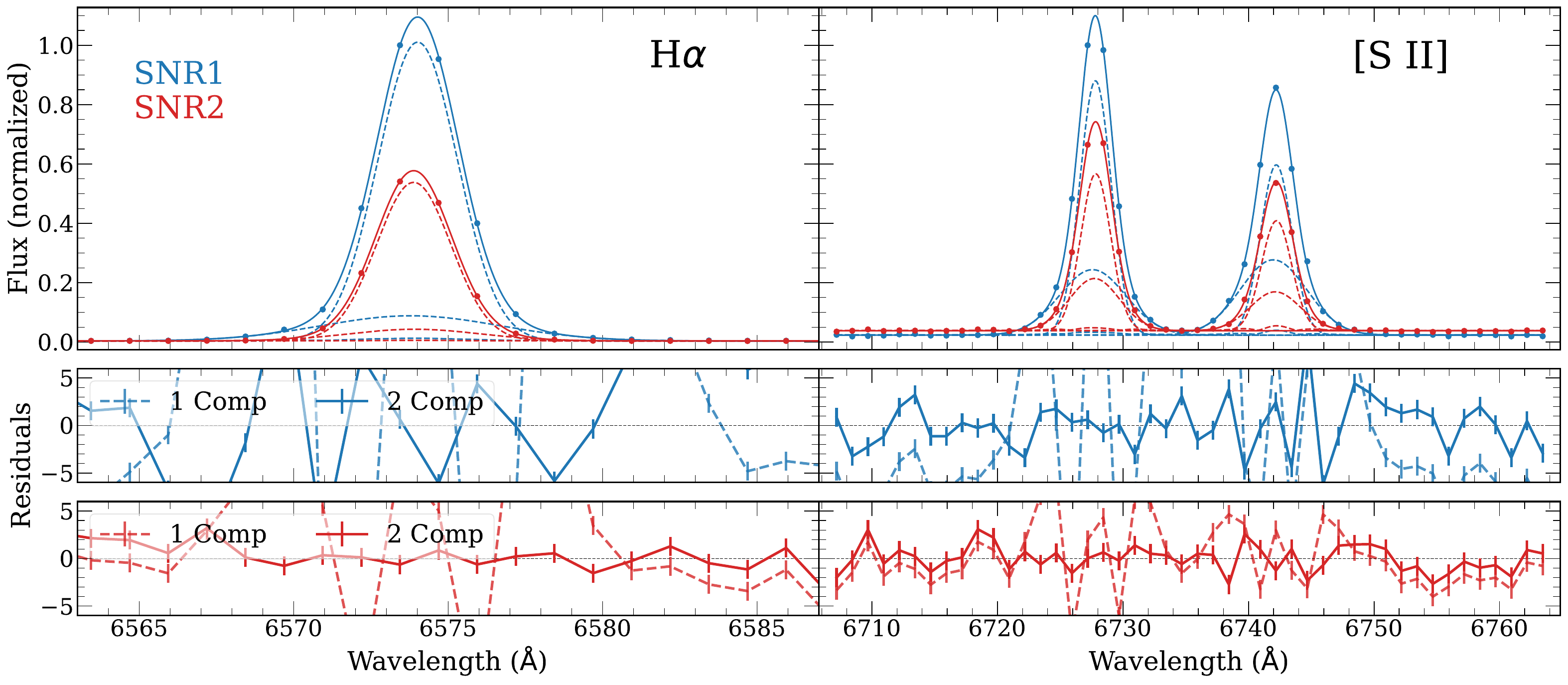}
    \caption{Spectra extracted around the SNRs (blue and red for SNR1 and SNR2, respectively) identified in the starburst region north west of \theulx\ (Fig.~\ref{fig:hst_rgb_closeup}). The spectral region around \ha\ (left) and the [S\,{\sc ii}] lines is shown, where broad components are clearly detected. The data is shown as circular markers (the error bars are smaller than the marker size) and is normalized to the maximum datapoint in both panels. The solid line shows the two-Gaussian component model, while the dashed lines show the contribution from the narrow and the broad component. The bottom panels show the residuals for the one and two component models, in dashed and solid lines, respectively.}\label{fig:snrs_broad_components}
\end{figure*}

To examine these regions in detail, we extracted spectra using a circular region of 1.3\arcsec\ in radius centered on the peak of the [S\,{\sc ii}]/\ha\ emission, enclosing approximately 91\% of the PSF (the regions are consistent with being point-like, as determined by the FWHM of a 2D Moffat fit). Fig.~\ref{fig:snrs_broad_components} show the spectral region around \ha\ and the [S\,{\sc ii}] lines, where broad components are clearly detected in both SNRs. Table~\ref{tab:snr_line_broadening} shows the fluxes and FWHMs of the main nebular lines (\heii, \hb, \oi, \oiii, \nii, \ha\ and the S\,[{\sc ii}] doublet). The lines were modelled with a single or dual Gaussian components, while the continuum was approximated as a constant function around each line. When fitting the [N\,{\sc ii}] and [S\,{\sc ii}] doublets, the line-of-sight velocity and FWHM of the broad components were tied together (as done for the narrow components; Section~\ref{sec:data_analysis}).

\begin{table*}
\centering
\caption{Observed line fluxes and instrumental-corrected FWHM values for the two SNRs in the starburst region. Fluxes are normalized to H$\beta=100$. Broad-component values are given when detected.}
\label{tab:snr_line_broadening}
\resizebox{\textwidth}{!}{%
\begin{tabular}{lcccccccc}
\hline
\hline
\noalign{\smallskip}
& \multicolumn{4}{c}{SNR1} & \multicolumn{4}{c}{SNR2} \\
& \multicolumn{4}{c}{$F($H$\beta)=(1.94\pm0.05)\times10^{-14}$ \fluxcgs} & \multicolumn{4}{c}{$F($H$\beta)=(1.04\pm0.01)\times10^{-14}$ \fluxcgs} \\
\cline{2-5} \cline{6-9}
\noalign{\smallskip}
Line & Flux & FWHM & Broad Flux & Broad FWHM & Flux & FWHM & Broad Flux & Broad FWHM \\
 &  & km s$^{-1}$ &  & km s$^{-1}$ &  & km s$^{-1}$ &  & km s$^{-1}$ \\
\noalign{\smallskip}
\hline
\noalign{\smallskip}
H$\alpha$ & 310 $\pm$ 5 & 76 $\pm$ 11 & 59$\pm$ 4 & 289 $\pm$ 10                           & 279 $\pm$ 5 & 59 $\pm$ 2 & 36 $\pm$ 5 & 197 $\pm$ 10 \\
{}[N\,{\sc ii}]$\lambda$6583 & 7.6 $\pm$ 1.2 & 58 $\pm$ 14 & 5 $\pm$ 3 & 261 $\pm$ 7      & 11.9 $\pm$ 0.4 & 73 $\pm$ 17 &  &  \\
{}[O\,{\sc iii}]$\lambda$5007 & 468 $\pm$ 6 & 54 $\pm$ 5 & 15 $\pm$ 4 & 439 $\pm$ 119     & 298 $\pm$ 3 & $32\pm8$  &  &  \\
H$\beta$ & 100 $\pm$ 3 & 49 $\pm$ 8 & 12 $\pm$ 3 & 312 $\pm$ 34                           & 100 $\pm$ 0.5 & 52 $\pm$ 3 &  &  \\
{}[S\,{\sc ii}]$\lambda$6716 & 20.8 $\pm$ 0.8 & 67 $\pm$ 5 & 11.4 $\pm$ 0.8 & 253 $\pm$ 6 & 23 $\pm$ 3 & 56 $\pm$ 8 & 12 $\pm$ 2 & 177 $\pm$ 10 \\
{}[S\,{\sc ii}]$\lambda$6731 & 14.0 $\pm$ 0.4 & -\tablefootmark{a} & 13.1 $\pm$ 0.7 & -    & 16 $\pm$ 0.4 & - & 9 $\pm$ 1 & - \\
{}[O\,{\sc i}]$\lambda$6300 & 4.4 $\pm$ 0.7 & 47 $\pm$ 23 & 7.5 $\pm$ 0.7 & 245 $\pm$ 13   & 10 $\pm$ 0.2 & 113 $\pm$ 6 &  &  \\
He\,{\sc ii}$\lambda$4686 & 3.3\tablefootmark{b} $\pm$ 0.1 & 82 $\pm$ 67 &  &              & $\lesssim0.5$ &  &  &  \\
\noalign{\smallskip}
\hline
\end{tabular}
}
\tablefoot{\tablefoottext{a}{Line of sight velocity and FWHM fixed to the other doublet.} \\
\tablefoottext{b}{The line is contaminated by X-ray photoionization from X--2. We estimate 35-70\% of this flux may be due to the SNR (see text for details).}\\}
\end{table*}

In the case of SNR1, an additional, broad component is required to model the lines according to the $\Delta$BIC between a single and a two-Gaussian component line profile ($\Delta$BIC $>100$; FWHM $\gtrsim250$ km s$^{-1}$; Table~\ref{tab:snr_line_broadening}), except for the \heii\ line (see below). The \oiii\ line is clearly broader than the other lines. Because of its higher ionization potential, this may indicate we are probing faster ejecta within the SNR \citep{kopsacheili_supernova_2024} (see also below). In the case of SNR2, we detect broad components in the \ha\ and [S\,{\sc ii}] lines only at a more moderate FWHM $\sim190$ km s$^{-1}$. Using the fluxes from the broad components, both regions show [S\,{\sc ii}]/\ha\ $>0.4$, a common threshold employed to identify SNRs \citep{fesen_optical_1985}.

\begin{figure}
    \centering
    \includegraphics[width=0.49\textwidth]{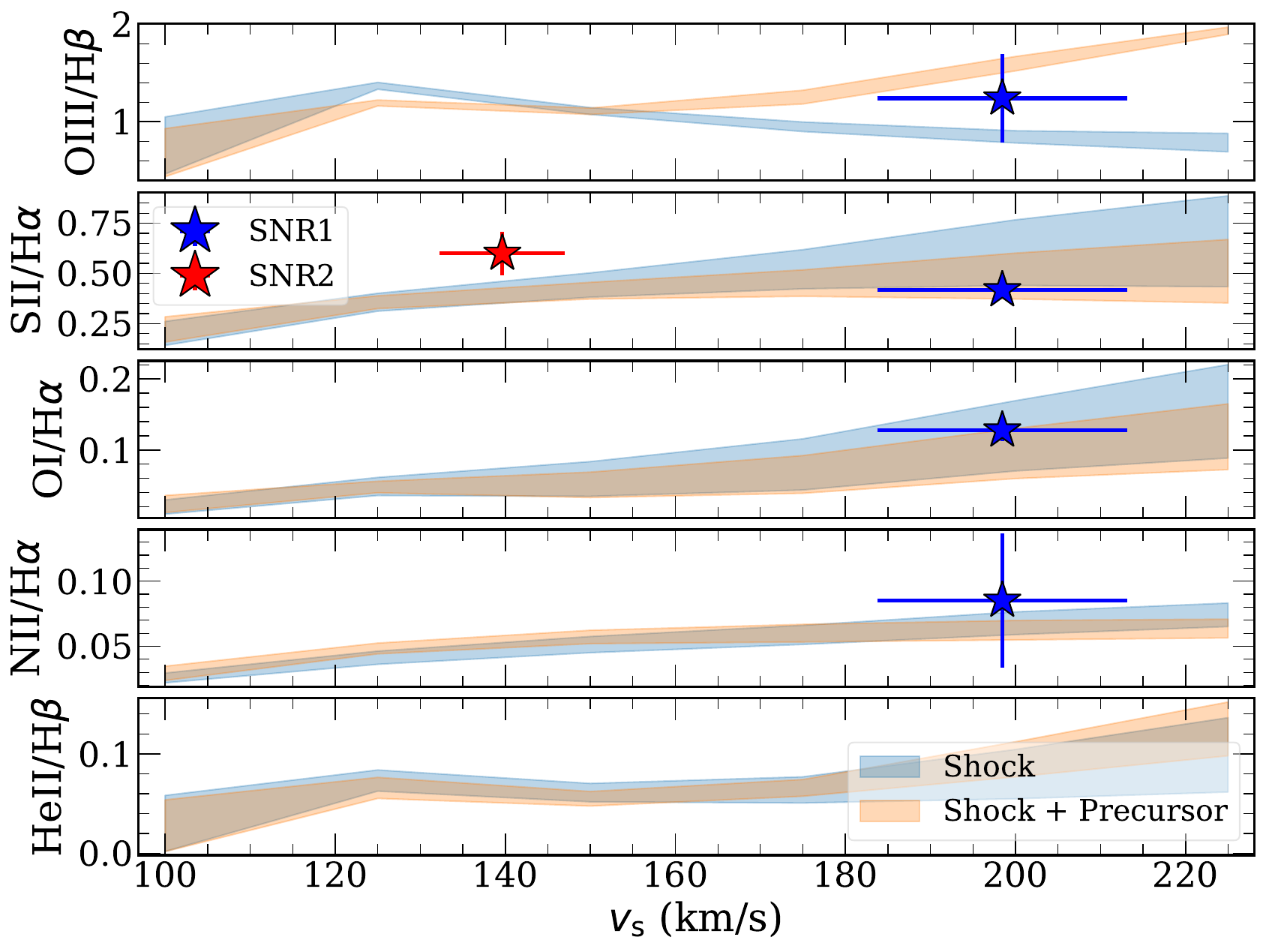}
    \caption{Comparison between the observed line ratios in the SNRs in the starbust region and the prediction from the radiative shock library \textsc{MAPPINGS V}. The line ratios of SNR1 are in good agreement with the predictions from the libraries. In the case of SNR2, the shock velocity could potentially be higher (see text for details).}
    \label{fig:mappings_snrs}
\end{figure}

In Fig.~\ref{fig:mappings_snrs}, we compare the line ratios from the broad components with the set of \textsc{MAPPINGS V} \citep{2018ascl.soft07005S} runs compiled by \citet{alarie_extensive_2019}. We focus on the broad component since it is most likely to trace the ionization produced by the SNR itself, while the narrow component is probably due to a mixture from the shock precursor and photo-ionization from neighbouring stars. We again chose the set of models with metallicity based on the SMC, which as alluded in Section~\ref{sub:x2} provide a good match to the metallicity of \thegalaxy (Figure~\ref{fig:metallicity}). We have estimated the shock velocity of the SNRs from the FWHM using $\vshock = 0.735$ FWHM \citep{soria_ultraluminous_2021}, valid for a spherically symmetric expanding ejecta, and assumed $n_\mathrm{H} = 1$ cm$^{-3}$ (our electron density map, Fig.~\ref{fig:electron_density}, suggest $n_\mathrm{H} < 100$ cm$^{-3}$ for the undisturbed ISM density). We have taken FWHM = 270$\pm20$ km s$^{-1}$ and FWHM = 190$\pm$ km s$^{-1}$ for SNR1 and SNR2, respectively, as representative values for the range of observed FWHMs. We show both the shock and shock + precursor models for completeness, although at the implied velocities the effects of the precursor mostly only affect the \oiii/\hb\ ratio.

The predicted line ratios support the idea that these regions are shock-ionized, but also help explain the lack of detection of the other broad components in SNR2. In the case of SNR1, the match between the observed line ratios and the predictions is very good. In the case of SNR2, the [S\,{\sc ii}]/\ha\ ratio may suggest a higher shock velocity than derived from the FWHM, in the 180--220 km s$^{-1}$ range. We find it difficult to explain this discrepancy either by varying the hydrogen density or the abundances. 3D effects could explain the discrepancy, or alternatively, deviations from spherical symmetry or contribution from adiabatic shocks could enhance the relationship between FWHM and $\vshock$ \citep{soria_ultraluminous_2021}. In any case, shock velocities in the 140--220 km s$^{-1}$ are suggested based on the lines detected, the kinematics and the values from the \textsc{MAPPINGS} libraries. Hereafter we adopt $\vshock = 140$ km s$^{-1}$ as a representative value, but the exact shock velocity is not critical for our conclusions. Adopting this value, and taking a similar \hb/\ha\ as for SNR1 ($\sim$0.2; Table~\ref{tab:snr_line_broadening}), we expect similar flux levels for the broad \oiii, \oi, \hb\ and \nii\ components ($\sim$0.05\ha\ or $\sim5\times10^{-16}$ \fluxcgs). This is comparable to the faintest single-line component we are able to detect (\heii), which has a flux $\sim$6$\times10^{-15}$ \fluxcgs, but the broadening likely smears the broad components with the continuum.

Regarding the \heii\ emission, according to the \textsc{MAPPINGS} libraries and the inferred shock velocities, \heii\ should be about 5\% and 10\% of the \hb\ emission for the SNR1 and SNR2, respectively. In the case of SNR2, \heii\ is not detected (S/N $\sim 1.4$; $F($\heii$) < 5\times10^{-17}$ \fluxcgs), so clearly this SNR cannot contribute meaningfully to the overall \heii, due to the slow shock velocity. In the case of SNR1, we detect only a narrow component with $F($\heii)$ = (6.2\pm0.2)\times10^{-16}$\fluxcgs\ but this is likely contaminated by contribution from X--2 (Fig.~\ref{fig:ngc5408x2_maps}). From the \textsc{MAPPINGS} libraries, we expect about a 35\% of this flux might come from the SNR, which is again too low to be detected ($\sim2\times10^{-16}$ \fluxcgs). Alhtough the FWHM of \oiii\ carries a large uncertainty, if the \heii\ arises in similarly faster ejecta, then the predicted value could be around twice as large (\heii/\hb\ $\approx0.2$ for $\vshock \sim300$ km s$^{-1}$). In reality the situation is more complex than a simple addition of shock and photoionization models, because the two processes, if acting simultaneously, will excite the gas in a non-linear fashion. In any case, the lack of broadening and the \textsc{MAPPINGS} libraries suggest most of the \heii\ contribution to the ionized region coincident with SNR1 is actually due to X--2.

\subsection{South West region: More Wolf-Rayet stars?} \label{sub:southwest}
We now focus on the region shown in the right panel of Fig.~\ref{fig:hst_rgb_closeup}, which is the only other region where nebular \heii\ is detected. The total \heii\ in this region is about 6$\times10^{-16}$ \fluxcgs\ or 5\% of the total \heii\ from the integrated galaxy spectrum. From Fig.~\ref{fig:hst_rgb_closeup} we can see the \heii\ also traces the \ha\ emission.

\begin{figure}
    \centering
\includegraphics[width=\linewidth]{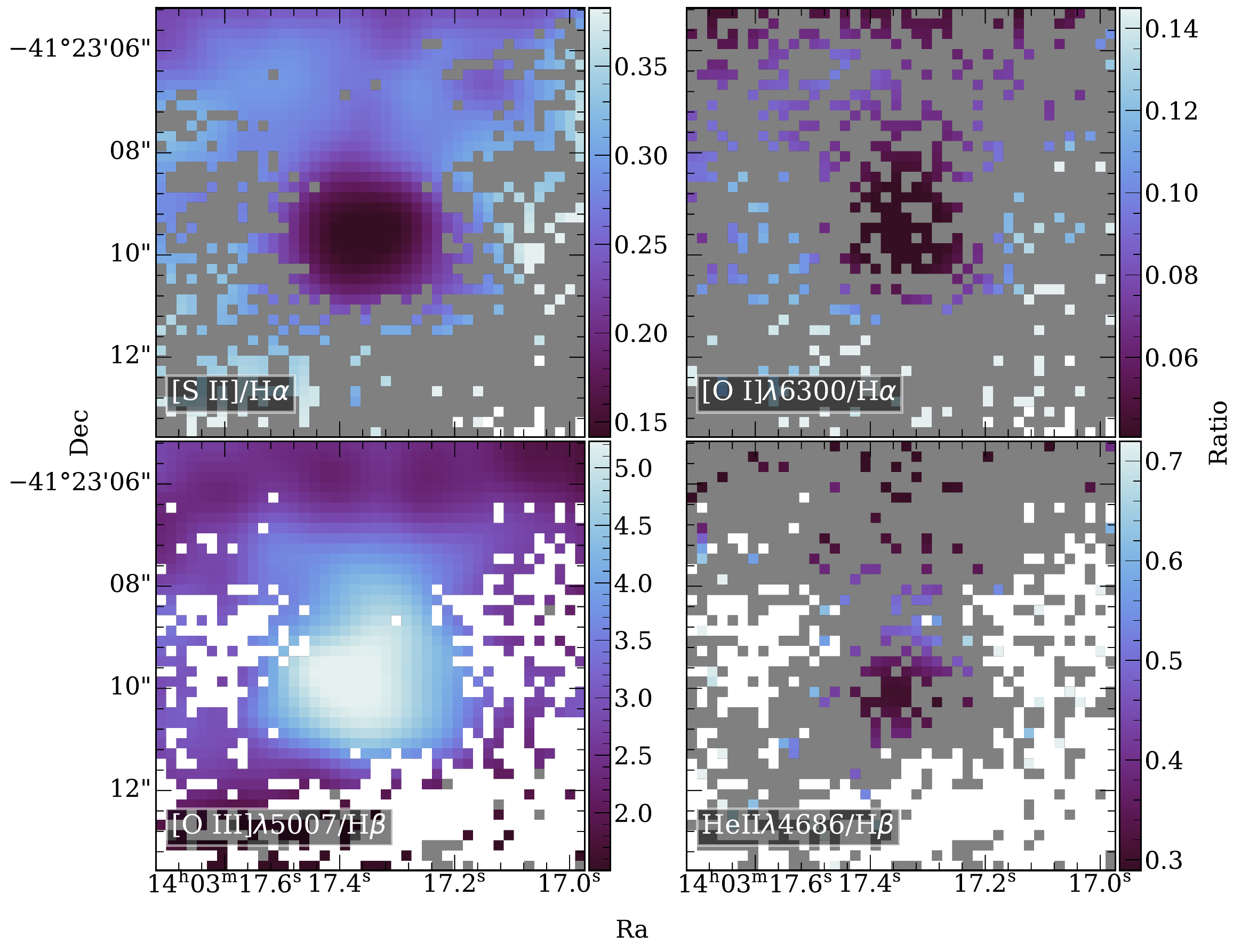}
    \caption{As per Fig.~\ref{fig:lineratios_ngc5408X-1} but now showing the line ratios in a 8.5"$\times$8.5" region around the high-excitation region shown in Fig.~\ref{fig:hst_rgb_closeup} right panel (rightmost white box in Fig.~\ref{fig:hst_rgb}). The enhanced \oiii/\hb\ ratio and the low \oi/\ha\ and [S\,{\sc ii}]/\ha\ ratios suggest photo-ionization as the main source of ionization.}
    \label{fig:lineratios_X3}
\end{figure}

The lines here show no evidence of broadening and their centroids are consistent with the systemic redshift. In Fig.~\ref{fig:lineratios_X3} we show the line ratios from this region. The line ratios are similar to those from the starburst region, namely, the enhanced \oiii/\hb\ ratio ($\sim$5) and the low \oi/\ha\ and [S\,{\sc ii}]/\ha\ ratios suggest photo-ionization as the main source of ionization. However, this region does not stand out in the WR feature maps (Fig.~\ref{fig:rgb_wr_features}). We have extracted a spectrum from a 2" region centered on the peak of the \heii\ emission to see if we could identify WR features, but the data quality is too low to confirm the presence of features associated with WR stars. To mitigate the low data quality, we have created a combined spectrum by extracting spectra from the same region for the four data cubes, and then stacking them to produce a high S/N spectrum. We note however that, the source being close to the edge of the field of view, the S/N is still low and the spectrum is affected by edge effects. 

\begin{figure}
    \centering
\includegraphics[width=0.99\linewidth]{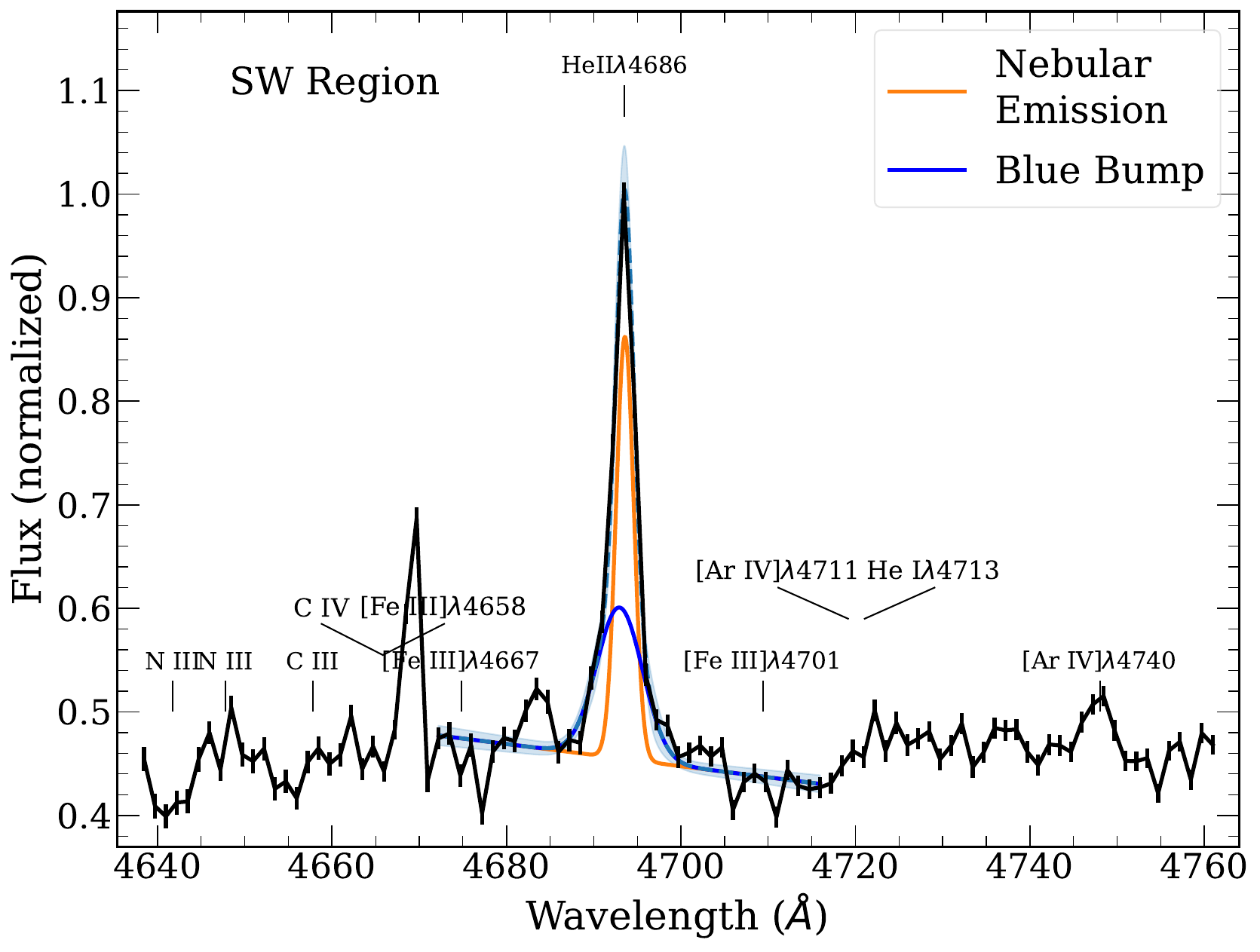}
    \caption{Stacked spectrum extracted from the \heii\ extended emission (2" around the peak of the emission) labelled as SW region (Fig.~\ref{fig:hst_rgb_closeup} right panel) combining the data from the four datacubes. There is tentative evidence for a broad \heii\ component associated with WR stars (see text for details). We have not modelled the remaining features as they are marginally above the continuum, while the C\,{\sc iv} and [Fe\,{\sc iii}]$\lambda$4658 features are displaced from the expected position based on the systemic redshift of \thegalaxy\ (cf. Fig.~\ref{fig:wr_features}).}
    \label{fig:broad_HeII_SW_reg}
\end{figure}

This spectrum is shown in Fig.~\ref{fig:broad_HeII_SW_reg}, where we have labelled the same features discussed above (Section~\ref{sub:wr_stars}; Fig.~\ref{fig:wr_features}) in the WR regions (Fig.~\ref{fig:wr_features}). We do find a broad \heii\ component is strongly required by the data ($\Delta$BIC $\sim$50) which is shown in blue in the Figure. However, the measured FWHM = 300$\pm100$ km s$^{-1}$ is unusually low for WR stars \citep[e.g.][]{brinchmann_galaxies_2008}. Other features are too faint, while C\,{\sc iv} is too far from the expected position based on the systemic redshift to be reliably identified as such, so we refrain from modelling them. 

We have examined whether the broadening could results from the stacking of slightly different portion of the source in the individual cubes. Only in the cube with the largest exposure (31\_207) the broad component is confidently detected ($\Delta$BIC $>$ 40; FWHM = 1368$\pm473$ km s$^{-1}$), which would indeed support the presence of WR stars in this region. Overall, this region shows less prominent WR features as well as an overall lower ionization (see in particular the absence of [Ar\,{\sc iv}] lines; cf. Fig.~\ref{fig:wr_features}), which may suggest a lower number of WR stars is responsible for the emission here. In Fig.~\ref{fig:hst_rgb_closeup} (right panel) a faint blue point-like source is visible in the center of the extended \heii\ region, which is likely the source of the high-excitation. If the excitation is due to a single WR star (or the number of WR stars is low), then the broad \heii\ component may be too faint to be detected.


An alternative possibility is that the high-excitation is due to a faint X-ray binary or an accreting system that was active in the past. We do not detect any source at the position of the \heii\ peak in any of the individual \chandra\ observations neither in the combined dataset (Fig.~\ref{fig:chandra_rgb})--  although the 3$\sigma$ upper limit is not very constraining ($L_X < 3\times10^{36}$ \ergs; Table~\ref{tab:source_fluxes}), due to the source close to the edge of the detectors in all observations. Nevertheless, we can rule out something akin to X-2. The blue nature of the source and the absence of strong X-ray emission thus suggests a young star, and therefore it is possible that the \heii\ emission is due to photo-ionization by a single WR star. However, we cannot rule out the possibility of a faint X-ray binary or an accreting system that was active in the past. Deeper X-ray observations or spectroscopy are required to confirm or rule out these possibilities.

\section{Discussion} \label{sec:discussion}

The subsolar metallicity, vigorous star-forming activity, the presence of the ULX \theulx\ and the extended \heii\ emission of NGC~5408 make it an ideal testbed to examine the origin of the \heii\ emission in metal-poor star-forming galaxies. Its global properties (Table~\ref{tab:line_ratios}) place \thegalaxy\ well within the star-forming classification, both in the classical Baldwin-Phillips-Terlevich (BPT) diagrams \citep{baldwin_classification_1981}, but more interestingly, in the classification proposed by \citet{shirazi_strongly_2012} using the \heii/\hb\ vs \nii/\ha, which is more restrictive and, as shown by \citet{kouroumpatzakis_gas_2025}, better at separating AGN from star-forming galaxies. The same is true if we look at other properties such as e.g. \heii/\hb\ vs EW$_\mathrm{H\beta}$ \citep{kouroumpatzakis_gas_2025}. Moreover, we have shown that several of the mechanisms proposed to explain the origin of the nebular \heii\ line and other high-excitation lines (e.g. \nev) in these galaxies, such as shocks \citep{izotov_detection_2012}, photoionization by WR stars \citep{schaerer_about_1996, guseva_spectroscopic_2000,shirazi_strongly_2012} or by XRBs/ULXs \citep{schaerer_x-ray_2019,simmonds_can_2021}, are all present in \thegalaxy\ (Section~\ref{sec:data_analysis}), making it a perfect laboratory to assess their relative contribution in producing the observed \heii\ emission.

In turn, the IFU observations have allowed us to provide a detailed view of the nebula around \theulx\ (Section~\ref{sub:ngc5408x1}), which constitutes one of the few nearby examples of the capacity of ULX to produce extended He{\sc iii} regions \citep{pakull_optical_2002, berghea_spitzer_2012, kehrig_contribution_2021, gurpide_quasi-isotropic_2024,guo_photoionization_2026}. We therefore first discuss the implications of our findings in the context of the nebular \heii\ problem, and then discuss the specific properties of the \theulx\ nebula.

\subsection{\thegalaxy\ as a testbed for the nebular \heii\ problem}

We have distinguished three areas of high-excitation from the spatial distribution of the \heii\ line: the nebula associated with the ULX (Section~\ref{sub:ngc5408x1}), the starburst region (Section~\ref{sub:starburst}) and another region south west from the main star-forming region (Section~\ref{sub:southwest}). Combining the spatial extent of the X-ray and \heii\ emission we can assess the various sources responsible for the nebular \heii\ in \thegalaxy\ and its association with X-ray emission, if any.

\begin{figure}
\centering
\includegraphics[width=0.49\textwidth]{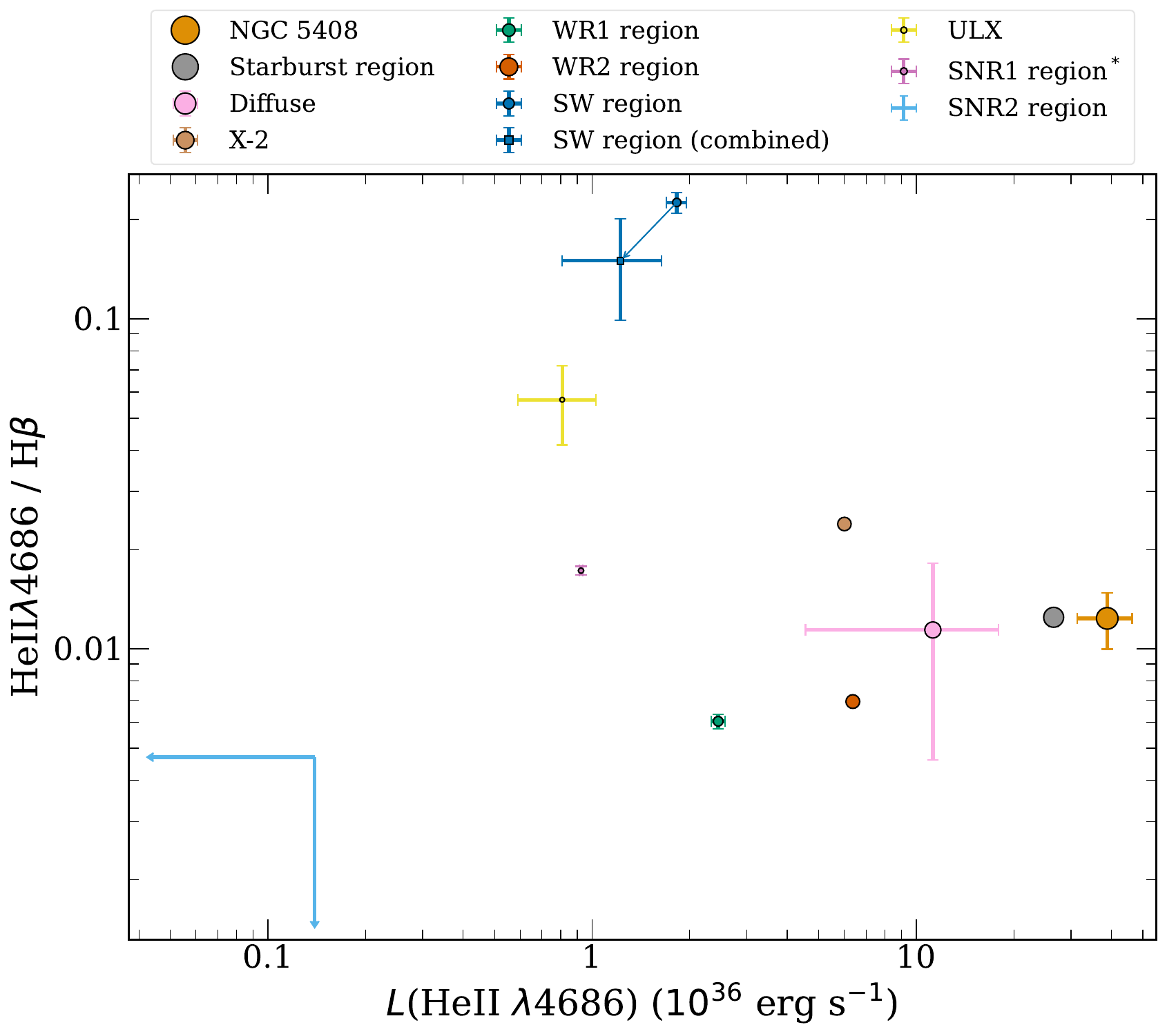}
\caption{Contribution to the nebular \heii\ from the various high-excitation regions identified in \thegalaxy. The \heii/\hb\ line ratios and the \heii\ luminosity are measured from the regions of interest detected in the \thegalaxy\ galaxy (see Tables~\ref{tab:line_ratios} and ~\ref{tab:snr_line_broadening}). Luminosities are not extinction-corrected and are given from the narrow components only. For the SW region, we quote the flux measured from cube 3, where the evidence for a broad component is marignal, and from the stacked spectrum, where a broad component is detected, so that the uncertainty associated to the inclusion of the broad component can be appreciated. The ``diffuse'' emission corresponds to the areas of the FOV where no apparent high-excitation sources are present (see text for details). For SNR1, we have applied the contamination factor from X--2 emission estimated in Section~\ref{sub:supernova_remnants}. Marker sizes are proportional to the percentage contribution to the total \heii\ emission in \thegalaxy.} \label{fig:heii_contributions}
\end{figure}

Fig.~\ref{fig:heii_contributions} shows the \heii\ luminosities as a function of the \heii/\hb\ ratio determined from the spectra extracted from these high-excitation regions \thegalaxy\ (see Tables~\ref{tab:snr_line_broadening} and ~\ref{tab:line_ratios}) and the galaxy as a whole. We can see that the bulk of the narrow (nebular) \heii\ emission is produced in the starburst region (about 68\%). The narrow component of the ULX contributes a mere $\sim2$\% while the SW region contributes about $\sim$ 3--5\% (depending on whether we consider the broad component significant; Section~\ref{sub:southwest}). We have confirmed that the remaining $\sim$25\% is produced in the diffuse emission across the remaining of the FOV (labelled in the Figure as ``diffuse''), which we cannot confidently associate to a high-energy source.

From a high-energy source point of view, we can see that in \thegalaxy\ WR stars provide the bulk of the excitation. From the WR1 and WR2 regions and the remaining flux in low S/N regions around them we estimate about 40\% of the emission is produced by WR stars in the main starburst region (25\% directly from the WR1 and WR2 regions; Table~\ref{tab:line_ratios}). The number could be as high as $\sim43-45$\% if we include the contribution from the SW region -- where the evidence for WR stars is more tentative -- and even higher if WR stars do indeed contribute to the \heii\ emission closer to X-2. The former two regions show no evidence of X-ray excitation (Sections~\ref{sub:starburst} and ~\ref{sub:southwest}; Fig.~\ref{fig:chandra_rgb}) while the situation around X-2 is less clear, but likely a contribution from shocks, photo-ionization by WR stars and more tentatively by the core of X-2 itself, contribute to create the extended \heii\ emission (Section~\ref{sub:x2}). Remarkably, the region associated with X-2, which would have gone unnoticed both in terms of WR features and X-ray emission, contributes a significant $\sim$25--27\% (18--20\% coming directly from our extraction region, Table~\ref{tab:line_ratios}, and a $\sim7$\% from the lower S/N regions south of X--2, see Figure~\ref{fig:lineratios_X2}), much more than the bona-fide ULX X--1. The ULX, despite contributing the bulk of the X-ray emission (Table~\ref{tab:source_fluxes}) and powering an extended He\,{\sc iii} region of about 30\,pc, contributes only a 2\% to the total \heii\ emission via hard photo-ionization. We have also detected SNRs in the main starburst region (Section~\ref{sub:supernova_remnants}), but their contribution to the total \heii\ is about $\lesssim$3\%. Our study thus reinforces similar findings in the low-metallicity galaxy IZw 18, where optical IFU spectroscopy and subsequent \textit{JWST} MIRI observations have shown that the ULX contributes a few percent to the total high-excitation lines observed in the galaxy \citep{kehrig_contribution_2021}, while WR stars play a significant role too \citep{hunt_interstellar_2025} \citep[see also][]{lecroq_nebular_2023}. 

Below we discuss in more detail how various processes invoked to explain the nebular \heii\ in low-metallicity galaxies fit within the results obtained for \thegalaxy.

\subsubsection{Shocks}

As stated above, shocks, particular from SNRs, have also been proposed as a mechanism to explain the presence of nebular \heii\ in metal-poor star-forming galaxies \citep{izotov_detection_2012}. These authors compared the \heii/\hb\ and \nev/\hb\ line ratios observed in a sample of BCDs with the predictions from radiative shock libraries, and found that fast shocks (300--500 km s$^{-1}$) could match the observed ratios if their contribution to the total ionization is kept at $\sim10$\%. While \citet{izotov_detection_2012} considered integrated line ratios in their comparison with radiative shock libraries, here we have been able to identify and localize two SNRs in the starburst region north-west of \theulx\ (Section~\ref{sub:supernova_remnants}), such that distorsions to the line ratios introduced by other high-energy sources (as it is clearly the case here) are mitigated. 

In the case of \thegalaxy, we have shown the SNRs contribute much less than the 10\%, between 2--3\% to the total ionization (Tables~\ref{tab:line_ratios} and Tables~\ref{tab:snr_line_broadening}). Hence our work would suggest shocks, at least produced by SNRs, are unlikely to explain the \heii\ problem. Thus, \thegalaxy\ joins \iz\ and SBS 0335 -- 052E, where similar conclusions has been reached through the MIR line ratios \citep{hunt_interstellar_2025,mingozzi_exploring_2025} \citep[see also][]{lecroq_nebular_2023}. Another, weaker argument against shocks as the source of the high-excitation lines in metal-poor SFR galaxies can be made regarding the shock velocities. In this work and our previous work \citep{gurpide_muse_2022}, the inferred shock velocities for SNRs are systematically lower than those required to match the \heii\ and \nev\ ratios \citep{izotov_detection_2012} (with the caveat highlighted above about the the validity of comparing the line ratios with shock libraries over such a large region). Similar low velociites were found rencently by \citet{kopsacheili_supernova_2024} in a census of optically selected SNRs in NGC~7793, where 65\%\footnote{The figure may be higher as SNRs with $\vshock < 100$ km s$^{-1}$ are excluded from this figure.} were found to have shock velocities below 300 km s$^{-1}$. Larger samples of SNRs in nearby galaxies with estimated shock velocities would be interesting to determine whether such fast $\vshock$ are common in SNRs in the post-Sedov-Taylor, radiative phase.

\subsubsection{XRBs, ULXs and hidden high-energy sources}

As alluded to above, another of the proposed engines behind the nebular \heii\ line (and other high-excitation lines) are populations of HMXBs/ULXs. In this context, \citet{simmonds_can_2021} combined stellar population templates with realistic numbers of ULXs per unit star-forming rate to examine whether the \heii/\hb\ ratios observed in a sample of metal-poor galaxies could be reproduced. Our observations offer a perfect test to their predictions, as these authors employed \theulx\ as a template for a realistic ULX ionizing spectrum. The mean \heii/\hb\ ratio over the whole portion of the galaxy observed by MUSE is $\sim$0.01 (Table~\ref{tab:line_ratios}). The exact predicted \heii/\hb\ ratio depends on the number of ULXs/HMXBs assumed per SFR unit, but we can also estimate this quantity from the MUSE observations. We caution that our MUSE observations do not cover the full extent of the galaxy, but the observed region may be considered large enough to be representative of the average properties of the galaxy. 

We can estimate the SFR of \thegalaxy\ from the integrated $L($\ha) emission and the well-known relationship between $L($\ha) and SFR \citep{kennicutt_star_1998}. We measured an extinction-corrected luminosity $L($\ha) = (1.14$\pm0.02)\times10^{40}$ \ergs\ from the narrow component of the spectrum integrated over the whole field (Table~\ref{tab:line_ratios}), which translates to a SFR = 0.091$\pm0.001$ ($M_\odot$ yr$^{-1}$). We obtain consistent results from the flux calibrated cube 1 (Appendix~\ref{sec:data_quality_appendix}). We estimate that the contribution from \theulx\ to the total $L(H\alpha)$ as estimated in a \aperturezie\ around \theulx\ is about 0.5\%. Using the same aperture around X--2 we estimate a contribution of $\sim$7\%, but this region likely contains some contribution from the stars themselves. Therefore the estimated uncertainty approximately encompasses any correction due to the X-ray sources. The unabsorbed 0.5 -- 7 keV X-ray luminosity of the sources in the same area (entirely dominated by \theulx; Table~\ref{tab:source_fluxes}) is $L_X = (6.63\pm 0.05)\times10^{39}$ erg/s. With both estimates we arrive at $\log (L_X /$SFR) [\ergs\ ($M_\odot $yr$^{-1})^{-1}$] = 40.86$\pm0.01$ for \thegalaxy. Increasing the error a factor $\sim3$ would encompass any variations due to differences in the X-ray band employed \citep[e.g. the 0.5 -- 8 keV band as in][]{senchyna_high-mass_2020, simmonds_can_2021} or if we use the observed $L_X$ instead of the unabsorbed one \citep[e.g.][]{kouroumpatzakis_gas_2025}.

At face value, the \heii/\hb\ ratios and the derived $\log (L_X /$SFR) are consistent with \citet{simmonds_can_2021}, that is, these two metrics alone would indeed lead to the conclusion that the ULX is sufficient to produce the observed line ratios. However, our spatially resolved analysis paints a different picture: we have shown in Section~\ref{sub:ngc5408x1} that \theulx\ only contributes to a mere 2\% to the total \heii\ (see also Fig.~\ref{fig:flux_maps}). Hence here in \thegalaxy\ we find a similar situation as for \iz: spatially-resolved observations show the ULX is displaced $\sim200$ pc from the peak of the nebular \heii\ emission and contributes only to a few percent of the total nebular \heii\ \citep{kehrig_contribution_2021}, but works dealing with integrated quantities suggest the HMXB there \textit{can} account for the nebular \heii\ emission \citep{schaerer_x-ray_2019}. This again highlights the importance of spatially resolved observations to disentangle the contribution from different sources and importantly, account for the spatial distribution of the ionized gas. 

Another intringuing aspect regarding the efficiency in producing extended He\,{\sc iii} regions is illustrated by the the comparison of X--1 and X--2 nebular \heii\ emission. The former, despite being a bona-fide ULX with an X-ray luminosity of $L_X \sim 10^{40}$ \ergs\ produces around $\sim$2.5 less \heii\ emission than X--2, which is a much fainter source ($L_X \sim 10^{37}$ \ergs). One possibility is that X--2 was brighter in the past. The \textit{Chandra} data does not allow to examine the variability in detail due to the short exposures, but both the radio and optical data suggest the source was more active in the past: the continuum was brighter by about 2 orders of magntiude and broad Balmer and He I components were present in its optical spectrum, largely absent in the more recent MUSE observations from 2024 \citep{soria_jets_2026}. Thus, the multiwavelength data suggest X--2 could have been more active in the past. However, ascribing the difference in \heii\ production between X--1 and X--2 solely to X--2 being brighter in the past seems problematic, given that X--1 has been active and fairly bright among the ULX class going back as far as the early 2000s.

Another possibility, which does not require X--2 to have been substantially brighter in the past, is the differences in \heii\ production arise from the interplay between different ionization sources. It has been shown \citep{berghea_first_2010, berghea_spitzer_2012, gurpide_quasi-isotropic_2024} that stars can excite the ISM to a low-ionization levels, which are further excited by the high-energy photons from the ULX, boosting the production of high-excitaiton lines. In the context of ULXs, \citet{berghea_first_2010} showed the [O{\sc iv}]$\lambda$25.89$\mu$m line luminosity can be increased by a factor of three when additional contribution from O stars is included in the photo-ionization modelling. Similarly, \citet{gurpide_quasi-isotropic_2024} showed the luminosity and area over which high-ionization lines are produced is also increased when background stars participate in the excitation alongisde the ULX. This effect may readily explain the stark differences in the spatial distribution and intensity of the \heii\ emission around \theulx\ and X--2: \theulx\ is in an area of the galaxy relatively isolated, while X--2 is located in the main starburst region (Fig.~\ref{fig:hst_rgb}), where the contribution from the stars is likely to be significant as alluded in Section~\ref{sub:x2} (see Figure~\ref{fig:ngc5408x2_maps} \citep[see also the case of the ULX in \iz;][]{kehrig_contribution_2021, hunt_interstellar_2025}. Detailed photo-ionization modelling of the nebular \heii\ emission in \thegalaxy\ is needed to fully understand the impact of the nearby population of sources, and this is beyond the scope of this work, but our work suggests these synergic effects cannot be neglected when examining the origin of the nebular \heii\ emission in metal-poor star-forming galaxies. This may also be an important effect studies dealing with integrated quantities may overlook. A similar argument may be made about the interplay between shocks and photo-ionization, which as shown in Section~\ref{sub:x2} are too likely to play a role. However, the synergy between the two mechanisms is much less studied from a theoretical point of view.

The identification of a system such as X--2 in \thegalaxy\ raises another important question in the context of the nebular \heii\ problem: how many of these systems are lurking in nearby galaxies, and can they meaningfully contribute to the nebular \heii\ emission? As stated above, in \thegalaxy, the contribution from X--2 and the nearby stars is significant and greater than the readily identifiable ULX. Several examples of these systems -- a faint X-ray core but with surrounding feedback signatures pointing to an otherwise extremely energetic source -- have been found in nearby galaxies: NGC~7793~S26 \citep{pakull_300-parsec-long_2010,soria_radio_2010}, S10 in NGC~300 \citep{urquhart_newly_2019, mcleod_optical_2019} and M51 ULX-1 \citep{urquhart_multiband_2018} with \heii\ (and \nev) emission associated with them. In the case of S26, the shock velocities are high enough to excite \heii, while in the case of M51 ULX-1, the excitation is mostly due to EUV/X-ray photo-ionization\footnote{In the case of S10, observations targeting high-excitation lines have not been performed.}. Thus, X--2 adds to the evidence that truly ``invisible`` high-energy sources --  either because they are no longer active, or similar to the Galactic edge-on ULX SS433 \citep{fabrika_properties_2005, middleton_nustar_2021}, because the accretion disc/funnel is not oriented towards our line of sight -- could meaningfully contribute to the \heii\ nebular emission in star-forming galaxies. Given that the production efficiency of HMXBs/ULXs systems decreases with metallicity \citep{lehmer_metallicity_2021} and that the orientation of the disc should be insensitive to metallicity, this type of ``obscured`` systems may well be more prevalent at low metallicities too. What remains unclear is whether the most efficient mechanism of \heii\ production is via photo-ionization or shocks in these systems.

What is clear from the above is that at least in \thegalaxy, the X-rays do not seem to be correlated with the \heii\ emission. This would support the conclusions reached by \citet{lecroq_nebular_2023} through a binary population synthesis comparing the contribution to the total \heii\ from XRBs with that produced by regular stars (including binaries), and found the contribution from X-rays from XRBs to be negligible.\citet{kouroumpatzakis_gas_2025} argued that X-rays must be behind the \heii\ nebular emission, because the X-ray and \heii\ luminosities are well correlated in both star-forming and AGN galaxies. If this the case, these two quantities should be correlated \textit{within} a given galaxy as well, but we have already showed that this is not the case in \thegalaxy\ (e.g. Fig.~\ref{fig:chandra_rgb}). We have already noted the global properties of \thegalaxy\ are prototypical to study the nebular \heii\ problem. This is also the case if we compare its X-ray/optical properties with some of the correlations derived by these authors between X-rays and galaxy properties.

For instance, with a metallicity \met $\approx8.0$ and the $\log (L_X$/SFR) derived above, \thegalaxy\ would fall slightly above the 1$\sigma$ of the correlation derived by the authors between these two quantities. \citet{kouroumpatzakis_gas_2025} note star-forming galaxies can be broadly divided in two groups above and below \met $\approx8.0$, with the low-metallicity group being highly scattered around the correlation. The authors atribute the scatter to the stochastic nature of the X-ray sources in low-metallicity galaxies. This could be consistent with our findings, if for instance, we happened to observe X--1 in a particularly luminous state since its discovery in the early 2000s. However, at least in this galaxy, stocashticity would seem to push \thegalaxy\ towards even higher $\log (L_X /$SFR), given that as alluded to above X--2 was almost certainly brighter in the past. Another alternative is the other possibility to explain the apparent dimmness of X--2, the inherent anisotropy of super-Eddington discs \citep[e.g.][]{poutanen_supercritically_2007,king_masses_2009}. This could explain why, on the whole, X-rays and \heii\ luminosity are correlated, but on a object-by-object basis, a lot of scatter appears \citep[see also][]{senchyna_high-mass_2020}. It would also explain the higher scatter at low metallicities, because, as noted above, the prevalence of super-Eddington accretors increases with decreasing metallicity, and an increased fraction of anisotropic emitters would more strongly distort the relation between nebular \heii\ and X-rays. In any case, \thegalaxy\ would seem to support the highly scattered nature of the low-metallicity galaxies in the X-ray/SFR vs metallicity correlation, and may suggest a distinct mechanism compared to the high-metallicity group.

With regards to the linear relationship between the $\log$ X-ray luminosity ($\log L_{X, 0.5 - 7\,\mathrm{keV}} \approx 39.8$; Table~\ref{tab:source_fluxes}) and the $\log$ \heii\ luminosity ($\log L($\heii) $\approx 37.5$; Table~\ref{tab:line_ratios}) also derived by these authors, \thegalaxy\ would sit only slightly above the linear relationship. The fact that \thegalaxy\ approximately fits in these correlations is surprising, given that the bulk of the \heii\ emission is not due to X-ray sources, but rather to WR stars. This could suggest the correlation in its own cannot be used to argue for X-rays as the main driver of the \heii\ emission. It is possible that a given \heii\ ``floor'' is provided by WR stars, with an additional \heii\ component from stochastic X-ray sources (either due to beaming or actual stochastic variability), whose importance could grow inversely with metallicity \citep{shirazi_strongly_2012}. Clearly, a better understanding of sources such as X--2, their prevalence, variability and true energetic output are needed to understand the relationship between X-rays and \heii\ emission.

\subsection{The \theulx\ photoionized nebula}\label{sub:discussion_nebula}

We have also examined the photo-ionized nebulae first reported by \citet{kaaret_photoionized_2009} using long-slit spectroscopy. The IFU data has allowed to resolve the structure in detail, clearly highlighting the offset between the \heii\ line and the lower-ionization lines as hinted at in their study. We have further showed that the \theulx\ powers an extended ($\sim$\nebularsize) He{\sc iii} region with an extinction-corrected luminosity of $\sim$1$\times10^{36}$ erg/s \citep[see also][]{guo_photoionization_2026}. 

Using photo-ionization modelling, \citet{kaaret_photoionized_2009} argued that the X-ray emission from \theulx\ is approximately consistent with the X-ray flux required to power the \heii\ and \nev\ lines in the nebula, implying the X-ray emission cannot be strongly beamed. Their study could not constrain the geometry of the nebula, and employed spherical symmetry, arguing that if the nebula did not fully cover the compact object, then their estimated X-ray flux from the nebula was a lower bound. The IFU observations show spherical symmetry may not be a bad approximation for high-excitation lines such as \heii\ (Fig.~\ref{fig:ngc5408x1_maps}). However, at larger distances, it is clear the nebula is not symmetric. From the \oi\ images a covering fraction of $<0.5$ is suggested. Indeed, in a recent publication \citet{guo_photoionization_2026} showed the integrated line fluxes and shape of the nebula cannot be reproduced with the line-of-sight spectrum, indicating some beaming is indeed at play. We note that the nearly-iosotropic \heii\ emission may be accounted for by the EUV of the source, but the X-ray emission could still escape within a narrow cone \citep[see discussion in][]{gurpide_quasi-isotropic_2024,beuchert_exploring_2024}. Estimating the luminosity required to power the nebula will likely require to account for the non-trivial geometry of the nebula, while accounting for possible beaming of the X-ray emission, and is left for future work.

We have also shown that there is no evidence for shock-ionization around \theulx\ (e.g. Fig.~\ref{fig:lineratios_ngc5408X-1}). This is intriguing, given the presence of resolved radio emission around \theulx, which has been attributed to jet activity \citep{soria_ultraluminous_2006, lang_radio_2007}. A very similar case is presented in Holmberg~II~X--1, where it was found part of the extended He{\sc iii} emission is coincident with the radio jet lobes \citet{cseh_unveiling_2014}, yet the environment shows no evidence for shock-ionization \citep[e.g.][]{berghea_first_2010}. As suggested by \citet{cseh_unveiling_2014}, this may indicate the jet activity is still young, younger than the recombination timescale of the gas.

\section{Conclusions} \label{sec:conclusions}

We have shown that \thegalaxy\ provides a perfect case study for the \heii\ problem, similar to other prototypical, low-metallicity galaxies containing ULXs, such as I Zw 18 or SBS 0335 -- 052E. By resolving the ionized gas and through several diagnostics, we have identified the main contributors to the nebular \heii\ emission in this galaxy. Our main findings are:
\begin{itemize}
\item We have found that the bulk of the contribution comes from WR stars, which account for 40\% or more of the nebular \heii\ emission. The ULX \theulx\ contributes only about 2\%, while SNRs contribute about $\lesssim$3\%. Interestingly, we have identified a faint X-ray source (X--2), which despite its faintness shows clear signatures of strong interaction with the ISM, and that, likely partialy aided by WR stars, contributes a significant 25--27\% to the total \heii\ emission. This may suggest considering sources such as X--2 -- which is either an off-axis ULX or a system that switched off in the past -- in the context of the \heii\ problem might be important. The remaining contribution comes from diffuse areas of low S/N which we cannot associate with a particular high-energy source.
\item We have also shown that despite previous works claiming ULXs -- in particular the one studied here -- as a potential engine for the \heii\ problem, their contribution is relatively minor compared to other sources such as WR stars. This emphasizes the importance of accounting for the interplay between various ionization sources as well as the spatial distribution of the gas. A ULX embedded in a stellar cluster may have a much different impact than a relatively isolated ULX in terms of exciting He\,{\sc iii} regions. This may explain the difference in X-ray luminosities and \heii\ production efficiency of X--1 and X--2.
\item In \thegalaxy, the X-rays are \textit{not} correlated with the \heii\ nebular emission. WR stars, accreting systems currently inactive or with discs pointed away from our line of sight or X-ray-bright ULXs being in an isolated can all distort the relationship between \heii\ and X-rays.
\end{itemize}

\begin{acknowledgements}

We thank the anonymous referee for his valuable feedback which helped improved the manuscript. This project has received funding from the European Union's Horizon Europe research and innovation programme under the Marie Skłodowska-Curie grant agreement NO HORIZON-MSCA-2025-PF-01-01 101282442. NCS acknowledge support from the Science and Technology Facilities Council (STFC) grant ST/X001121/1 and the Spanish Ministry project PID2023-151905OB-I00. This research has made use of data obtained from the Chandra Data Archive and the Chandra Source Catalog, both provided by the Chandra X-ray Center (CXC). It has also made use of observations made with the NASA/ESA Hubble Space Telescope and obtained from the Hubble Legacy Archive, which is a collaboration between the Space Telescope Science Institute (STScI/NASA), the Space Telescope European Coordinating Facility (ST-ECF/ESA), and the Canadian Astronomy Data Centre (CADC/NRC/CSA). It is also based on observations collected at the European Organisation for Astronomical Research in the Southern Hemisphere under ESO programme(s) 113.26LE.001. AG is grateful to S. de los Lobos for the discussion on the data correction issues.
\end{acknowledgements}

\bibliographystyle{aa}
\bibliography{ngc5408_muse}
%
%

\begin{appendix} 
\section{Log of the observations used in this work}

\begin{table*}
    \centering
    \caption{Log of the MUSE and \textit{Chandra} observations used in this work.}
    \label{tab:log_data}
 \resizebox{\linewidth}{!}{
     \begin{tabular}{lcccccccc}
    \hline
     \noalign{\smallskip}
    Telescope/Instrument & ObsId & Date  & Target &Exposure &  $\alpha_\mathrm{J2000}$ & $\delta_\mathrm{J2000}$ & PSF\tablefootmark{a} & PSF$^\prime$\tablefootmark{b} \\ 
      &    &       &        &    ks   & deg                      & deg                      & FWHM & FWHM \\
       &   &       &        &         &                          &                          & arcsec & arcsec \\
        \hline
        \hline
           \noalign{\smallskip}
   \multirow{5}{*}{VLT/MUSE} \\   &  ADP.2024-05-15T08:15:03.656 & 2024-05-01  & NGC 5408 X-1 & 0.56 & 210.8316 & -41.3832 & 1.03 &  0.65$\pm0.03$ \\
       & ADP.2024-07-26T07:35:31.207 & 2024-06-22  & NGC 5408 X-1 & 2.09 & 210.8318 & -41.3832 & 0.96 & 0.75$\pm$0.08 \\
       & ADP.2024-07-27T00:33:08.114 & 2024-06-27  & NGC 5408 X-1 & 0.56 & 210.8315 & -41.3832 & 1.54 & 0.90$\pm$0.06\\
       & ADP.2024-07-27T00:33:08.118 & 2024-06-27  & NGC 5408 X-1 & 1.41 & 210.8323 & -41.3840 & 1.73 & 0.91$\pm$0.05 \\
         &   &       &        &         &                          &                          &  \\
  \multirow{9}{*}{\textit{Chandra}/ACIS-S}  &       2885 & 2002-05-07 & NGC 5408   & 4.68 & 210.8457 & -41.3862 &  \\
&4555 & 2003-12-20 & NGC 5408   & 4.67 & 210.8374 & -41.3755 &  \\
&4556 & 2004-02-09 & NGC 5408   & 4.45 & 210.8417 & -41.3782  & \\
&4557 & 2004-12-20 & NGC 5408   & 4.66 & 210.8381 & -41.3754 &  \\
&4558 & 2005-01-29 & NGC 5408   & 4.68 & 210.8409 & -41.3777 &  \\
&11032 & 2010-05-02 & NGC 5408 X-1   & 11.04 & 210.8298 & -41.3849 & \\
&11033 & 2010-05-15 & NGC 5408 X-1   & 11.05 & 210.8293 & -41.3838 & \\
&11034 & 2010-05-28 & NGC 5408 X-1   & 10.89 & 210.8289 & -41.3834 & \\
&13018 & 2010-09-12 & NGC 5408 X-1   & 10.89 & 210.8301 & -41.3812 & \\
          \noalign{\smallskip}
         \hline
    \end{tabular}%
 }
 \tablefoot{
 \tablefoottext{a}{Value for the PSF FWHM estimated from the automatic pipeline (\textsc{SKY\_RES} keyword in the headers).}\\
 \tablefoottext{b}{PSF FWHM estimated from fitting five stars in the field of view using a Moffat circular profile with free $\beta$ index.}
 }
\end{table*}
 
\section{MUSE data quality verification}\label{sec:data_quality_appendix}
\begin{figure}
    \centering
    \includegraphics[width=0.49\textwidth]{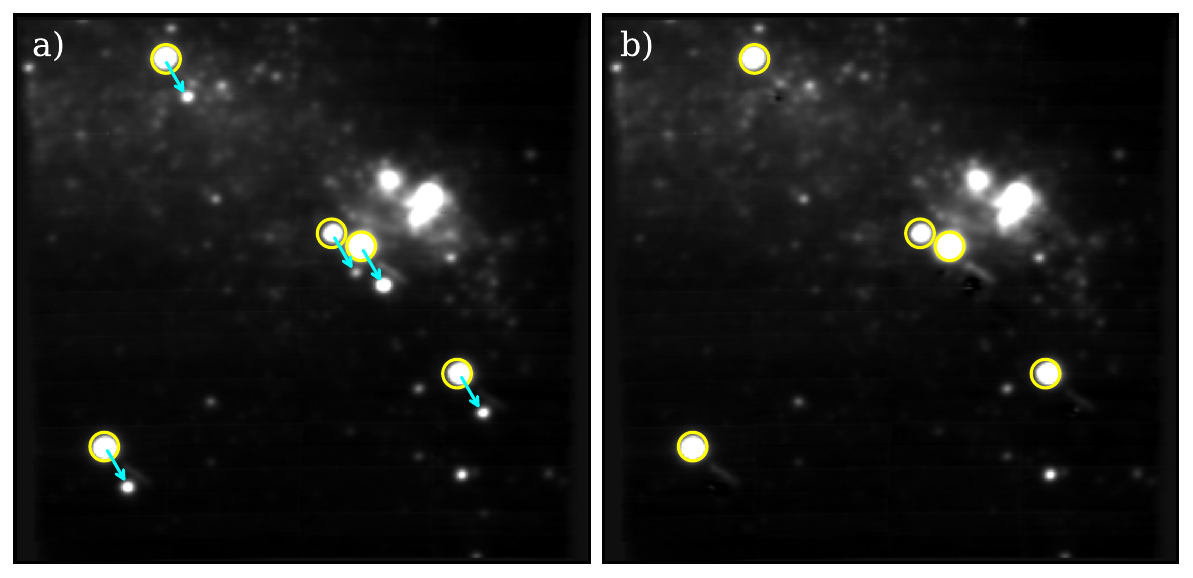}
    \caption{Comparison between the white light image from cube 3 before and after correcting for problems in the tracking. Panel a) shows the raw white light image, with the five bright \textit{Gaia} sources indicated with yellow circles and the direction of the offset pointing to the duplicate stars shown as a cyan arrow. Panel b) the same image after the correction (see text for details).}\label{fig:white_light_deblending}
\end{figure}

During the analysis of Section~\ref{sub:ngc5408x1} we noted a discrepancy between the pipeline-derived PSF FWHM \citep{weilbacher_data_2020} and our estimate. This together with the presence of ``duplicate'' stars -- see panel a in Figure~\ref{fig:white_light_deblending} and below-- in datacube 3 (hereafter we refer to the cubes in chronoligcal order) prompted us to examine the data quality of the cubes in more detail, in particular, the PSF and the absolute flux calibration.

In the case of the PSF, the automatic pipeline is obtained by averaging multiple measurements of unresolved sources in the broadband white light images\footnote{\url{https://www.eso.org/sci/observing/phase3/p3sdpstd.pdf}}. We followed the same procedure and fitted the five bright stars in the field of view (see e.g. Figure~\ref{fig:white_light_deblending}) using a Moffat circular profile and allowing its $\beta$ index free to vary. We quote the derived FWHMs in Table~\ref{tab:log_data} along with the pipeline values. As can be seen in, there is a discrepancy between the pipeline-derived values and our estimated in all cases. The reason for the discrepancy is unclear, but several factors suggest our estimate reflects better the true PSF FWHM than the automatic pipeline value because ours are closer to (although somewhat smaller than) the average FWHM determined by the slow guiding system and the stars fitted during the pipeline quality control. Our estimates are also more consistent with the value reported by \citet{guo_photoionization_2026}, who carried out the data reduction manually.

For the absolute flux calibration, we compared the $G$-band magntiudes of the five bright stars in the field (e.g. Figure~\ref{fig:white_light_deblending}) available in the \textit{Gaia} \citep{prusti_gaia_2016} DR3 catalog \citep{vallenari_gaia_2023}. The $G$ band extends slightly beyond the MUSE datacubes bandpass\footnote{\url{https://www.cosmos.esa.int/web/gaia/dr3-passbands}}, so we tested two different extrapolations for the stellar spectra: either two powerlaws fitted at the edges of blue and red ends of the spectra, or an extincted blackbody fitted to the whole bandpass. We found that the extrapolated flux of the stars is only about $\approx$10\%, and found consistent results with both methods. The fluxes were derived using an aperture encompassing 95\% of the flux (derived from the fitted circular Moffat profile). We then convolved the fluxes with the \textit{Gaia} throughoutput filter, subtracted the re-scaled background derived from a large ($\sim$7\arcsec\  in radius) circular region from an area without bright emission and corrected the fluxes by the finite aperture.

We found that cubes 1, 2, 3 and 4 had $\sim57$\%, 50\%, 92\% and 44\% systematically lower fluxes than the \textit{Gaia} catalogue values. The reason for this mismatch is unclear except for cube 3, on which we elaborate in detail below. While we analysed all four datasets, due to this discrepancy, strong sky residual subtraction affecting cubes 2 and 4 and their overall lower S/N, we discarded them from further analysis. We did retain cube 1 as a check for the results from cube 3 due its higher spatial resolution and comparable S/N. We note that after correcting the fluxes by simply adopting the missing multiplicative factor, we obtained consistent results with cube 3, which were able to use after correcting for the missing flux as follows.

As alluded above, cube 3 showed the presence of ``duplicate'' stars across the field, with a consistent offset from the true \textit{Gaia} positions (Figure~\ref{fig:white_light_deblending}). We suspect the reason has to do with a tracking error during the observation, which caused part of the exposure to be accumulated offset from the main pointing. The duplication is most apparent in the five bright stars, but we confirmed it was also apparent in the fainter nebular emission. By comparing the centroids and the fluxes of the true and duplicate five pair of stars, we indeed found that the offset and flux ratios between the two are consistent across all stars. In fact, the missing flux is exactly the $\sim8$\% residual mismatch between the \textit{Gaia} and the cube stellar fluxes found above.

If the appearance of a duplicate image is indeed due to a tracking error, a correction is possible as follows. Defining $S$ as the true image we wish to recover and $D$ the observed one, we can define $D$ as:
\begin{equation}
    D = S(1-f) + fT(S)
\end{equation}
where $T(S)$ represents the offset transformation, and $f$ is the fraction of the flux/exposure that went into the offset pointing. We can measure $f$ and $T(S)$ directly from $D$, by comparing the centroid and relative fluxes of the pair of duplicate stars as explained above. Then we can find $S$ iteratively:
\begin{equation}
S_\mathrm{n+1}= \frac{D - fT(S_\mathrm{n})}{1-f}
\end{equation}   
where starting with $D$ in place of $S_\mathrm{n}$, this simply implies shifting the image, re-scaling it by relative fluxes derived from the duplicate stars, and subtracting to the original image. The denominator simply corrects by the lost flux from the subtracting operation. While we have verified the offsets and flux fractions were nearly independent of wavelength, as expected for a tracking error, we have done the iterative correction on a per-wavelength basis (in practice we estimated the shifts and flux factors in line-free bands of 100\AA\ and extrapolated for every wavelength from the solutions from those). We found 50 iterations were more than sufficient to reach convergence. Figure~\ref{fig:white_light_deblending} shows a comparison of the white light images before and after the correction. We can see that the duplicate stars are effectively removed.

We have compared the fluxes from the stars with those from the \textit{Gaia} catalogue again after the correction. Their relative fluxes were within 2\% for all five stars. We therefore confirm that the correction successfully recovered the missing flux and carried out the main analysis using this datacube.
We have compared the results obtained from the uncorrected cube 3 and found nearly identifcal results (in most instances the flux uncertainties are much higher than 8\%). We have also compared the results with cube 1 and found consistent results, so we are confident the absolute flux calibration is correct. We caution however that particularly the quoted absolute fluxes throughout the paper may carry an additional $\sim8$\% systematic error on top of the statistical error.

\section{Spectra and line ratios from the high-excitation regions}\label{sec:tableratios}

\begin{table*}
\centering\caption{Measured fluxes and line ratios for the regions of interest. All measurements are from cube 3 except the measurements from the combined spectrum of the SW region.}\label{tab:line_ratios}
\resizebox{\textwidth}{!}{%
\begin{tabular}{lccccccc}
\hline
\hline
\noalign{\smallskip}
 Region & $F($\hb)              & EW$_{\rm H\beta}$ & \heii/\hb      & \oiii/\hb      & [N II]$\lambda$6583/\ha & [S II]/\ha     & \oi/\ha\\
        & $10^{-15}$ \fluxcgs   &       \AA         &                &                &                         &                &         \\
\noalign{\smallskip}        
\hline
\noalign{\smallskip}
\thegalaxy\tablefootmark{a} & 1137$\pm$7         & 78$\pm2$      & 0.012$\pm$0.002 & 4.53$\pm$0.03 & 0.0269$\pm$0.0004         & 0.121$\pm$0.001 & 0.0172$\pm$0.0008 \\
\noalign{\smallskip}
\hline
\noalign{\smallskip}
           & 5.16$\pm$0.04      & 121$\pm$8         & 0.16$\pm$0.03 & 2.64$\pm$0.04 & 0.036$\pm$0.005         & 0.146$\pm$0.002 & 0.035$\pm$0.002 \\
\theulx\tablefootmark{b}    &                   &                    & (narrow) 0.06$\pm$0.02       &                  &                &                  \\
            &                   &                    &   (broad) 0.10$\pm$0.03       &                  &                &                  \\
\noalign{\smallskip}
\hline
\noalign{\smallskip}
Starburst\tablefootmark{c} & 772$\pm$5    & 97$\pm$2          & 0.012$\pm$0.001 & 5.4$\pm$0.1 & 0.018$\pm$0.002 & 0.077$\pm$0.001 & 0.0102$\pm$0.0003  \\
\noalign{\smallskip}
\hline
\noalign{\smallskip}
NGC~5408~X--2\tablefootmark{d} & 93.2$\pm$0.8    & 218$\pm$1          & 0.022$\pm$0.001 & 5.58$\pm$0.13 & 0.018$\pm$0.005 & 0.070$\pm$0.002 & 0.0102$\pm$0.0003 \\
\noalign{\smallskip}
\hline
\noalign{\smallskip}
    &   147$\pm$1  & 238$\pm$8    & 0.022$\pm$0.002               & 5.33$\pm$0.07 & 0.019$\pm$0.002 &  0.075$\pm$0.001 & 0.0085$\pm$0.0001 \\
WR1 &                  &              & (narrow) 0.0060$\pm$0.0003    &               &                 &                   &                    \\
    &                  &              & (broad) 0.016$\pm$0.002       &               &                 &                   &                     \\
\noalign{\smallskip}
\hline
\noalign{\smallskip}
    & 314$\pm$3  & 237$\pm$8    & 0.016$\pm$0.001               & 6.12$\pm$0.15 & 0.012$\pm$0.002 & 0.047$\pm$0.001 & 0.0063$\pm$0.0001 \\
WR2 &            &              & (narrow) 0.0069$\pm$0.0002    &               &                 &                 &  \\
    &            &              & (broad) 0.0093$\pm$0.0006       &               &                 &                 &  \\
\noalign{\smallskip}
\hline
\noalign{\smallskip}
SW Region\tablefootmark{e} & 2.94$\pm$0.05 &  -\tablefootmark{f}   & 0.226$\pm$0.016 & 4.81$\pm$0.08 & 0.036$\pm$0.001 & 0.184$\pm$0.002 & 0.036$\pm$0.002 \\
\noalign{\smallskip}
\hline
\noalign{\smallskip}
                           & 2.96$\pm$0.08 &  16$\pm$0.6           &  0.302$\pm$0.070         & 4.809$\pm$0.129 & 0.031$\pm$0.008 & 0.188$\pm$0.003 & 0.039$\pm$0.01 \\
                           
SW Region (combined)\tablefootmark{g} &    &                       & (narrow)  0.150$\pm$0.05 &                 &                 &                 &   \\
                                      &    &                       & (broad)   0.152$\pm$0.05 &                 &                 &                 &   \\

\noalign{\smallskip}
\hline
\end{tabular}
}
\tablefoot{\tablefoottext{a}{Integrated over the whole FOV.} \\ \tablefoottext{b}{Integrated over a 2\arcsec region around \theulx.}\\ \tablefoottext{c}{Integrated over a $\sim7.5$\arcsec region encompassing the entire starburst region.}\\
\tablefoottext{d}{Integrated over a 2\arcsec region around the peak of the \heii\ associated with NGC~5408~X--2. There is contamination from the nearby SNR1, which accounts for about 14\% of the flux here.}\\\tablefoottext{e}{Integrated over a 2\arcsec region around the peak of the \heii\ emission in the region south-west of the main starburst region.}\\\tablefoottext{f}{Continuum S/N is too low for a reliable measurement.} \\ \tablefoottext{g}{Measured now from the combined spectra, where the evidence for the broad \heii\ is stronger (see text for details).} }\\

\end{table*}

\begin{figure*}
    \centering
    \includegraphics[width=0.95\textwidth]{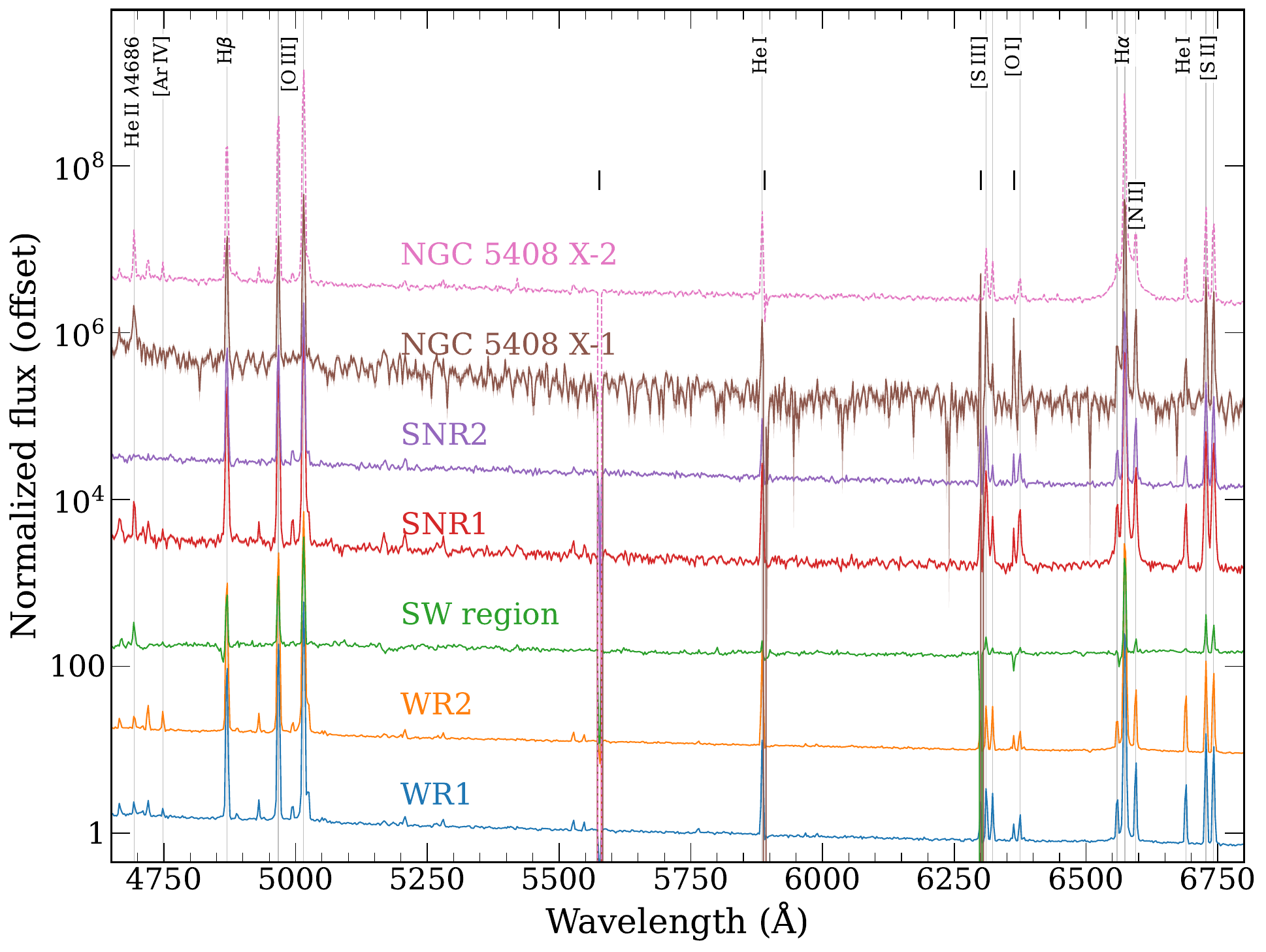}
    \caption{Spectra extracted from the high-excitation regions shown in Figures~\ref{fig:lineratios_ngc5408X-1}, ~\ref{fig:lineratios_X2} and ~\ref{fig:lineratios_X3} (see also Table~\ref{tab:line_ratios}). All regions are extracted from cube 3, except for the interaction region of X-2 for which we have used cube 1 to reduce contamination from the nearby SNR1, and the SW region for which we have combined the spectra from all four datacubes (see text for details). Shaded regions show the 1$\sigma$ but are too small to be visible in most cases. The spectra are have been rebinned by a factor two compared to the nomimal sampling of 1.25\AA. Prominent emission lines are labeled. Regions affected by sky lines are marked with black dashed ticks.}\label{fig:spectra_all}
\end{figure*}

\section{Additional Diagnostics}
\subsection{Electron density and temperature}\label{sub:eletron_density}
We used the ([S {\sc iii}]$\lambda$9069 + [S {\sc iii}]$\lambda$9531)/[S {\sc iii}]$\lambda$6312 temperature-sensitive ratio together with the [S{\sc ii}]$\lambda$6716/6732 electron density-sensitive ratio \citep{osterbrock_astrophysics_2006} to determine simultaneously the electron temperature $T_\mathrm{e}$ and density $n_\mathrm{e}$ using the \texttt{python} package \texttt{PyNeb} \citep{luridiana_pyneb_2015}. Note that although the [S {\sc iii}]$\lambda$9531 line is outside MUSE bandpass, the [S {\sc iii}]$\lambda$9531/[S {\sc iii}]$\lambda$9069 \citep[$\approx$2.6;][]{podobedova_critically_2009} ratio is fixed by the transition probabilities as both lines originate from the same energy level, so it is enough to measure the flux of one of them. 

[S {\sc iii}]$\lambda$6312 is the faintest line of the whole set, only detected in the north-west starburst region. Therefore, in areas where this line is not detect but we still detect the [S {\sc ii}] doublet and we cannot simultaneously solve for $T_\mathrm{e}$ and $n_\mathrm{e}$, we assumed a typical $T_\mathrm{e} = 10,000$ K of H{\sc ii} regions \citep{osterbrock_astrophysics_2006}. We note the electron density is nearly insensitive to temperature and we find that even considering the higher temperature $T = 17,000$\,K estimated in the photo-ionized nebula around \theulx\ from the oxygen-sensitive lines \citep{kaaret_photoionized_2009}, the $n_\mathrm{e}$ estimates change at most by 30\% around \theulx.

\begin{figure*}
    \centering
    \includegraphics[width=0.98\textwidth]{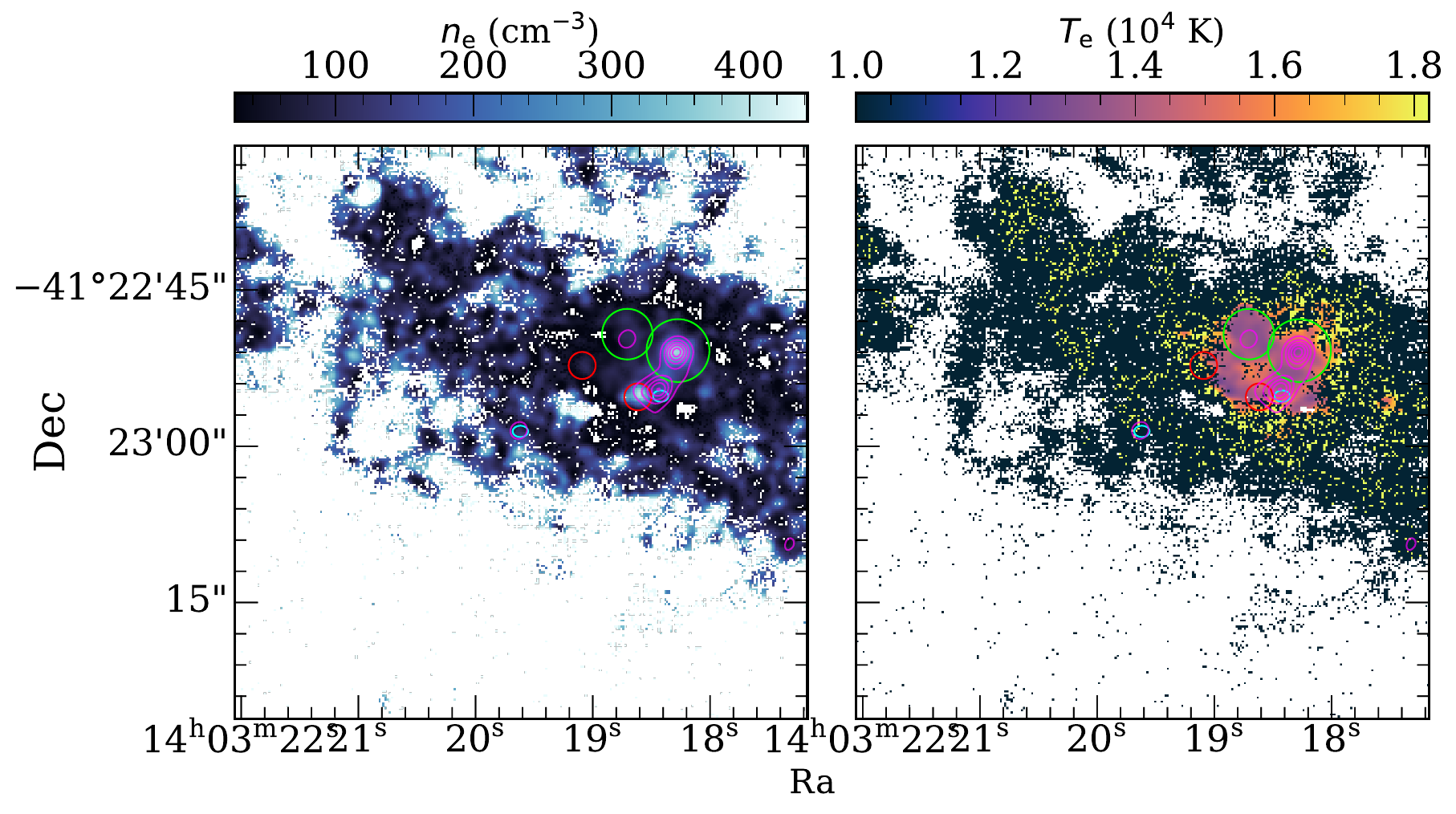}
    \caption{Electron density (left) and temperature (right) maps determined from the temperature-sensitive ([S {\sc iii}]$\lambda$9069 + [S {\sc iii}]$\lambda$9531)/[S {\sc iii}]$\lambda$6312 and [S{\sc ii}]$\lambda$6716/6732 density-sensitive ratios over the same area as Fig.~\ref{fig:flux_maps}. In areas where [S {\sc iii}]$\lambda$6312 is too faint and we cannot solve simultaneously for $n_\mathrm{e}$ and $T_\mathrm{e}$, we have assumed $T_\mathrm{e} = 10,000$K. The pink contours show the \heii\ emission. The cyan ellipses indicate the 3$\sigma$ positional uncertainty on both X--1 and X--2. The map has been smoothed with a 2$\times2$ Gaussian kernel.}
    \label{fig:electron_density}
\end{figure*}

Figure~\ref{fig:electron_density} shows the resulting electron density and temperature maps. As stated above, the only region where we can measure the temperature is within the bright starburst region. The temperature here is about $T_\mathrm{e} \approx 13000$ K, which is within the expected range for an H{\sc ii} region \citep{osterbrock_astrophysics_2006}. The apparent increase in temperature at the edges of this region is likely an artifact due the lower S/N in those regions.

In the electron density map, dark areas have $n_\mathrm{e} \sim 30$ cm$^{-3}$ while some of the knots around NGC~5408~X--2 reach densities of about 400 cm$^{-3}$. In particular, we can see a clear enhancement coincident with SNR1 (red region east of X--2) and in the starburst region, in one of the WR regions (WR2). In the former case, this likely indicates compressed gas by the shock front, while in the latter this may indicate the presence of highly ionized gas. Indeed, this latter region is also coincident with strong \heii\ (Fig.~\ref{fig:ngc5408x2_maps}) and [Ar\,{\sc iv}] (Fig.~\ref{fig:wr_features}). Near X--2 itself, we can see that slightly north-east of it, nearly coincident with the \heii\ emission peak there is an enhancement of $n_\mathrm{e}$ compared to the exact position of X--2 itself. This may explain the slight offset between the \heii\ line and its position (Figs.~\ref{fig:hst_rgb_closeup} and ~\ref{fig:ngc5408x2_maps}, top panels). Around \theulx, we see similar asymmetry: the $n_\mathrm{e}$ is higher toward the east, reaching about 150 cm$^{-3}$, while it is instead consistent with the more rarefied parts of the galaxy towards the north and west. This may explain the asymmetry observed in the nebula (Section~\ref{sub:ngc5408x1}) or could be a result of the different ionizing flux striking each side of the ULX.

\subsection{Metallicity}\label{sub:metalliticy}
As alluded in \citet{gurpide_muse_2022}, MUSE bandpass lacks many of the key diagnostic lines traditionally used for metallicity estimations (e.g. [O {\sc iii}]$\lambda$4363) while others are too weak to be detected above the continuum (e.g. [N II]$\lambda$5755). We therefore followed our previous approach and used the method proposed by \cite{pilyugin_new_2016}, which is calibrated on strong emission lines. In particular, we used two different calibrations (their Equations 6 and 7) for the so-called upper ($\log N_2 \geqslant$ --0.6) and lower ($\log N_2 <$ --0.6) branches respectively, where $N_2$ = ([N~II]$\lambda$6548 + [N~II]$\lambda$6584) / \hb,  \citep[see][for more details]{pilyugin_new_2016}, to calculate \met. While the method is only calibrated for H{\sc ii} regions, employing the classification method from \cite{law_sdss-iv_2021} we find that except for the SNR east of NGC~5408~X--2 (SNR1; Section~\ref{sub:supernova_remnants}), all pixels are classified as star-forming regions. Moreover, while we derived the oxygen abundance in a spatially-resolved manner, the derived values are approximately constant throughout the entire galaxy and small areas affected by high-energy excitation sources do not affect the main conclusions.

Given that some of the lines involved are far apart in wavelength, we performed extinction correction using the Balmer decrement. We first corrected the fluxes from foreground extinction along the line of sight using the \citet{cardelli_relationship_1989} extinction curve with a ratio of total to selective extinction in the V-band of $R_\mathrm{V} = 3.1$. We then corrected for extragalactic extinction using the \citet{calzetti_dust_2000} extinction curve with $R_\mathrm{V} = 4.05$ and assuming an average theoretical \ha/\hb\ ratio of 2.86 for the whole galaxy \citep[suitable for case B recombination, $T = 10,000$\,K and $n_\mathrm{e} = 100$\,cm$^{-3}$;][]{osterbrock_astrophysics_2006}.

\begin{figure}
    \centering
    \includegraphics[width=0.49\textwidth]{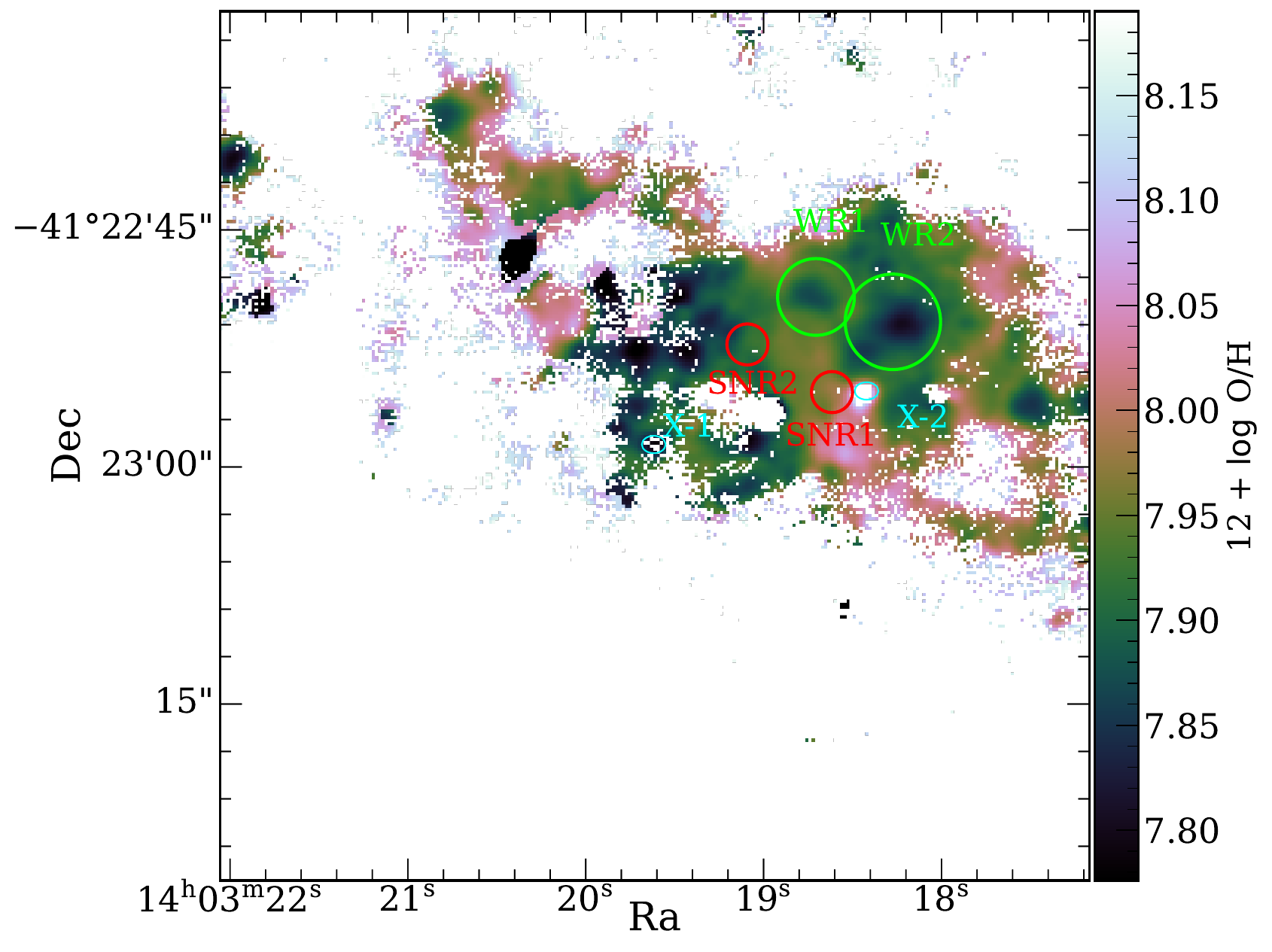}
    \caption{Metallicity (\met) from the same region as shown in Figure~\ref{fig:flux_maps}. The 3$\sigma$ positional uncertainty of \theulx\ and NGC~5408~X--2 are indicated as cyan ellipses. The green and red areas correspond to region of WR stars and SNRs, respectively (Section~\ref{sub:starburst}). The map has been smoothed with a 2$\times2$ Gaussian kernel for visual purposes.}
    \label{fig:metallicity}
\end{figure}

Figure~\ref{fig:metallicity} shows the metallicity map for the entire galaxy. Neglecting the edges at which the lines fall below our detection threshold, there does not appaear to be any strong differences across the galaxy, with most values hovering around \met\ $\sim$7.9--8.1. The slight spatial differences are too low and likely driven by noise or ionization changes (e.g. the lower metallicity patches coincident with the high-excitation regions coincident with WR stars). Nevertheless, the derived values at around \met\ $\sim$7.99 are in very good agreement with the estimated metallicity by \citet{mendes_de_oliveira_k_2006}. 

\section{Properties of the WR regions} \label{sec:wr_properties}

Here we report some physical quantities of interest for the regions identified in Section~\ref{sub:wr_stars} containing WR stars. Line luminosities were corrected for both foreground and extragalactic extinction using the \citet{cardelli_relationship_1989} and \citet{calzetti_dust_2000} extinction curves, using $R_\mathrm{V} = 3.1$ and $R_\mathrm{V} = 4.05$, respectively. The theoretical Balmer decrement is relatively insensitive to electron density, but can vary somewhat with temperature. A slightly lower value for the theoretical Balmer decrement was assumed (\ha/\hb\ = 2.8) for the extinction correction, due to the enhanced temperature in this region compared to the $T = 10,000$ K typically assumed. We checked a posteriori that the assumed ratio was broadly self-consistent with the derived temperature. The derived physical parameters are reported in Table~\ref{tab:wr_properties}. Electron density and temperature were derived simultaneously combining a density and temperature sensitive ratios using the {python} package \texttt{PyNeb} \citep{luridiana_pyneb_2015} (see also Section~\ref{sub:eletron_density}).

\begin{table}
\centering
\caption{Physical parameters derived for the two WR regions. The line of sight extinction was taken to be $E(B-V)$ = 0.059 mag \citep{schlafly_measuring_2011}. Luminosities are corrected for both foreground and extragalactic extinction} \label{tab:wr_properties}
\resizebox{\columnwidth}{!}{%
\begin{tabular}{lccc}
\hline
\hline
\noalign{\smallskip}
&   & WR1 & WR2  \\
\cline{3-3} \cline{4-4}
\noalign{\smallskip}
\hline
\noalign{\smallskip}
\noalign{\smallskip}
H$\alpha$/H$\beta$\tablefootmark{a}   &          &  2.96$\pm$0.1   &   3.03$\pm$0.13  \\
E($B-V$)\tablefootmark{b}             & mag      & 0.05$\pm$0.03    &   0.07$\pm$0.04 \\
$L($HeII4686) (narrow)               &  10$^{36}$ erg s$^{-1}$ & 3.7$\pm$0.4  &  10.5$\pm$1.5\\
$Q$(He{\sc ii})                        &  10$^{48}$ ph s$^{-1}$                   & 4.1$\pm$0.5  &  11.5$\pm$1.6     \\ 
$L($HeII4686) (broad)                &  10$^{36}$ erg s$^{-1}$ & 9.8$\pm$1.4    &  14.1$\pm$2.2  \\
NIII4640/HeII4686                    &                       & 0.24$\pm$0.05    &  0.11$\pm$0.03    \\
{}[S\,{\sc ii}] 6731/6716            &                       & 0.733$\pm$0.005  &   0.785$\pm$0.008   \\
{}[S\,{\sc iii}] 6312/9069           &                        & 0.113$\pm$0.002 &  0.119$\pm$0.002    \\
{}[Ar\,{\sc iv}] 4740/4711           &                        & 0.74$\pm$0.08 &     0.81$\pm$0.02  \\
$T$ (S\,{\sc ii}/S\,{\sc iii})       & 10$^{4}$ K & 1.295$\pm$0.015 &  1.337$\pm$0.014       \\
$T$ ([Ar\,{\sc iv}]/[S\,{\sc iii}])  & 10$^{4}$ K & 1.294$\pm$0.014 &     1.334$\pm$0.014    \\
$n_e$ ([S\,{\sc ii}]/[S\,{\sc iii}]) & cm$^{-3}$ & 83$\pm$10  &    201$\pm$18     \\
$n_e$ ([Ar\,{\sc iv}]/[S\,{\sc iii}])& cm$^{-3}$ & 895$\pm$649  &  1252$\pm$242   \\
\noalign{\smallskip}
\hline
\end{tabular}%
}
\tablefoot{
    \tablefoottext{a}{Ratio after correting for foreground extinction using the \citet{cardelli_relationship_1989} extinction curve with $R_\mathrm{V} = 3.1$.} \\ 
    \tablefoottext{b}{Extragalactic E($B-V$), derived assuming the \citet{calzetti_dust_2000} extinction curve with $R_\mathrm{V} = 4.05$.}\\\\
}
\end{table}
\end{appendix}

We also estimate the required number of He$^{+}$ ionizing photons to explain the extinction-corrected nebular \heii\ luminosities in these regions following \citet{osterbrock_astrophysics_2006}:
\begin{equation}
    Q(\mathrm{He}\textsc{ii}) \geq \frac{1}{E_\mathrm{4686} } \frac{\alpha_B}{\alpha^\mathrm{eff}_\mathrm{4686}} L(\mathrm{He}\textsc{ii}\lambda\mathrm{4686})
\end{equation}
where $E_\mathrm{4686}$ is the energy of an \heii\ photon, $\alpha_B$ is the total recombination rate for case B and $\alpha^\mathrm{eff}_\mathrm{4686}$ is the effective recombination rate for the \heii\ line \citep{osterbrock_astrophysics_2006}. Here $\geq$ is used to indicate that this is a lower limit on $Q($He\textsc{ii}), as a fraction of the photons could escape the nebula. Using \texttt{PyNeb} and based on the derived temperature and electron density ($T \approx 1.3 \times 10^4$ K; $n_\mathrm{e} \approx 100$ cm$^{-3}$; Table~\ref{tab:wr_properties}) we find that that about 21\% of the He$^{+}$ absorbed photons are emitted as \heii\ i.e. Q(He\textsc{ii}) $\approx$ 4.6$\times$L(\heii)/$E_\mathrm{4686}$. Using the extinction-corrected $L($\heii) from these regions, we find about 4$\times10^{48}$ and $1.2\times10^{49}$ photons s$^{-1}$ for the WR1 and WR2 regions, respectively.
\end{document}